\PassOptionsToPackage{square,comma,numbers,sort&compress,super}{natbib}
\documentclass[reprint,superscriptaddress,amsmath,amssymb,aps,prx,twocolumn,nofootinbib,notitlepage,noeprint]{revtex4-2}
\usepackage[version=3]{mhchem}
\usepackage[english]{babel}
\usepackage{placeins}
\usepackage{dsfont}

\usepackage{amssymb,amsmath,amsthm,mathrsfs,mathtools}
\usepackage[usenames,dvipsnames]{xcolor}
\usepackage{comment,afterpage,accents,subcaption,braket,booktabs,gensymb,graphicx,epstopdf,float,multirow,algorithm,algpseudocode}
\usepackage{dcolumn}
\usepackage{bm}
\usepackage{hyperref}
\hypersetup{colorlinks,
            colorlinks=blue,
            breaklinks,
            urlcolor=black,
            linkcolor=red,
            citecolor=blue}
\usepackage[normalem]{ulem}
\usepackage[font=small]{caption}
\usepackage[labelsep=period]{caption}
\makeatletter
\renewcommand{\fnum@figure}{FIG. \thefigure}
\makeatother
\makeatletter
\renewcommand{\fnum@table}{TABLE \thetable}
\makeatother
\usepackage{placeins}

\begin{document}

\title{Estimating molecular ground state energies using a quantum Gaussian-filtered search}

\author{Wendy M. Billings}
\email{wbillings@berkeley.edu}
\affiliation{Department of Chemistry, University of California, Berkeley, CA 94720, USA}
\affiliation{Berkeley Quantum Information and Computation Center, University of California, Berkeley, CA 94720, USA}

\author{Martin Head-Gordon}
\affiliation{Department of Chemistry, University of California, Berkeley, CA 94720, USA}
\affiliation{Berkeley Quantum Information and Computation Center, University of California, Berkeley, CA 94720, USA}

\author{K. Birgitta Whaley}
\email{whaley@berkeley.edu}
\affiliation{Department of Chemistry, University of California, Berkeley, CA 94720, USA}
\affiliation{Berkeley Quantum Information and Computation Center, University of California, Berkeley, CA 94720, USA}

\date{\today}

\begin{abstract}
Estimating the ground state energy of molecular systems in the clamped nucleus approximation  is a promising application of fault-tolerant quantum computers. However, approaches such as standard quantum phase estimation (QPE) have rigorous demands in terms of circuit depth and number of logical qubits required. In this work we explore the application of the quantum multiple eigenvalue Gaussian-filtered search (QMEGS) to molecular ground state energy estimation. Using several small molecular systems we empirically validate its Heisenberg-limited scaling
and demonstrate that it can achieve similar accuracy to QPE using much shallower circuits.
We investigate the dependence of QMEGS performance on the overlap of the trial state with the ground eigenstate and propose strategies to enable energy estimation even for trial states with very small overlaps.
Throughout this work we make extensive use of the classical filter function signal that comes from processing the quantum data and show that its inspection can provide additional qualitative and quantitative insights. Finally, we consider the application of QMEGS in a blind situation where the true molecular solutions are not classically known, corresponding to the desired future use case of the algorithm. We 
propose and demonstrate an improved protocol for estimating ground state energies in this realistic application.

\end{abstract}

\maketitle

\section{Introduction}\label{sec:intro}
Quantum phase estimation (QPE) as originally introduced by Kiteav in \cite{Kitaev1995QuantumMA} is a fundamental method for estimating the eigenphase ($\phi_0$) of a certain unitary operator $\hat{U}$; namely, $\hat{U}\ket{\psi_0} = e^{i\phi_0}\ket{\psi_0}$.
This can be used to estimate the ground state eigenvalue of a Hamiltonian $\hat{H}$, assuming access to the time evolution unitary $\hat{U}(t)=e^{-i\hat{H}t/\hbar}$. 
Given a trial state $\ket{\psi}$, its squared overlap with the true ground eigenstate $\ket{\psi_0}$ -- defined as $p_0 = | \langle \psi_0|\psi\rangle |^2$ --
 provides an upper bound for the probability of QPE estimating its corresponding eigenvalue $\lambda_0$. QPE circuits require repeated controlled applications of $\hat{U}(t)$, with each instance requiring both an evolution that is twice as long as the previous one and an additional ancilla qubit. The total size of the ancilla register, and therefore also the total circuit depth, determines the accuracy of the eigenvalue estimate since at the end, each qubit is measured to provide a binary digit of the result. QPE asymptotically achieves ideal Heisenberg-limited scaling, according to which the quantum resources required to estimate the lowest eigenvalue to within $\epsilon$ scale as $\mathcal{O}(\epsilon^{-1}$).

Although this scaling of QPE may appear ideal, it still requires very deep circuits and many logical ancilla qubits and so can be quite expensive overall. Many new phase estimation variants have since been proposed \cite{berry2009perform,higgins2007entanglement,knill2007optimal,poulin2009sampling,nagaj2009fast}, which seek to improve upon textbook QPE \cite{nielsen2010quantum} in various ways, including by reducing the number of ancilla qubits \cite{lu2021algorithms,o2021error,dobsicek2007ipe} and using shallower circuits \cite{ni2023rpe,li2023adaptive,qcels,mmqcels,wang2023quantum}. 

The quantum multiple eigenvalue Gaussian-filtered search (QMEGS) method \cite{qmegs} has recently emerged as a promising eigenvalue estimation method designed specifically for the “early fault-tolerant" era, where both circuit depth and access to logical ancilla qubits may be limited. So far QMEGS has only been applied to simple model systems; here we investigate its use for estimating molecular electronic energies, with focus on the electronic ground states. Solving the electronic Schrodinger equation for the ground state of a molecule in the clamped nucleus approximation is a recognized challenge on classical computers, because the exact solution in a finite one-particle basis requires exponentially growing compute cost as well as storage with size of molecule  \cite{Tubman2020_JCTC_2139,shayit2025numerically}. This challenge corresponds to a potential opportunity for applications of quantum computers, as is \sout{also} well recognized \cite{motta2022emerging,alexeev2025perspective}.  Here we provide demonstrations for small molecular systems in which we analyze the effects of QMEGS method parameters, and  build on these studies to suggest best practices for applying QMEGS to  blind molecular cases for which the exact energies are not known.

\begin{figure*}
\centering
\includegraphics[width=\textwidth]{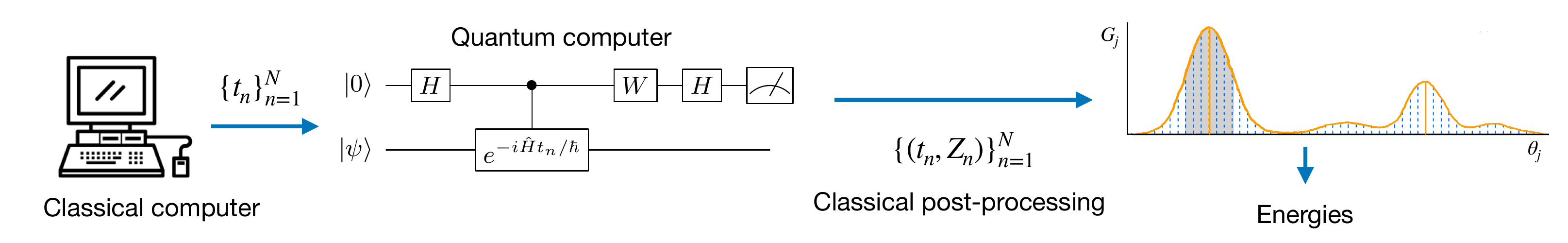}
\caption{Schematic of the QMEGS method to estimate energy eigenvalues starting from a given input trial state $\ket{\psi}$. 
Classical pre-processing, including the selection of $N$ evolution times $t_n$, is followed by the execution of quantum Hadamard test circuits to generate the complex expectation value $Z_n$ for each evolution time $t_n$ ($W=I$ to evaluate $\operatorname{Re}Z_n$ and $W=S^{\dagger}$ to evaluate $\operatorname{Im}Z_n$). The $(t_n,Z_n)$ data pairs are then classically post-processed to produce a filtered density function $\{G_j\}$ defined on a grid of discrete candidate energies $\{ \theta_j\}$, in which the locations of maxima of $\{G_j\}$ correspond to estimates of the dominant eigenvalues. Figure adapted from~\cite{qmegs}.}
\label{fig:fig1}
\end{figure*}

The remainder of the paper is structured as follows: in Section~\ref{sec:qmegs} we provide an overview of the QMEGS method, highlighting the additional features that can be learned from the classical filter function signal that constitutes the central numerical output extracted by post-processing measurements collected from the quantum circuits.
In Section~\ref{sec:results} we present results comparing QMEGS and QPE performance for several small molecular systems with different trial states. We also investigate the effects of trial state overlap via arbitrarily constructed states and propose modifications to accommodate trial states having very small overlap with the exact solution. 
In Section~\ref{sec:blind_case} we propose an improved protocol for applying QMEGS to the more realistic situation of a blind molecular case, where the exact eigenenergies cannot be obtained classically. In Section~\ref{sec:discussion} we discuss the impact of modifications made in the current work relative to the original QMEGS method \cite{qmegs}, describe the relevance of oracle implementation costs, and draw explicit comparisons with the standard QPE algorithm. Finally, we present our conclusions and outlook in Section~\ref{sec:conclusions}.

\section{Quantum multiple eigenvalue Gaussian-filtered search}\label{sec:qmegs}

The QMEGS method \cite{qmegs} is a short-depth and single-ancilla variant of QPE that was designed to estimate eigenvalues using early fault-tolerant quantum hardware, where logical qubits may be available in limited supply and circuit depths are limited by coherence times. The method achieves optimal Heisenberg-limited scaling with regard to the improvement of estimate accuracy using increasing quantum resources. Building on related previous work including quantum complex exponential least-squares (QCELS) \cite{qcels} and multi-modal, multi-level quantum complex exponential least-squares (MM-QCELS) \cite{mmqcels}, QMEGS is significantly improved since it does not require any complex optimization, employing instead a filtering approach that will be described below. 

Full details of the original QMEGS method, including proofs of its asymptotically optimal properties, are described in \cite{qmegs}. Here, we summarize the basics of the method with a focus on parts most relevant to this work. We then highlight the importance of a key QMEGS intermediate -- the filter function signal -- and discuss how its interpretation can provide additional information beyond just estimates of the energy. 

\subsection{Method overview}
\label{subsec:method}

QMEGS has three main steps, which are shown schematically in Figure~\ref{fig:fig1}. The first is a classical pre-processing step, the second a quantum step involving short circuit repetitions, and the third is a classical post-processing step. In this work we will focus on molecular electronic structure Hamiltonians, but emphasize that the procedure extends generally to other many-body quantum systems.

The classical pre-processing includes preparing the molecular Hamiltonian $\hat{H} \in \mathbb{C}^{M\times M}$, which has eigenpairs $\{(\lambda_m, |\psi_m\rangle ) \}^M_{m=1}$, and selecting a finite number
of evolution times $\{t_n\}^N_{n=1}$. These times are sampled from a distribution $a_T(t)$ parameterized by $T$. Ref.~\cite{qmegs} describes the requirements of this distribution in more detail. Here we use the following rescaled truncated Gaussian density
\begin{equation}\label{eq:aT}
    a_T(t) =  \frac{1}{A_\gamma T\sqrt{2\pi}} \exp\left(\frac{-t^2}{2T^2}\right)\mathbf{1}_{[-\gamma T, \gamma T]}(t)
\end{equation}
for $T,\gamma > 0$ where $A_\gamma$ is a normalization constant 
\begin{equation}
    A_\gamma = \int_{-\gamma}^\gamma \frac{1}{T\sqrt{2\pi}}e^{-t^2/2T^2}\;dt,
\end{equation}
$\gamma$ is the truncation parameter, and the indicator function is defined as 
\begin{equation}
    \mathbf{1}_{[-\gamma T, \gamma T]}(t) =
    \begin{cases} 
    1 & \text{if } -\gamma T \le t \le \gamma T \\ 
    0 & \text{otherwise} 
\end{cases}.
\end{equation}

With $\hat{H}$ and $\{ t_n\}^N_{n=1}$ specified in the classical pre-processing step, we then move on to the quantum hardware step. This uses the quantum Hadamard test circuit shown in Figure~\ref{fig:fig1}. In this work we assume oracle access to the controlled Hamiltonian simulation operator $e^{-i\hat{H}t_n/\hbar}$ and define two metrics, $T_{\max}$ and $T_{\text{total}}$, as measures of circuit cost. $T_{\max}$ is defined as the longest individual evolution time, \begin{equation}
    T_{\max} = \max _{1 \le n \le N} |t_n|
    \label{eq:tmax}
\end{equation}which is a proxy for maximum circuit depth. $T_{\max}$ is bounded by $\gamma T$, but since we set $\gamma=1$ then $T_{\max}\le T$. In cases where the number of samples is large enough, we will saturate the bound and sometimes report $T_{\max}$ as the theoretical maximum $T$. $T_{\text{total}}$ is the total evolution times across all circuits, \begin{equation}
    T_{\text{total}} = \sum^N _{n=1} |t_n|.
    \label{eq:ttotal}
\end{equation}
$T_{\text{total}}$ can thus be viewed as a proxy for the total required circuit resources. 

 The Hadamard test circuit also requires a trial state $\ket{\psi}$. We shall assume oracle access to this, but some considerations relevant to the costs of the trial state preparation will be discussed in Sections~\ref{ssec:other-costs},~\ref{ssec:qpe_comparison}. The trial state has $K$ dominant eigenenergies. We shall refer to these interchangeably as eigenmodes, or just modes. A certain eigenvalue $\lambda_m$ can be considered dominant if there is a large enough squared overlap between its corresponding eigenvector $|\psi_m\rangle$ and the trial state $|\psi\rangle$; namely, if $p_m = | \langle \psi_m|\psi\rangle |^2$ is large. In this work, we are primarily interested in analyzing the performance of QMEGS in estimating ground state energies, so we shall focus on having good overlap of trial states with the exact ground state, $p_0 = | \langle \psi_0|\psi\rangle |^2$ and estimate a single energy ($K=1$).

For each $t_n$ we run the Hadamard test circuit twice: once with the single-qubit gate $W=I$ on the ancilla to get the real part of the signal $X_n$, and once with $W=S^\dagger$ to get the imaginary part $Y_n$. Together, these two outputs constitute the complex signal
\begin{equation}
    Z_n \equiv X_n + i Y_n.
    \label{eq:zn}
\end{equation} 
Note that within this single-shot setting ($N_s=1$), $Z_n$ is restricted to certain values, namely $Z_n \in \{ \pm 1 \pm i\}$. (We will consider instances of $N_s>1$ and the benefits of this in Section~\ref{ssec:low_overlap}).
This set of evolution times and quantum circuit measurements $\{(t_n, Z_n)\}^N_{n=1}$ contains the key information that we need to determine the dominant eigenenergy contributions, since the estimator is unbiased, i.e.,
\begin{equation}\label{eq-exp-zt}
\begin{aligned}
    \mathbb{E}(Z_n)&=\left\langle\psi\right|\exp(-i \hat{H}t_n/\hbar)\ket{\psi}\\
    &=\sum^{M}_{m=1}p_m\exp(-i \lambda_m t_n/\hbar)\,.
\end{aligned}
\end{equation}

The third and final step is classical post-processing of $\{(t_n, Z_n)\}^N_{n=1}$ to extract estimates of the  eigenergies $\lambda_m$.
For this, we first generate a set of discrete candidate energies over the expected eigenvalue range $[b_0,b_1 ]$. We discuss the selection and role of this range in the next subsection; however, this is a purely classical step and does not affect the collection of quantum circuit data.
Each discrete candidate energy $\theta_j$ is defined as
\begin{equation}
    \theta_j = b_0 + \frac{jq\hbar}{T}, 
\qquad
0\le j \le J := \left\lfloor\frac{(b_1-b_0) T}{q\hbar} \right\rfloor,
\label{eq:theta}
\end{equation}
where $q$ is a post-processing parameter that we are free to select. Then at each candidate energy $\theta_j$, we compute the filtered density function
\begin{equation}
    G_j = \left | 
\frac{1}{N}
\sum^N_{n=1}
Z_n \exp(i\theta_jt_n/\hbar)
\right |, \ \ \ 
0 \le j \le J.
\label{eq:g}
\end{equation}
We record the candidate energy at which the maximum value of $\{G_j\}$ occurs as $\theta_{\max}^1$, which constitutes the energy estimate of the most dominant eigenstate (see \cite{qmegs} for details). If we are interested in more than one energy ($K>1$), we can remove an interval corresponding to $\theta_{\max}^1 \pm \alpha\hbar/T$ from $\{G_j\}$ to prevent detecting the same peak again. The search process in then repeated, finding the new location $\theta_{\max}^2$ of the largest remaining value of $\{G_j\}$, and so on for all $\theta_{\max}^k$ with $k\in[1,K]$. This procedure was referred to as a “search and block" strategy in the original QMEGS work \cite{qmegs} and is illustrated schematically in the last panel of Figure~\ref{fig:fig1}. 

\subsection{Modifications to the original work}\label{subsec:modifications}
The QMEGS method we use throughout this work is described fully in the previous Section~\ref{subsec:method}. However, it differs from the original work of \cite{qmegs} in two important ways which we outline here. The effects of these modifications are discussed in more detail in Section~\ref{ssec:discussion-modifications}.

First, we impose 
no restriction on the span of eigenvalues $\{\lambda_m\}$. The original method required a rescaling of the Hamiltonian such that
$\lambda_m \in [-\pi,\pi)$, which is generally applicable as a precaution against aliasing in the complex signal $\{Z_n\}$. However, here this constraint is unnecessary because we draw our evolution times $\{t_n\}$ from a continuous distribution rather than using a discrete time grid, which means there is no aliasing that needs to be avoided. 

The original rescaling requirement of \cite{qmegs} led to the decision that candidate energies $\theta_j$ should be chosen over the $2\pi$ range for filter function evaluation. 
In our construction we have the freedom
to choose both the position and width of the candidate energy range, $[b_0,b_1]$. For the estimation of molecular electronic ground state energies -- the focus of this work -- this is a straightforward task
since one already has an energy estimate corresponding to the trial state, $\bra{\psi} \hat{H} \ket{\psi}$. 
However, we emphasize that even if an initially selected range needs to be expanded, all this is a part of classical post-processing and does not affect the collection of quantum circuit data. 
In other words, the same $\{(t_n,Z_n)\}_{n=1}^N$ quantum dataset can be used to evaluate the filter function at any value of $\theta_j$.

Because of this lack of restriction on the space of eigenvalues, all molecular electronic Hamiltonians used in this work are left in unscaled atomic units such that the peak position is exactly the energy estimate with no additional rescaling or energy shift.

The second modification is in our definition of the distribution $a_T(t)$ from which we sample evolution times. We use the definition of Eq. \eqref{eq:aT}, where a Gaussian distribution is truncated at $\pm \gamma T$ and uniformly rescaled to maintain unit density. However, the original QMEGS definition (found in Eq. 6 of \cite{qmegs}) instead reallocates all truncated density to $t=0$ which does not require any quantum circuit since $Z(0)=1$. Although this original definition is used heavily throughout the formal proofs of \cite{qmegs}, interestingly their numerical results instead use a definition matching ours. 
Our decision to use the rescaled truncated Gaussian distribution in Eq. \eqref{eq:aT} throughout this work has significant impact on our results and their interpretation. The differences -- and ultimate practical advantage -- of our choice will be discussed more in Section~\ref{ssec:discussion-modifications} following the presentation of our results.

\subsection{Interpreting the filter function signal}\label{ssec:g_interpretation}

\begin{figure*}
\centering
\includegraphics[width=1.0\textwidth]{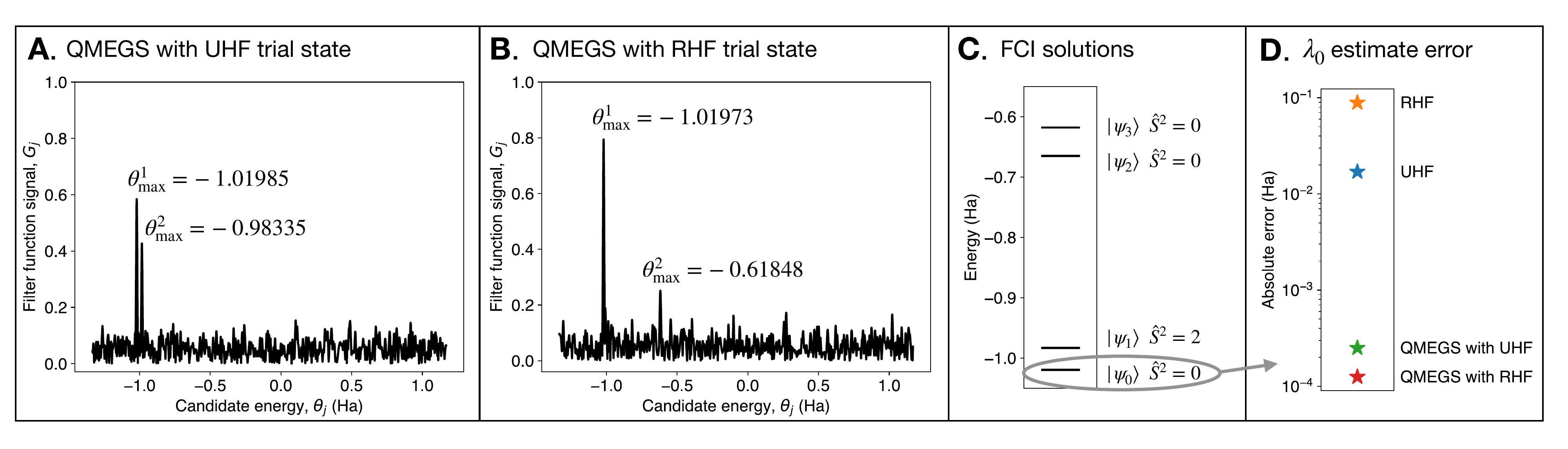}
\caption{QMEGS results for stretched H$_2$ molecule ($r=1.9$ Å) in a 6-31G basis. A-B: Classical filter function signals generated by QMEGS simulations with $T_{\max}=400$ a.u. for UHF (A) and RHF (B) trial states. $\theta_{\max}^k$ labels denote the candidate energy at each dominant peak location, and therefore the dominant energy estimates in Hartree. C: Energy level diagram showing the first four FCI eigenstates and their $\hat{S}^2$ values. D: Energy errors relative to the true ground eigenstate for RHF and UHF classical solutions, as well as QMEGS simulations using RHF and UHF trial states (from A,B).}
\label{fig:fig_mf-g}
\end{figure*}

The original QMEGS paper \cite{qmegs} treated the filtering outcomes $\{G_j\}$ only as intermediates in the automated process of reporting energy estimation(s). However, we show here that visually inspecting filter signals can lead to a number of additional quantitative and qualitative insights. Throughout this work we use the terms “filter function signal" or “filter signal" to refer to plots of $\{G_j\}$ (Eq.~\ref{eq:g}) across the range of discrete energy candidates $\{\theta_j\}$ (Eq.~\ref{eq:theta}). A schematic of this can be seen in the last panel of Figure~\ref{fig:fig1}, and additional plots using data for various test systems will be presented throughout this work, starting for example with the first two panels of Figure~\ref{fig:fig_mf-g}.

The first piece of information that we can gain from the filter signal is a measure of confidence in the energy estimation, or equivalently, an indication of failure. Distinct peak(s) above the baseline noise can be unambiguously estimated: the more such peaks stand out, the more confident we can be that they will remain detectable among different random selections of $\{t_n\}$ 
and among the subsequent measurement outcomes $\{Z_n\}$ (Figures~\ref{fig:si-h2-uhf} and~\ref{fig:si-h2-rhf} in the Supplementary Information (SI) show how the computed filter function signal $\{G_j\}$ can vary between simulations owing to different selections of $t_n$ and samples of $Z_n$, as well as the scale of typical peak height and noise fluctuations). We can detect QMEGS failure in cases where there are no distinct peaks in the filter signal. Following the QMEGS procedure to completion in such an instance would still return an energy estimate, based on the location of the tallest peak. However, if the peak of interest is at or below the height of the noise, then the result may not be meaningful.

Second, the number of distinct peaks gives an indication of the number of dominant modes ($K$) that can be confidently estimated, given a certain combination of trial state and system Hamiltonian. The original QMEGS work presented $K$ as a method parameter to be assigned in advance: however, we argue here that one should always inspect the filter signal before deciding how many modes $K$ to estimate. While it is formally possible to estimate any number of eigenenergies $K \leq M$, in that the method will automatically return $K$ estimates,  the danger in overestimating the number of dominant modes is that  some of the extracted eigenenergies may derive from random noise spikes in the filter signal $\{G_j\}$ -- as already discussed above. Therefore, proper $K$ selection is critical, and fortunately inspecting the the filter function signal makes this determination straightforward.

Third, peak heights in the filter function signal allow us to estimate the squared overlap of the trial state with corresponding eigenstates. 
Analytical and empirical evidence for this observation are presented in SI Sec.\ref{si:ssec-peak-height}. 
We will denote such estimates by $\tilde{p}_i$. As stated above, peak heights can fluctuate between different QMEGS simulations depending on the particular $(t_n,Z_n)$ data pairs, so the extracted estimate of the squared overlap from a single run will not be precise. 
However, even these rough estimates are still extremely useful for understanding the relationship between the trial state and the true system eigenstates, without requiring access to or prior knowledge of the exact solutions. 
For example, observing more dominant peaks than expected could indicate that a trial state should be improved to focus on describing fewer eigenstates. 
In the case of expecting and observing a single dominant mode, the height of the peak in the filter signal $\{ G_j \}$ can reveal whether the trial state quality is better or worse than classical estimates predict. 
Finally, if no distinct peaks are present in the filter signal, we can assign a rough upper bound to the squared overlap of the trial state with any eigenstate, based on the height of the noise.

These insights about the filter function signal are extremely valuable in determining how to properly apply QMEGS to estimate ground state (and other) energies. 
We will often refer back to this section throughout the rest of this work as we present and analyze filter function signals for different QMEGS simulations. Notably, Section~\ref{sssec:mean_field_G} compares trial states in detail based on their filter signals and make quantitative squared overlap estimates. In Section~\ref{ssec:overlaps} we show and contrast some examples of “success" and “failure" based on filter signals. 
Section~\ref{ssec:low_overlap} demonstrates how to reduce baseline noise in the filter signal and detect small peaks. Finally, Section~\ref{sec:blind_case} combines observations from the filter signal to propose and demonstrate the application of an improved, multi-step QMEGS protocol.

\section{QMEGS results for molecular ground states}\label{sec:results}

Here we conduct numerical experiments to assess the performance of QMEGS on molecular ground state energy estimation and examine the effects of the method parameters. 
All simulations are based on sampling from ideal measurement distributions as explained in SI Sec.~\ref{si:ssec-sims} and we do not consider any hardware noise or approximation errors in the time evolution.
Except where otherwise specified, the following QMEGS parameters are used:  number of samples $N=500$, number of shots $N_s=1$, number of dominant modes $K=1$,  truncation parameter $\gamma=1$, and post-processing parameters $q=0.05$ and $\alpha=5$.
Full configuration interaction (FCI) solutions used to assess the QMEGS performance were generated for each molecular Hamiltonian using PySCF \cite{sun2020recent}. Summaries of molecular systems and parameter settings and used in this work can be found in SI Tables~\ref{tab:si-molecules} and~\ref{tab:si-params}, respectively.

\subsection{Mean-field trial states}\label{ssec:mean_field}

As a simple first example, we use QMEGS to estimate the ground state energy of the H$_2$ molecule in a 6-31G basis ($M=16$, see Table~\ref{tab:si-molecules}) at a stretched internuclear distance of $r=1.9$ Å.
There are two common types of classical mean-field calculations that can be easily performed for this system and whose
resulting 
wavefunctions can be used as trial states, 
namely
restricted Hartree-Fock (RHF) and unrestricted Hartree-Fock (UHF) \cite{szabo1996modern}. These two mean-field methods differ in the constraints placed upon the spatial components of the spin orbitals. 
In RHF, the alpha  ($\alpha$) and beta ($\beta$) spin orbitals are restricted to have the same spatial component, whereas in UHF this condition is relaxed.
In this case of H$_2$ stretched beyond the Coulson-Fischer point \cite{coulson1949xxxiv}, the UHF solution gives a better ground state energy estimate ($-1.0026$ Ha) than the RHF solution ($-0.9307$ Ha) (this is evident since both methods are variational). Thus, we begin by using the UHF wavefunction as a trial state for this system.

\subsubsection{Filter function signals}\label{sssec:mean_field_G}

Using the UHF wavefunction as our trial state, we select a set of evolution times $\{t_n\}$ with $T_{\max}=400$ a.u. and generate the QMEGS quantum circuit output data, $\{Z_n\}$. Figure~\ref{fig:fig_mf-g}A shows the filter function, which is a result of the classical post-processing described in Section~\ref{subsec:method}. We make several observations here before proceeding with the energy estimation. First, we see that there is more than one distinct peak: this indicates that the UHF trial state has dominant overlap with more than one energy eigenstate. The first, leftmost peak is located slightly below the trial state energy and so can be reasonably assumed to be the ground state. Based on the height of this peak, we estimate the squared overlap of the UHF trial state with the true ground state to be approximately $\Tilde{p}_0\approx0.6$. 
The second peak represents significant overlap of the trial state with an excited state, approximately $\Tilde{p}_i\approx0.4$. Since both of these peaks extend clearly above the baseline noise, we confidently estimate both eigenenergies at no additional quantum cost. 
However, we are primarily interested here in estimating the ground state energy, and so would report the location of largest peak $\theta_{\max}^{1}$ as the ground state energy estimate.

As a comparative demonstration, we then perform a similar QMEGS procedure, except using the RHF wavefunction as the trial state. Figure ~\ref{fig:fig_mf-g}B shows the filter function signal for this case. We again observe two peaks above the noise, but the details are different. 
First, we see that the main peak matches the location of the first peak in the UHF plot (Fig.~\ref{fig:fig_mf-g}A) and hence the height of this peak suggests that the squared overlap of the RHF trial state with the true ground state is $\Tilde{p}_0\approx0.8$. 
This peak stands well above the noise and can be confidently estimated. The second peak again indicates some overlap with an excited state, 
but we can tell from the location that this is now a different state than that with which the UHF trial had overlap. 
Based on the height of this secondary peak, we can also infer that the squared overlap of the trial state with this excited eigenstate is smaller, $\Tilde{p}_i\approx0.2$. This smaller peak has less separation from the baseline noise, so we would be somewhat less confident in reliably estimating its energy correctly. 
However, in this case we are mainly interested in estimating the ground state energy, so we can again report the precise location of the largest peak, $\theta_{\max}^1$, as the ground state energy estimate.\\

So far we have treated the analysis of these H$_2$ instances as if we did not know the true eigenspectrum, and are simply making observations as if collecting data samples from a quantum device and post-processing them. However, in this simple molecular system the exact (FCI) solutions are accessible, so we can evaluate the true eigenstate overlaps and compare them with the estimates made from the filter function plots. The UHF trial state (Fig.~\ref{fig:fig_mf-g}A) has a true squared overlap of $p_0=0.563$ with the ground state, which is close to our estimate of $\Tilde{p}_0\approx0.6$ based on the height of the dominant peak in the filter function. We also estimated $\Tilde{p}_i\approx 0.4$ for an unspecified excited state $\ket{\psi_i}$ based on the height of the second-tallest peak. Comparison with the FCI solutions shown in Fig.~\ref{fig:fig_mf-g}C confirms that this second source of support for the trial state is the first excited state $\ket{\psi_1}$, the lowest triplet, which has a true squared overlap of $p_1=0.437$. Since (in full precision) these add to nearly one, we also confirm that there are no other modes we would expect to see above the noise threshold for QMEGS using the UHF trial state.

We can similarly confirm that our RHF trial state (Fig.~\ref{fig:fig_mf-g}B) squared overlap estimate of $\Tilde{p}_0\approx0.8$ for the ground state is approximately correct, the true value being $p_0=0.798$. We also correctly estimated the magnitude of squared overlap with a higher excited state, which from inspection of Fig.~\ref{fig:fig_mf-g}C turns out to be a singlet excited state: $p_3=0.197$ (estimate was $\approx0.2$). This leaves a residual squared overlap $p_{tail}=0.005$, implying that there is some very small support on additional higher excited states that we would not expect to detect.

With access to the FCI solutions we can also compare the quality of the QMEGS ground state energy estimates made using UHF and RHF trial states. The ground state energy errors for several methods are shown in Fig.~\ref{fig:fig_mf-g}D. First, the classically obtained mean-field RHF and UHF energies are shown at the top with the largest errors. The ordering is as expected, with the UHF energy being more accurate than the RHF energy. However, once we apply QMEGS to each of these mean-field trial states, we see a different ordering of the errors: QMEGS with the RHF trial state outperforms QMEGS with the UHF trial state -- although both QMEGS estimates lie within chemical accuracy.\\

Overall, for this system we see that the RHF state provides a higher quality trial state than the UHF state, since the former has one dominant mode and larger overlap with the true ground eigenstate. We emphasize that although the FCI solutions were brought into this discussion for the sake of comparison, and indeed confirm in terms of ground state energy accuracy that RHF is better, the assessment of trial state quality can nevertheless be achieved solely from the information presented in the filter function signal plots (i.e., with no knowledge of the exact eigenstates or energies). However, in the next section we further show that despite their differences, it is still possible to confidently and reliably estimate the ground state energy of this small system with QMEGS using either trial state.

The conclusion that for this stretched H$_2$ system, the RHF state is a superior trial state compared to the UHF state may be initially surprising if one is accustomed to primarily assessing the quality of electronic structure solutions in terms of energy. 
After all, it is well known that when bonds are stretched, the spin-symmetry breaking available to UHF helps lower the energy -- and in this case the UHF energy is indeed lower. 
However, the symmetry breaking that lowers the UHF energy is precisely the reason why in this case it also makes a poorer trial state. 
Hamiltonian eigenstates are also eigenfunctions of the total spin operator $\hat{S^2}$, and here the true ground state is a singlet ($\hat{S^2}=0$) as noted in Fig.~\ref{fig:fig_mf-g}C. 
The UHF trial state is a linear combination of the ground and first excited states, and so the trial state energy is a weighted average of the respective eigenenergies, 
while the spin is a weighted average of the respective spins (singlet and triplet), resulting in a spin-contaminated state having $\hat{S}^2=0.87$. In contrast, the RHF trial state is a linear combination of the ground state and third excited state, both of which are singlets (Fig.~\ref{fig:fig_mf-g}C)). This mixing comes at a cost of higher energy since the third excited state is higher in energy, but it does maintain the proper $\hat{S^2}=0$ spin symmetry. 

We further note that conserving spin symmetry does not always guarantee good trial states. 
However, even as a single example in a small system, this demonstration serves as an important reminder that a better trial state energy may not always indicate better trial state quality for quantum phase estimation-type methods.

\subsubsection{Error and resource scaling}\label{sssec:mean_field_scaling}

\begin{figure*}
\centering
\includegraphics[width=0.9\textwidth]{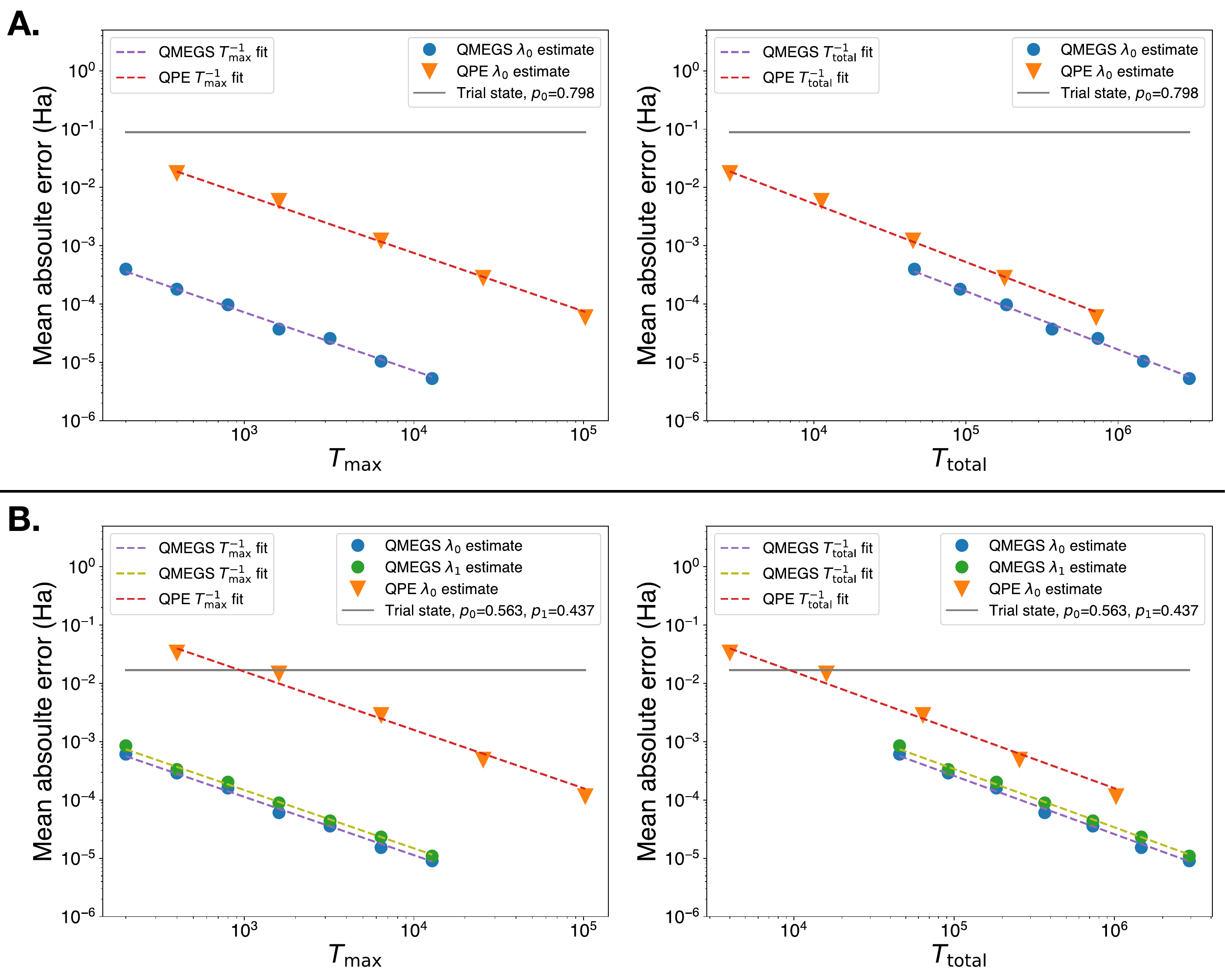}
\caption{QMEGS and QPE results for the stretched H$_2$ molecule ($r=1.9$) in a 6-31G basis. While the QPE estimate is always for the ground state, QMEGS results are shown for $K$ dominant modes. Each point is the average absolute error of 100 independent QMEGS or QPE simulations. Coefficients of the dashed $T^{-1}$ fit lines are reported in SI Section~\ref{si:ssec-tmax-scaling}. A: RHF trial state with $K=1$.  B: UHF trial state with $K=2$. }
\label{fig:h2s}
\end{figure*}

In the previous subsection, we demonstrated the performance of QMEGS with UHF and RHF trial states for only single QMEGS simulations and one maximum circuit depth value ($T_{\max}=400$ a.u.). In the current subsection we are now interested in running many independent QMEGS  simulations to understand average performance across diverse conditions. The filter function signals in Fig.~\ref{fig:fig_mf-g}A-B proved helpful in our earlier analysis, but are only one instance and in practice can fluctuate due to the random sampling of $\{t_n\}$ and measurements of each $Z_n$. To demonstrate this, a random selection of additional, independently generated filter signal plots for the UHF trial state are shown in SI Fig.~\ref{fig:si-h2-uhf}. When performing many QMEGS simulations to gather statistics, we will not inspect each individual filter function plot, so we must choose our method parameters such that we are prepared to handle fluctuations in peak height and baseline noise. To this end, we will use $K=2$ for the UHF trial state and estimate both dominant modes. This comes at no additional quantum cost, and will enable us to always provide a ground state energy estimate, even in a case where peak height fluctuations might result in the second peak (excited state) being taller than the first. SI Fig.~\ref{fig:si-h2-rhf} shows a similar set of filter signal plots for the RHF trial state. In all instances we see just one clearly dominant peak, so with the RHF trial state we can confidently and reliably estimate the ground state energy using $K=1$.\\

\begin{figure*}
\centering
\includegraphics[width=0.97\textwidth]{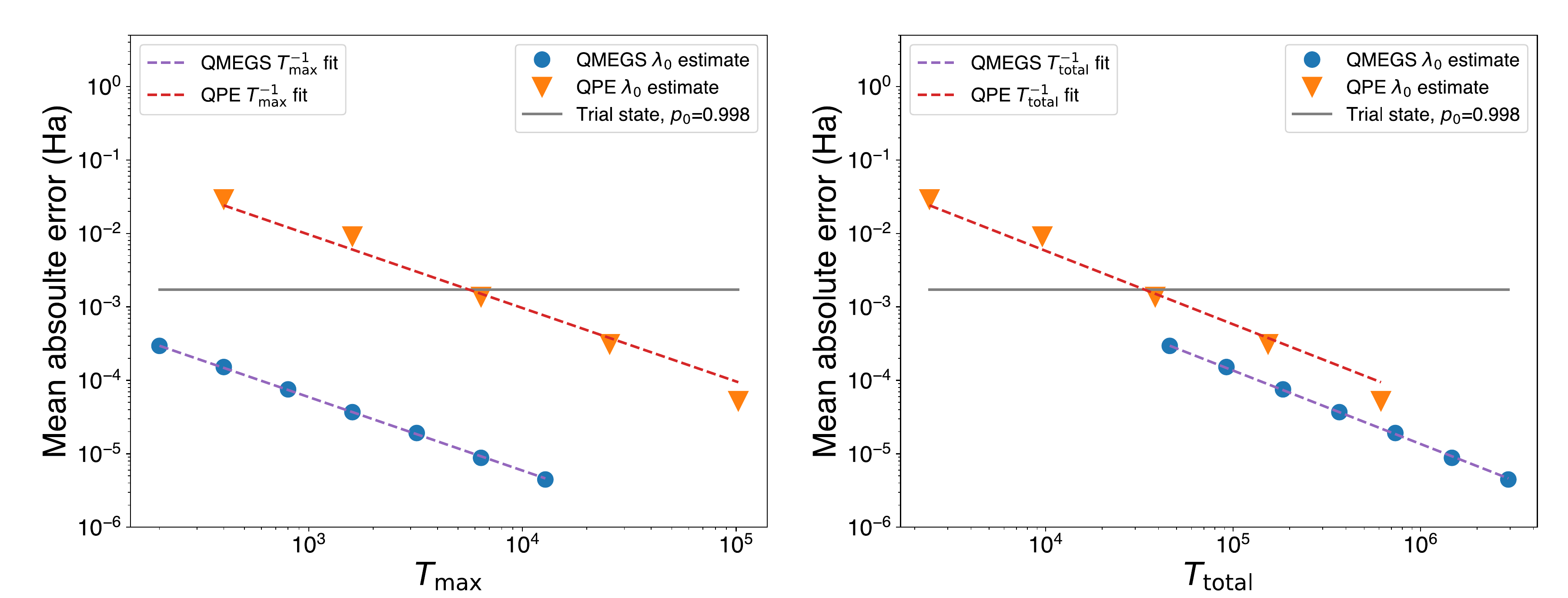}
\caption{QMEGS and QPE performances for square H$_4$ in the STO-3G basis with stretched side lengths of $r=1.3$ Å, using the NOQE solution eigenvector from Ref.~\cite{noqe} as the trial state. The energy error of the trial state alone is marked with a gray horizontal line. All other points are averages of 100 independent QMEGS or QPE simulations. Coefficients of the dashed $T^{-1}$ fit lines are reported in SI Section~\ref{si:ssec-tmax-scaling}.}
\label{fig:fig_noqe}
\end{figure*}

To assess the errors and estimate the resource scaling of QMEGS,
we now perform a large set of independent QMEGS simulations for H$_2$ 6-31G at $r=1.9$ Å with both the RHF ($K=1$) and the UHF ($K=2$) trial states. 
The FCI solutions are used to assess the error of QMEGS energy estimates and investigate its empirical scaling with respect to two different resource proxies, $T_{\max}$ and $T_{\text{total}}$. We also compare with the corresponding results obtained with textbook QPE in each case (for simplicity, we shall refer to this just as 'QPE').
The results for the RHF trial state are displayed in Figure~\ref{fig:h2s}A. The energy error scaling of both QMEGS and QPE are shown with respect to $T_{\max}$ (left) and $T_{\text{total}}$ (right), which are measures of maximum evolution time (Eq.~\ref{eq:tmax}, proxy for maximum circuit depth) and total evolution time (Eq.~\ref{eq:ttotal}, proxy for total circuit resources), respectively.

For both QMEGS and QPE, we see systematic improvement in the ground state energy estimates as a function of the quantum resources i.e., both scale as $\epsilon^{-1}$. 
However, although the slopes of both lines are similar, there is a gap of nearly two orders of magnitude between the $T_{\max}$ values required by QMEGS and by QPE to reach the same accuracy. 
This can also be seen as a similar gap in accuracy when both methods use the same $T_{\max}$. 
These results indicates that QMEGS requires much shallower circuits than QPE to reach similarly accurate estimates, which is not surprising given the relative simplicity of the QMEGS Hadamard test circuits compared to the many controlled Hamiltonian evolution operators required for QPE. 
The right panel of Figure~\ref{fig:h2s}A shows the same trend in terms of error for the total evolution times $T_{\text{total}}$ with both QMEGS and QPE, which also follow an $\epsilon^{-1}$ scaling. Both methods are able to improve upon the RHF trial state energy, whose error is marked on both plots with a horizontal gray line.

Figure~\ref{fig:h2s}B shows similar graphs for the UHF trial state. As discussed previously in Section~\ref{sssec:mean_field_G}, there are two dominant eigenmodes in this case and so we estimate both of these with QMEGS (using $K=2$), while QPE is still used for only the ground state energy. 
The overall trends in these results using the UHF trial state  are similar to those seen for the RHF trial state in Fig.~\ref{fig:h2s}A, 
with both QMEGS and QPE being systematically improvable in terms of $T_{\max}$ and $T_{\text{total}}$, both improving on the trial state energy, and both giving empirical evidence of Heisenberg scaling. 
We also see once again that QMEGS requires shorter circuits to reach similar accuracy to QPE, but when summed across all iterations requires similar total evolution times.

The main difference from Figure~\ref{fig:h2s}A is that in Fig.~\ref{fig:h2s}B there are now two QMEGS lines, one for each dominant eigenmode.  
Thus the similar value of $T_{\text{total}}$ for QMEGS and QPE may not be a totally fair comparison for Fig.~\ref{fig:h2s}B, since for this single cost, QMEGS estimates an additional eigenvalue.
While the current work is primarily interested in the application of QMEGS for estimating molecular ground state energies, and thus focuses attention on the $K=1$ case, we make some brief comments on considerations for estimating multiple energy eigenvalues in  Sec.~\ref{ssec:qpe_comparison}.

\subsection{More complex trial states}\label{ssec:noqe_trial}

Although mean-field trial states such as RHF and UHF are straightforward to identify and prepare, they may not always be of sufficiently high quality for accurate ground state energy estimation using methods such as QMEGS or QPE that have guarantees of arbitrary accuracy \cite{lee2023evaluating}. This is particularly the case for chemical systems that exhibit strong electron correlation effects \cite{wang2008quantum,sugisaki2019quantum}. Such systems are of great interest in chemistry, since strong correlations are relevant to phenomena such as bond breaking, transition-metal catalysis and high-temperature superconductivity. 
One small molecular system that is often used as a benchmark model for strong correlation is stretched, square H$_4$ \cite{paldus1993application}. Here we demonstrate the success of QMEGS in estimating the ground state energy of this strongly correlated model system using a high-quality multireference trial state. 

\begin{figure*}
\centering
\includegraphics[width=0.9\textwidth]{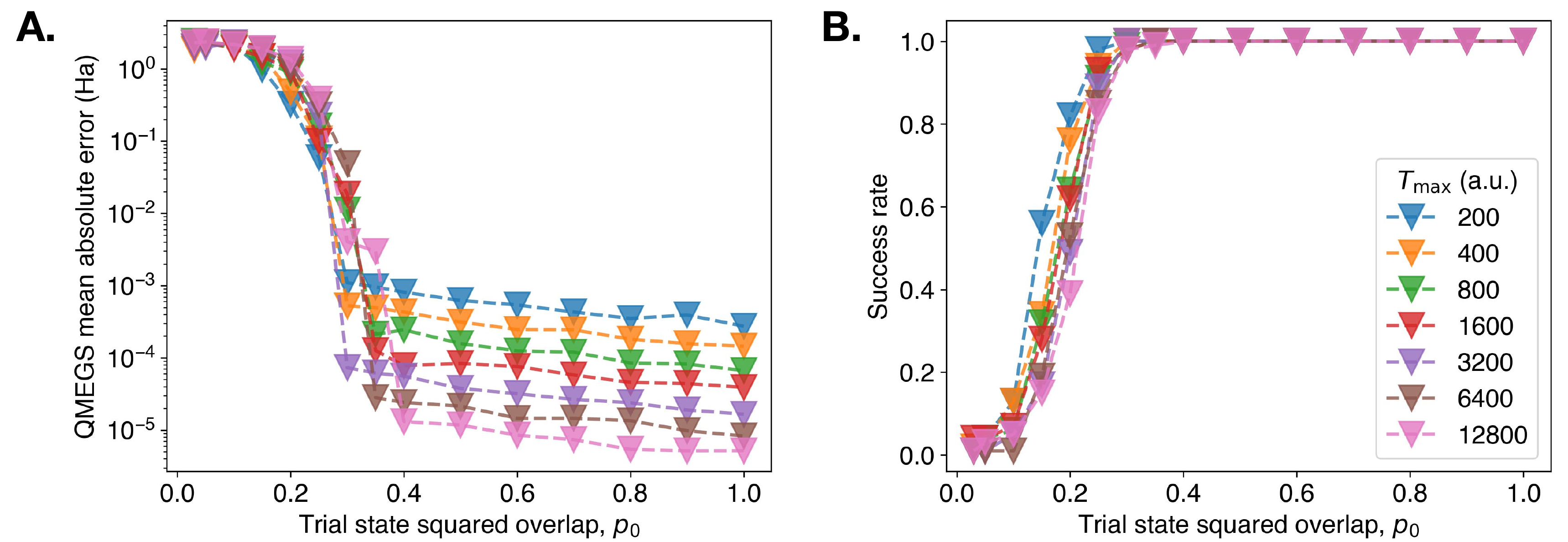}
\caption{Effects of trial state overlap on QMEGS performance, as investigated using the molecular Hamiltonian of O$_2$ STO-3G at $r=2.0$ Å and trial states with arbitrary ground state overlaps, $p_0$. A: QMEGS error as a function of trial state overlap, for different $T_{\max}$. Each point is the average of 100 independent simulations. B: Percentage of 100 QMEGS simulations for a given trial state overlap that met a binary success metric, here defined as error $\le 0.05$ Ha. Each line represents a different $T_{\max}$ value. }
\label{fig:overlaps}
\end{figure*}

This multireference trial state was produced using the non-orthogonal quantum eigensolver (NOQE) \cite{noqe}, which is a quantum-classical method that does not require any hybrid optimization of ansatz parameters, but instead solves a generalized eigenvalue problem within a subspace defined using dynamically correlated non-orthogonal reference states. 
In~\cite{noqe}, the NOQE solutions found for several small hydrogenic systems had high fidelity with the true eigenstates; 
however, we note that while the NOQE does provide a variational energy via its solution of the generalized energy eigenvalue equation, it is not designed to provide a guaranteed accuracy scaling with computational effort.
This suggests that phase estimation methods such as QMEGS could be good candidates for systematically and provably improving NOQE eigenenergies, by running QMEGS with trial states taken from the NOQE solution eigenvectors.

Figure~\ref{fig:fig_noqe} compares the performance of QMEGS and QPE on this problem of ground state energy estimation for the square H$_4$ molecule with stretched internuclear distances of $r=1.3$ Å in a minimal (STO-3G) basis ($M=36$, see Table~\ref{tab:si-molecules}) using the lowest NOQE solution eigenvector of Ref.~\cite{noqe} as a trial state. This NOQE state has a squared overlap of $p_0=0.998$ with the true ground eigenstate and an energy error marked with a horizontal gray line (pre-QMEGS or QPE). SI Fig.~\ref{fig:si-h4-g-plots} shows an example filter function signal for this NOQE initial state compared to that of a single UHF solution.

The left panel of Fig.~\ref{fig:fig_noqe} shows that with a sufficiently large value of $T_{\max}$, both QMEGS and QPE can improve upon the original trial state energy. However, there is once again a significant separation between the performance of QMEGS and of QPE, with QMEGS being able to attain a certain accuracy using shallower circuits. The right panel shows the performance of QMEGS and QPE as a function of T$_{total}$. Here QMEGS and QPE show more similar performance in terms of accuracy. 
For both QPE (observed) and QMEGS (extrapolated from the slope), we find that for this benchmark square H$_4$ system, both methods require on the order of T$_{total}=10^4$ a.u. to match the trial state energy coming from the NOQE solution, and then additional resources to improve upon this.

\subsection{Effects of trial state overlap}\label{ssec:overlaps}

The results presented so far have been generated using a range of trial state quality. For example, we were able to successfully estimate the ground state energy of H$_2$ with both RHF and UHF trial states, which had very different squared overlaps with the ground state at $r = 1.9$ Å, namely  $p_0=0.798$ and 0.563, respectively. Here we now investigate more systematically how the squared overlap of the trial state with the true ground eigenstate ($p_0$) affects the performance and scaling of QMEGS.

It is difficult to probe this effect systematically using trial states from standard quantum chemistry calculations,
owing to confounding factors. For example, if we continue the dissociation of H$_2$ to larger internuclear distances $r$, the squared overlap of the RHF trial state will continue to decrease. However, the spectrum also changes and a competing eigenvalue then approaches the ground state energy and grows in overlap magnitude. In order to separate out these other factors and focus on probing the effects of only the trial state squared overlap, we construct a set of arbitrary trial states for a given molecular Hamiltonian. These are not standard chemistry wavefunctions 
in the same way as an RHF or UHF approximation might be; rather, because we have access to the true eigenstates to perform the numerical simulations, we can simply construct trial states with arbitrary overlap profiles. 

Here we construct a set of these arbitrary trial states with specific ground state overlaps for the oxygen dimer, O$_2$, in a minimal STO-3G basis ($M=2025$, see Table~\ref{tab:si-molecules}) and examine the influence of the squared overlap $p_0$ on the QMEGS ground state energy estimation error. To probe solely the effects of overlap, all other factors -- including resource costs, method parameter settings, and the molecular Hamiltonian -- are kept constant across all QMEGS simulations in this subsection.

We begin by using the molecular Hamiltonian of the stretched O$_2$ molecule with an internuclear distance of 2.0 Å. 
In Figure~\ref{fig:overlaps}A we plot the average error of the QMEGS energy estimate as a function of squared overlap $p_0$ between the trial state and the true ground state  for different maximum circuit depths ($T_{\max}$), over a broad range of $p_0$, from $p_0=0.03$ to $p_0=1.0$. 
We observe that the accuracy does exhibit some correlation with the trial state quality, i.e., the error is seen to decrease as the squared overlap $p_0$ increases. 
However, we note that for $p_0 > 0.3$, this improvement is weak compared to the beneficial effect of increasing the maximum circuit depth, $T_{\max}$. Indeed, the improvement with $T_{\max}=200$ a.u. going from $p_0 = 0.3$ to $p_0 = 1.0$ 
can be achieved by staying at a squared overlap of $p_0 = 0.3$ but increasing the maximum evolution time to $T_{\max}=800$ a.u. We argue that this behavior is favorable overall, since precise trial state overlap is not known ahead of time and can be challenging to improve systematically without knowledge of the true eigenstates. $T_{\max}$ on the other hand, is something that is easily controlled and depends on the limits of the hardware being used rather than on the molecular system.

Returning to Figure~\ref{fig:overlaps}A, we see a dramatic and rapid change in QMEGS accuracy over the range of  $p_0 =0.2$-$0.35$. This effect is consistent across the range of values of $T_{\max}$. The scale of error in this range indicates at least some instances of QMEGS failure, where the method fails to identify the ground state energy to any meaningful degree. However, each point on this graph is an average of 100 independent QMEGS simulations, so we further examine this data in Figure~\ref{fig:overlaps}B using a binary success/failure metric. Using a generous error threshold of $0.05$ Ha, each point indicates the percentage of QMEGS simulations that succeed in identifying the ground state to within that accuracy. This more aptly demonstrates that there appears to be an actual threshold where, given the selected method parameters, QMEGS cannot identify the dominant eigenvalue. We see that this threshold is not always the same for simulations using different $T_{\max}$, and also depends on the choice of threshold. However, it is clear that under some combinations of parameter settings and very small trial state overlaps, there are instances in which QMEGS consistently fails, which call for further investigation.

\begin{figure}
\centering
\includegraphics[width=0.35\textwidth]{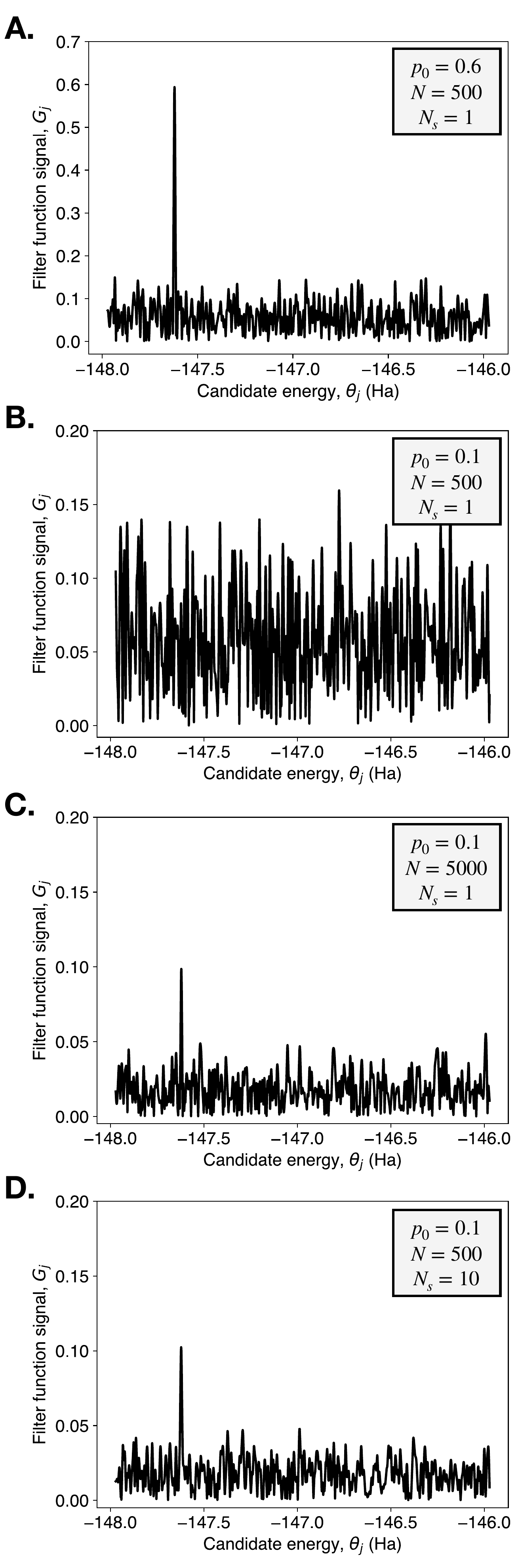}
\caption{Classical filter function signals generated with QMEGS ($T_{\max}=400$ a.u.) using the molecular Hamiltonian of O$_2$ STO-3G at $r=2.0$ Å and trial states constructed to have arbitrary squared overlap with the true ground eigenstate (see main text). Each panel denotes the squared overlap of the trial state ($p_0$), the number of samples ($N$), and the number of shots ($N_s$) used in that QMEGS simulation. A-B are selected as examples drawn from the “success" and “failure" regions of Figure~\ref{fig:overlaps}B, respectively. C-D show improvements upon B using different parameter settings.}
\label{fig:gplots}
\end{figure}

To better understand the success and failure of QMEGS in different settings, we examine the classical filter function signal described in Eq.~\ref{eq:g}, which is part of the post-processing of quantum circuit data. We first consider the plots in Figure~\ref{fig:gplots}A-B, which were selected from the right ($p_0=0.6$) and left ($p_0=0.1$) sides of the transition in Fig.~\ref{fig:overlaps}B, respectively.

We clearly 
see the presence of a distinct peak in the success case (Fig.~\ref{fig:gplots}A) and the lack of a peak 
in the case of failure (Fig.~\ref{fig:gplots}B). 
Although applying the entirety of the QMEGS procedure in both of these cases returns eigenvalue estimates, it is clear from this intermediate signal -- even without evaluating the error relative to exact solutions -- that we can be confident in the result of the first example in panel A but should 
disregard any output of the second example in panel B.
As discussed in Section~\ref{ssec:g_interpretation}, we can also tell from Figure~\ref{fig:gplots}B that in this case the squared overlap of the trial state with any eigenstate is unlikely to be greater than roughly 0.15, since there are several noise peaks at that height. 
This insight may inform us that our trial state is poorer than expected, and take us back to the question of finding a better one. However, there may be cases where we can expect this small squared overlap to still be meaningful. We now consider explicitly such situations with the goal of improving the detection threshold for trial states that have small squared overlap with the ground state.

\subsection{Strategies for trial states with small  overlap}\label{ssec:low_overlap}

We now address the question of how we can improve the success of QMEGS for trial states that have very small eigenstate overlap. As demonstrated in Section~\ref{ssec:overlaps} above,
this success is dependent on achieving a filter function signal for which the peak is taller than the baseline noise. This noise is due to the nature of finite sampling and limited shots, and can thus be mitigated by two independent strategies. However, both approaches require additional quantum resources, as we now discuss.

The first strategy is to increase the number of samples $N$, i.e., the number of different times sampled from $a_T(t)$ for the controlled time evolution in the Hadamard test circuits. 
This means that we are generating additional quantum data points ($Z_n$) to use in the post-processing step. 
As shown in Figure~\ref{fig:gplots}C, this has the desired effect relative to Fig.~\ref{fig:gplots}B. In this instance, increasing the number of samples by a factor of 10 reduces the noise baseline to $\sim0.04$, which allows for detection of the peak with height $\sim 0.11$. The increase in the number of samples can be adjusted, depending on the height of the peak that we are attempting to detect and the quantum resources available.

The second approach is to increase the number of shots $N_s$, i.e., the number of times the same Hadamard circuit is run for each specific value of $t_n$. This means that we are generating the same number of data points $Z_n$ as before, but each is now a higher-quality estimate. There is great room for improvement in this regard since the original QMEGS method was introduced as single-shot, which is the maximum shot noise limit (for $N_s=1$, $Z_n \in \{ \pm 1 \pm i\}$, see section~\ref{subsec:method}). In the original QMEGS work~\cite{qmegs}, increasing the number of circuit shots was not explicitly considered as a method parameter that could be varied, likely in an attempt to keep the quantum resources required by the algorithm low. All QMEGS results presented in this work so far have been obtained in this maximum shot noise limit of $N_s=1$. However, here we relax that condition and show in Figure~\ref{fig:gplots}D that increasing the number of shots by a factor of 10 relative to Fig.~\ref{fig:gplots}B improves detection of the small peak in the filter function signal similarly to increasing the number of different samples $N$. In this instance the noise baseline is reduced to about $\sim0.04$ which allows for unambiguous detection of the peak with height $\sim0.1$.

These results demonstrate that, at the cost of additional quantum resources, one can quite effectively resolve the energies of dominant modes using trial states with arbitrarily small squared overlaps. 
However, the additional resource costs required for this can be extreme -- increasing by orders of magnitude, even in the examples above -- so this may not always be a wise course of action. 
These results also show that analyzing the QMEGS classical filter function signal can allow one to estimate the squared overlap of the trial state with the true ground state, $p_0$, and make estimates about the scale of resources that might be needed for an accurate ground state energy estimation prior to actually using them. Additional large-scale QMEGS simulations quantifying baseline noise and the effects of shots vs samples are described in  SI Section\ref{si:ssec-samples-shots}.

\section{Improved protocol with application to blind molecular cases}\label{sec:blind_case}

After exploring the application of QMEGS to benchmark molecular cases for which the numerically exact (FCI) energies and eigenstates can be evaluated and compared, we turn to the critical question of how QMEGS should be best applied to “blind" molecular cases where the ground state is 
not known. This perspective is relevant to future settings where a fault-tolerant quantum computer is available, allowing the possibility of computing ground state energies of challenging molecules that lie beyond the reach of current classical electronic structure methods. Many practical and challenging aspects of quantum eigenvalue estimation methods become important in the blind case, which are not often discussed in detail. Here we undertake a thorough evaluation of the successes and difficulties of applying QMEGS in this crucial setting. 

First, we summarize four key features of QMEGS that make it particularly well-suited for application to blind molecular cases. We then present an improved QMEGS protocol designed for this purpose, after which we demonstrate the application of the new protocol by treating the ground state energy estimation of carbon monoxide, CO, as a blind case.

\subsection{Relevant QMEGS features}\label{ssec:observations}

\textit{1. Some instances of failure are obvious.}\\
As described in Section~\ref{ssec:g_interpretation}, 
assessing the filter function signal can help in deciding whether there is a clear dominant eigenmode whose energy can be reliably estimated. 
When there is no distinct peak, one should then not proceed with reporting the location of the maximum signal as an energy estimate, since it would likely be from the noise. Detection of this failure mode is important, although it is not the only possible way in which QMEGS could fail. If a trial state has unexpected overlap with eigenstate(s) other than that of the ground state, we could observe dominant peaks corresponding to energies other than that of the desired ground state. QMEGS itself would give no indication of failure in this case, but it is important to recognize that neither would methods such as textbook QPE. Overall, it is necessary to have a good trial state before undertaking any such overlap-based energy estimation algorithms. Any additional information about approximate ground or excited state energies that might come from classical sources or the trial state method could also act as safeguards against blindly accepting dominant excited state energies.

\textit{2. Trial state overlap estimate(s).}\\
As observed in Section~\ref{ssec:g_interpretation} and elaborated on in SI Sec.\ref{si:ssec-peak-height}, one can estimate the squared overlap of the trial state with dominant mode(s) by referencing the height(s) of the corresponding dominant peak(s) in the classical filter signal. This is useful in validating the trial state, in determining whether there might be multiple dominant modes, and also in possibly aborting attempts with very poor trial states before spending an inordinate amount of quantum resources. This last feature is made possible by the fact that if there is no distinct peak, the squared overlap of the trial state can be roughly upper-bounded by the height of the noise. Then if the noise threshold is already very small, this informs us of the trial state's poor quality.

\textit{3. Flexible parameter selection.}\\
The parameters of the QMEGS method inherently have some flexibility, but by observing the intermediate filter function signals (as discussed in Section~\ref{ssec:g_interpretation}) and adjusting accordingly (as illustrated in Section~\ref{ssec:demo}) it is straightforward to recover from instances where the initial parameter settings were insufficient to resolve the desired energy. Thus, the exact settings for a sufficiently accurate calculation
 are not required to be known precisely at the outset. Additionally, with tradeoffs between circuit depth, number of samples, and number of shots (see Section~\ref{ssec:guidelines} and SI Sec.\ref{si:ssec-samples-shots}), the parameter selections can be very adaptable to different quantum hardware constraints.

\textit{4. No shot is ever wasted.}\\
A wide variety of Hadamard test circuits, with different evolution times $t_n$, can be run over the course of applying QMEGS to a certain problem. However, no matter what the values of the final parameter selections are for a specific trial state, no circuit (shot) is ever wasted. Each circuit result can and should be included in the dataset $\{(t_n,Z_n) \}$ that is subjected to classical post-processing. An explicit demonstration of this will be presented in Section~\ref{ssec:demo} and is illustrated in Figure~\ref{fig:unknown_demo} below.

It is important to note that most of these useful features of QMEGS follow from the classical nature of the filter function signal, which allows for its explicit inspection, analysis, and interpretation.

\subsection{Modified QMEGS protocol for application to blind molecular energy estimation }\label{ssec:guidelines}

Taking these points and other observations from throughout this work into account, we now present a modified protocol for using QMEGS on fault-tolerant quantum hardware to estimate the ground state energy of a molecule for which exact solutions are not known. \\

Given access to a trial state $\ket{\psi}$,

\begin{enumerate}

\item Run QMEGS with conservative parameters: small number of samples $N$ and small maximum evolution time $T_{\max}$ (with standard single-shot $N_s=1$). 
\item Process the quantum data and inspect the filter function signal over a generous energy range.
\begin{enumerate}
    \item If there are distinct peak(s):
    \begin{enumerate}
        \item Take the location of the first peak as a (rough) estimate of the ground state energy, and its height as a rough estimate of the trial state's squared overlap with the ground state, $p_0$.\label{step2ia}
        \item Run additional circuits with larger $T_{\max}$ to improve the accuracy of the energy estimate, as possible, given hardware constraints. (One can also increase $N$ or $N_s$ to slightly improve accuracy if the maximum circuit depth $T_{\max}$ is constrained).
    \end{enumerate}
    \item If there are no distinct peak(s), consider extending the candidate energy range on which the classical filter function is evaluated. If that still does not reveal an expected peak:
    \begin{enumerate}
        \item{Take the noise level as an upper bound of the trial state's squared overlap with the true ground state.}
        \item Increase the number of samples $N$ (or, alternatively, the number of shots $N_s$) moderately; reprocess the data and reassess.
    \end{enumerate}
\end{enumerate}
\item If the calculations are still not successful, i.e., no distinct peaks are observed, and one is either not willing to spend more resources or has determined from the noise baseline that the trial state's squared overlap is too small to tolerate, given the larger number of resources required for smaller overlap: revisit the trial state $\ket{\psi}$ and try to improve it or find a better one.
\end{enumerate}

We note that in practice, one likely has an approximate ground state energy estimate from whichever method was used to find the trial state. This can then be used as an additional criteria for selecting the correct peak in Step~\ref{step2ia}.

\begin{figure*}
\centering
\includegraphics[width=1.0\textwidth]{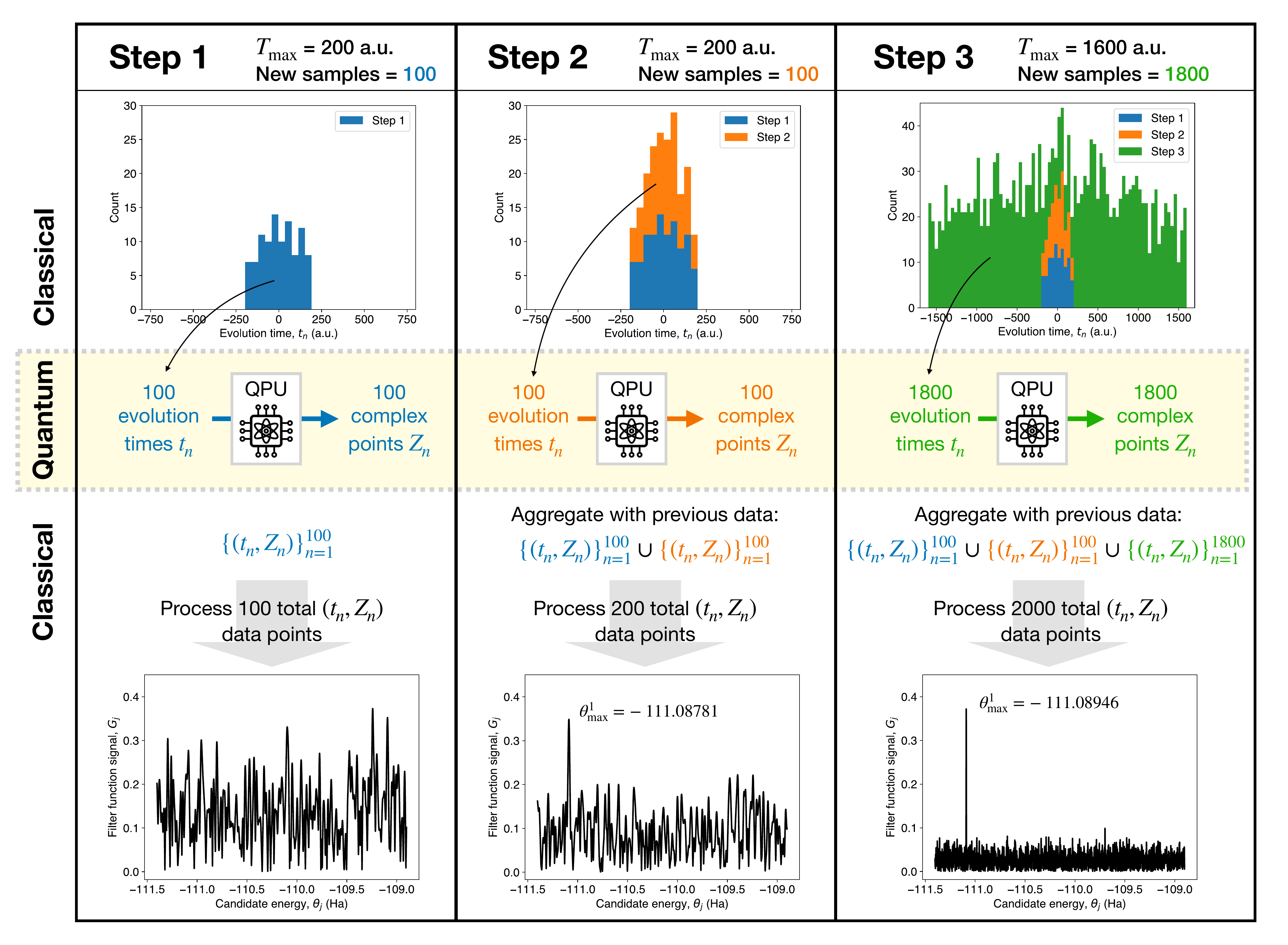}
\caption{ Demonstration of the improved QMEGS protocol outlined in Section~\ref{ssec:guidelines} used to estimate the molecular ground state energy of CO ($r=2.0$ Å) in an STO-3G basis. The system is treated as a “blind" case where no knowledge of the true ground eigenstate is used in the procedure. In each step the choice of maximum evolution time $T_{\max}$ and number of additional samples and reported at the top of each column. The stacked histograms show the distribution of evolution times from each step. After simulating the quantum circuits to obtain corresponding signals $Z_n$ for each new $t_n$, the results are aggregated with those from any previous steps and post-processed to give the filter-function signals shown at the bottom of each column. The precise candidate energy at which any peak maximum occurs is marked in Hartree. A close-up plot of the final peak in Step 3 is shown in SI Figure~\ref{fig:si-fig7-step3-zoom}.}
\label{fig:unknown_demo}
\end{figure*}

While it is impossible to guarantee that QMEGS will always be successful, we present this modified protocol here as an efficient strategy to determine the necessary method parameters required to obtain meaningful results in a blind molecular case, and to gain a degree of confidence (or lack thereof) in both the quality of the initial trial state and the QMEGS ground state energy estimate.

\subsection{Demonstration}\label{ssec:demo}

We now demonstrate the application of this protocol to estimating the ground state energy of the stretched CO molecule ($r=2.0$ Å) in the STO-3G basis ($M=14400$, see Table~\ref{tab:si-molecules}), treated as a “blind case." Although for the numerical simulations used in this paper the true eigenstates and eigenvalues are known, we treat 
the QMEGS procedure for this system separately from such information as much as possible. For example, we do not use the exact solutions during the process to evaluate errors or make other comparisons; rather, in treating it as a blind case we make choices about applying QMEGS based only on the filter signal plots. The intention is to mimic a future situation where one has access to fault-tolerant quantum hardware and wants to follow this procedure to estimate the ground state energy of a classically-intractable molecule.

The setup is as follows: we define the molecular electronic Hamiltonian for this system and assume that we can implement the Hadamard test circuit(s) from Figure~\ref{fig:fig1} on fault-tolerant hardware. We are provided with a trial state $\ket{\psi}$ that we can prepare, but know little about. For the sake of this demonstration, we will guarantee that it has nonzero overlap with the true ground state, and further that the ground state is the “most dominant" mode (i.e., $p_0 > p_{i\neq0}$). This second condition is not a strict requirement for QMEGS to succeed in ground state energy estimation and may be difficult to guarantee without prior knowledge of the exact eigenstates; however, it is generally seen as a desirable property of high-quality trial states. We are also given a generous candidate energy range that is guaranteed to contain the ground-state energy.

Using these components, we seek to estimate the ground-state energy using QMEGS and to see what else we might learn about the trial state $\ket{\psi}$ in the process. We follow the protocol presented in Section~\ref{ssec:guidelines} and outline several steps of the procedure in  Figure~\ref{fig:unknown_demo}.
We begin in Step 1 with a shallow circuit depth, $T_{\max}=200$ a.u., and only a few samples, $N=100$. We sample the 100 evolution times $t_n$ from the distribution defined in Eq.~\ref{eq:aT} and show these in the first histogram of Fig.~\ref{fig:unknown_demo} Step 1. For each $t_n$ we simulate the quantum circuits described in Figure~\ref{fig:fig1} and record the complex signal $Z_n$ defined in Eq.~\ref{eq:zn} (produced using 2 circuit shots, one for the real part and another for the imaginary component). Now with this set of evolution times and signals $\{(t_n, Z_n)\}_{n=1}^{100}$ we apply the classical post-processing described in~\ref{subsec:method} and show the result of Eq.~\ref{eq:g} in the bottom plot of Step 1. The filter signal does not show any clear peak, which informs us of at least two things: first, the squared overlap of our trial state is likely to be upper bounded by roughly 0.4; and second, we will need additional quantum samples to resolve the dominant mode(s). 

In Step 2 we maintain $T_{\max}=200$ a.u. and collect 100 additional time samples. The 100 new evolution times for this step are colored orange in the stacked histogram, and it is only these $t_n$ for which we simulate additional quantum circuits and record corresponding $Z_n$. This produces a new set of data pairs $\{(t_n, Z_n)\}_{n=1}^{100}$, which we aggregate with the set from Step 1 to give combined data $\{(t_n, Z_n)\}_{n=1}^{200}$. Post-processing these 200 data pairs together gives the plot at the bottom of Fig.~\ref{fig:unknown_demo} Step 2, where the filter signal shows a dominant peak at roughly $-111 $ Ha. Given the assumptions in our setup of this demonstration, we can record the precise location of the peak maximum $\theta_{\max}^1$ as an estimate of the ground state energy. However, as shown throughout previous parts of this work, using very shallow circuits (such as $T_{\max}=200$ a.u. here) limits the accuracy of the solution. We will seek to improve the accuracy of our estimate in the next step.

In Step 3 we choose a longer maximum circuit depth, $T_{\max}=1600$ a.u., to improve the QMEGS accuracy. This decision is motivated by results in SI Sec.\ref{si:ssec-tmax-scaling} showing that, across a variety of molecules and all with trial states $p_0 \approx 0.4$, a selection of $T_{\max}=1600$ a.u. would be expected to produce, on average, an estimate with error well below chemical accuracy. We sample 1800 new evolution times for this step: these are colored green in the stacked histogram at the top of Fig.~\ref{fig:unknown_demo} Step 3. Fewer short evolution times ($|t_n|\le200$ a.u.) will be used 
in this step, since we already have 200 data pairs from that range generated in Steps 1-2 (shown in blue and orange). After generating the new data in this step, $\{(t_n, Z_n)\}_{n=1}^{1800}$, we combine it with those from Steps 1 and 2 to give an aggregate set $\{(t_n, Z_n)\}_{n=1}^{2000}$. 

The bottom of Fig.~\ref{fig:unknown_demo} Step 3 shows the result of post-processing this combination of data from all three steps. The filter function signal shows that the peak corresponding to our dominant mode -- the ground state -- clearly stands out from the rest, and we can record its precise location $\theta_{\max}^1 = -111.08946$ Ha as our final energy estimate. We also learn from the height of the peak that the trial state $\ket{\psi}$ we were given likely has a squared overlap of around $p_0\approx0.36$ with the true ground eigenstate.

In a true blind case, this final peak position would be reported as our estimate for the ground state energy without knowing for sure how close it is. However, in this case we do actually have the exact (FCI) ground state energy ($-111.08956$ Ha) so we can use this to assess the QMEGS performance. We again emphasize that this analysis is only performed at the end and played no role in any of the decisions made in generating Fig.~\ref{fig:unknown_demo}. Nevertheless, reporting the energy errors for each step at the end is informative in helping us verify that the decisions we made about subsequent QMEGS methods parameters did indeed have the desired effects. 

Beginning with Step 1, we did not make any estimate since there was no clear peak. For the estimate reported in Step 2, the error was 1.75 mHa. Our final estimate reported in Step 3 had an error of 0.09 mHa. This improvement from Step 2 to Step 3 was the desired outcome of increasing the maximum Hamiltonian simulation time, $T_{\max}$, and aligns with the results reported throughout the paper. The final estimate is well within chemical accuracy (1.6 mHa) of the exact energy, and suggests that we could have used even fewer resources than in Step 3 if that is our accuracy requirement. 
However, this can be difficult to discern in a true blind case and, as noted in the discussion of Step 3, here we chose parameter settings that gave us high confidence in achieving chemical accuracy. A close-up comparison of the final peak from Step 3 is shown in SI Figure~\ref{fig:si-fig7-step3-zoom}.

\section{Discussion}\label{sec:discussion}

Here we complement the results presented thus far with the discussion of several additional aspects of this work. First, we consider the impact of the method modifications outlined in Sec.~\ref{subsec:modifications} on our results and their interpretation. Next, we elaborate on missing quantum costs that were not explicitly considered in this work. Finally, we make a direct comparison between the QMEGS and textbook QPE methods.

\subsection{Effects of QMEGS method modifications}\label{ssec:discussion-modifications}
In Sec.~\ref{subsec:modifications} 
 we outlined the two main modifications made in our work relative to the original QMEGS presentation of \cite{qmegs}.
 These included no constraint placed on the Hamiltonian spectral range, and an alternative truncated Gaussian distribution $a_T(t)$ (Eq. \eqref{eq:aT}) from which the evolution time samples are drawn. Now that we have presented our results using in all cases the modified method outlined in full in Sec.~\ref{subsec:method}, we revisit these decisions and discuss their impact.

We begin with our use of unscaled molecular Hamiltonians. As outlined previously, the original QMEGS work required each Hamiltonian to be rescaled such that its eigenvalues lie in 
$ [-\pi,\pi)$. This is a reasonable approach to take and is quite generally applicable. However, in our case each evolution time $t_n$ is drawn from a continuous distribution, rendering the constraint unnecessary since there is no aliasing in the signal. We suggest that, when possible, the raw Hamiltonian be used for QMEGS, since it keeps all parameters and results in atomic units rather than scaled ones, which can be unique to each molecule, basis set, and geometry. Additionally, this choice eliminates the need to accurately estimate the upper and lower bounds of the full electronic spectrum. Rather, we need only identify a range of energies from $b_0$ to $b_1$ over which we expect the dominant signals(s) to be observed. This is typically a more straightforward task, and if we choose the range erroneously, it can be extended at no additional quantum cost -- this is done entirely in the classical post-processing. Likewise, when using the protocol proposed in Sec.~\ref{ssec:guidelines} and demonstrated in Sec.~\ref{ssec:demo}, once we have identified the peak(s) of interest we could actually narrow our $[b_0,b_1]$ range in subsequent higher $T_{\max}$ steps to speed up the classical processing.

Our other change relates to the choice of time sampling distribution, $a_T(t)$. As explained in Sec.~\ref{subsec:modifications}, the original work \cite{qmegs} used a truncated Gaussian distribution defined with all truncated density allocated at $t=0$, whereas our definition in Eq. \eqref{eq:aT} uniformly rescales the truncated distribution to achieve unit density. Although in the limit of no truncation (i.e., truncation parameter $\gamma \rightarrow \infty$) both distributions become the same (a standard Gaussian), there are significant differences when using a finite truncation such as the value $\gamma=1$ used throughout this work. This difference is worth highlighting because our $a_T(t)$ definition does not align with that used in the original paper \cite{qmegs} throughout the proofs. (We note, however, that the empirical results of that work use our definition and do not match their own definition in the formal presentation and proofs.\footnote{Confirmed in private communication with the authors.})

We therefore emphasize that \emph{all} results of this paper, including the filter function signal interpretation, error scaling results, overlap behaviors, parameter relationships, noise reduction, and proposed blind case application protocol \emph{are specific to our $a_T(t)$ distribution definition} (Eq. \eqref{eq:aT}). We observe empirical evidence for Heisenberg-limited scaling using our definition and go as far as to \emph{recommend} that, for actual application and empirical use of QMEGS, our definition of the time-sampling distribution $a_T(t)$ be used. This is based on our ability to cleanly interpret the filter function signal which, as demonstrated throughout this work, is a crucial component of reliably applying the QMEGS method. In SI Sec.~\ref{si:ssec-time-dist} we provide several comparisons of our filter function signal with those using the original truncated Gaussian definition and remark on the differences.

\subsection{Costs not considered}\label{ssec:other-costs}

Throughout this work we made the choice to simplify several components of the quantum algorithms. These are: the implementation of controlled Hamiltonian simulation, the finding of appropriate trial states, 
and their preparation on quantum hardware. Although these choices were justified for the types of comparisons we focused on in this work, here we discuss each in more detail.

First, as outlined in Sec.~\ref{subsec:method} we assumed oracle access to controlled Hamiltonian simulation $e^{-i\hat{H}t_n/\hbar}$. 
We defined the metrics $T_{\max}$ and $T_{\text{total}}$, related to the maximum and total simulation times, respectively, as proxies for the simulation costs which allowed us to compare relative quantum costs between different methods and parameter settings. However, in order to obtain metrics related to absolute cost one would need to define an explicit implementation of the time evolution operator. This primitive is shared by many quantum algorithms and so is of wider interest to the field; there is a variety of work in the area \cite{katabarwa2024early,kivlichan2018quantum,motta2021low,campbell2018random,childs2012hamiltonian,cohn2021quantum,low2019hamiltonian,babbush2018encoding,lee2021even} to which we refer the interested reader.

The other two main assumptions both relate to the trial state. First, one needs to find a high-quality trial state, which in this case means it has significant overlap with the ground electronic eigenstate. The two classes of methods for finding trial states are broadly i) classical and ii) quantum, and we demonstrated examples of both approaches in this work. Section~\ref{ssec:mean_field} used very simple classical mean-field trial states that were adequate only because the system was very small. Ultimately, the goal of quantum computing for molecular electronic structure is to calculate the electronic energy (or energies) of molecules for which classical methods cannot attain sufficient accuracy. 
This also makes the task of classically generating good trial states for such systems very challenging. 
One possible strategy is to use quantum algorithms such as NOQE \cite{noqe} that do not possess the same accuracy guarantee of QMEGS or QPE, but that can generate good approximate eigenstates. These in turn can be used as trial states as demonstrated with the example in Sec.~\ref{ssec:noqe_trial}.
Given the uncertainty surrounding how high-quality trial states might be found for large, classically challenging molecules in the future, we have not included any possible quantum costs associated with this step in this work. This decision is further supported by the fact that most of the numerical experiments presented here are comparisons where each candidate method or set of method parameters assumes access to the same trial state.

The second aspect related to trial states is their preparation on quantum hardware. The only quantum cost we considered in Hadamard test and other circuits was that
of Hamiltonian simulation; however, in each instance the trial state must first be prepared in the system register. This is an important issue but one that depends on the previous question concerning the nature of good trial states for challenging systems. We therefore focused our investigation on how the QMGES performance depends on certain qualities of the trial states, such as the overlap with the true ground state (as explored in Sec.~\ref{ssec:overlaps}) and the number of dominant modes. The impact of neglecting state preparation costs in comparing QMEGS and QPE costs will be described in the next section.

The issue of finding and preparing high-quality trial states is not unique to QMEGS, but is rather a requirement shared by many other energy estimation algorithms. As such, it is an active area of research with ongoing developments \cite{berry2025rapid,oskarstateprep,fomichev2024initial,lee2023evaluating}. It is also possible that filtering techniques \cite{fomichev2024initial,lintong2022} could be used to improve trial states that otherwise may not be quite good enough. It will be particularly interesting in the future to see whether classical or quantum-based trial states are sufficient for challenging molecular systems of chemical interest, and of what specific type.

\subsection{Comparison with QPE}\label{ssec:qpe_comparison}
 
The main goal of this work has been to explore the use of QMEGS for molecular electronic structure.
To make a full assessment of the potential of QMEGS, we now make some comparisons with the basic textbook version of quantum phase estimation (QPE), to highlight the main differences in approach as well as certain advantages and disadvantages of QMEGS.

By construction, QMEGS requires shallower circuits and fewer qubits than QPE.
In this work, we consider the evolution time $t_n$ of controlled Hamiltonian simulation(s) to be the dominating circuit cost for QPE, excluding the quantum Fourier transform component of textbook QPE, which can in principle also be replaced using methods such as \cite{griffiths1996semiclassical}. 
The results shown in Sections~\ref{ssec:mean_field} and~\ref{ssec:noqe_trial} confirm that $T_{\max}$, a proxy for maximum individual circuit depth, for QMEGS is much lower than that required by QPE to achieve the same accuracy. The results also demonstrate that in terms of T$_{total}$, which takes into account circuit repetitions, the costs of the two methods are more similar, with perhaps a slight QMEGS advantage for certain method parameter choices. 
This highlights the fact that that although the overall cost of QMEGS might not be significantly less than that of QPE, the main benefit in terms of resources comes from the use of shallower circuits, which may enable its use on earlier versions of fault-tolerant hardware.

In addition to shallower circuits, QMEGS is also more adaptable to other quantum hardware constraints. The main accuracy improvements come from increased circuit depth ($T_{\max}$). However, if the circuit depth is limited, then accuracy can also be (albeit more weakly) improved by increasing the number of samples $N$ and/or shots $N_s$. QMEGS is also flexible and adaptable in terms of method parameter selection. As described in detail throughout Section~\ref{sec:blind_case}, it is possible to choose conservative method parameters and to then loop in feedback from classical post-processing to enable the further refinement of quantities such as the total number of samples.

This is in direct contrast to QPE, where the circuit width and depth are set ahead of time based on the number of bits desired in the energy estimate, and cannot be combined straightforwardly with data made under alternative selections. QPE also requires an advance estimate of the value of the squared overlap ($p_0$) between the trial state and the true ground state, which informs how many times the circuit should be run. If the estimate is poor and consequently the circuit is not run enough times, the ground state energy may never be observed and QPE could provide an incorrect energy. QMEGS is less likely to fail silently in this way, since the peak height in the post-processing signal can give both an estimate of (or upper bound on) the squared overlap of the trial state with its dominant mode and an indication of “confidence" for certain settings according to the noise baseline, as discussed in more detail in Section~\ref{ssec:g_interpretation}.

Another useful comparison with QPE arises in analysis of the quantum resource demands of trial state preparation. Throughout this work, we assumed the existence of trial state preparation oracles at no cost, in order to compare the quantum resources required for the Hamiltonian simulation in both methods. However, given some fixed cost to prepare a given trial state $\ket{\psi}$ once, the total state preparation costs can differ greatly between QMEGS and QPE. QMEGS uses shallower circuits than QPE, but this comes at the cost of additional repetitions. Each repetition requires preparing the trial state, and so the total state preparation cost is expected to be significantly larger for QMEGS than for QPE. In practice, this difference may not be a significant cost compared to that of implementing controlled Hamiltonian simulation. However, if a very complex trial state has a very costly preparation routine, the number of circuit repetitions could become a significant consideration and a possible reason to prefer QPE. We note, however, that if the state preparation circuit is very long, QMEGS could still be preferred in a setting where the total circuit depth of state preparation combined with QPE is prohibitive based on hardware constraints. 

Finally, we note a strong advantage of QMEGS that was demonstrated in this work but not explored in detail, which is the capability, in principle, for simultaneous \emph{multiple} eigenvalue estimation. 
However, in practice, the requirement that the trial state must have sufficient overlap with all desired eigenstates can be difficult to achieve.
In order to purposefully target multiple eigenvalues, it is likely that a trial state would need to be constructed as a linear combination of several trial states that individually target different eigenstates. 
This could then exacerbate possible issues related to expensive state preparation routines 
compounding the QMEGS cost due to its many repetitions.

\section{Summary and Outlook}\label{sec:conclusions}

In this work, we explored the application of the QMEGS method to ground-state energy estimation of molecular systems. We demonstrated that for small systems employing both mean-field and multi-reference trial states, the numerical QMEGS simulations empirically follow the expected Heisenberg-limited scaling with respect to the improvement of accuracy when increasing  both the depth of the circuits $T_{\max}$ and the total circuit resources $T_{\text{total}}$. 
We also showed that compared to textbook QPE, QMEGS achieves similar accuracy with much shallower circuits but roughly equivalent total simulation time. 

We investigated the effects of trial state overlap on the accuracy of QMEGS ground state energy estimation by preparing a range of states with different overlaps for the same molecular Hamiltonian. 
These results showed that although there are some accuracy improvements for trial states with very large overlaps, the error is more strongly controlled by $T_{\max}$. This is encouraging since in a real use case, one might not be able to easily increase the overlap of a trial state, but $T_{\max}$ is something that can be controlled directly.

During our investigation of the dependence of QMEGS performance on trial state overlap, we observed a threshold for all $T_{\max}$ where, for trial states with very small ground state overlaps, QMEGS never recovered the energy with any meaningful accuracy. 
To uncover the reason for this, we investigated several instances of the filter function signal generated during classical post-processing. We showed that interpreting these plots allows us to 1) determine how many dominant modes we can estimate, 2) assign rough estimates of (or in a worst case, upper bounds on) the squared overlap(s) of the trial state with dominant mode(s), and 3) determine how confident we are in the resulting energy estimation, based on the relative peak height compared to the surrounding noise. 
Using these insights, we proposed two approaches for decreasing the noisy baseline to improve QMEGS detection of trial states with very small overlaps: increasing the number of independent samples $N$, or increasing the number of shots $N_s$ per quantum data point $Z_n$.

We then analyzed the problem of using QMEGS on future quantum hardware to estimate the ground state energy of molecules that lie beyond the reach of classical methods. In the setting of this “blind case", we carefully considered how to best approach applying QMEGS and presented a modified QMEGS protocol for choosing which sets of circuits to run and how to make subsequent decisions based on the intermediate filter function signal. We applied our modified procedure to a small example and demonstrated that QMEGS is adaptable and flexible, and that optimal parameter selections can be achieved adaptively from intermediate data, instead of being determined before starting. 

We also discussed some important quantum costs not considered explicitly in our work, namely implementing the controlled Hamiltonian simulation oracle and the issue of finding and preparing good trial states. Whether and how we might be able to find high-quality trial states for large, classically intractable molecules is a key open question which is also relevant to other energy estimation algorithms. Finally, we made some comparisons between QMEGS and textbook QPE, which revealed that QMEGS gains the most relative advantage in regimes where circuit depth may be limited. This could possibly enable QMEGS to be realized sooner on early fault-tolerant hardware.

In this work, we have focused primarily on the task of ground state energy estimation. However, QMEGS is able to simultaneously estimate multiple energies, given a trial state that has overlap with all associated eigenstates. There is also no specific constraint that the ground state must be included, so QMEGS could also be used to target individual excited states (an “inner eigenvalue" problem). These tasks would be interesting to explore in more detail, in conjunction with the question of optimal preparation of molecular trial states with multiple targeted dominant modes.

Together with explicit state preparation routines, it would also be valuable to perform detailed end-to-end resource estimates for specific systems and implementations of the Hamiltonian simulation oracle, and to compare these with corresponding estimates for other early fault-tolerant energy estimation approaches, e.g., as in Ref.~\cite{nelson2024assessment}. Detailed resource estimates for molecules of interest would also help us better understand where in the range of fault-tolerant hardware requirements QMEGS falls in practice and what might be achievable in the nearer future.

\section{Acknowledgments}
The authors thank Zhiyan Ding and Lin Lin for helpful discussions.
This work was supported by the U.S. Department of Energy, Office of Science, Office of Advanced Scientific Computing Research under Award Number DE-SC0025526. Part of this research was performed while W.M.B. was visiting the Institute for Pure and Applied Mathematics (IPAM), which is supported by the National Science Foundation NSF Grant No. DMS-1925919. W.M.B. is supported by the NSF Graduate Research Fellowship Program under Grant No. DGE-2146752. Any opinions, findings, and conclusions or recommendations expressed in this material are those of the authors and do not necessarily reflect the views of the National Science Foundation.

No AI was used at any stage in the creation or preparation of this work.

\bibliography{refs}{}

\begin{thebibliography}{43}%
\makeatletter
\providecommand \@ifxundefined [1]{%
 \@ifx{#1\undefined}
}%
\providecommand \@ifnum [1]{%
 \ifnum #1\expandafter \@firstoftwo
 \else \expandafter \@secondoftwo
 \fi
}%
\providecommand \@ifx [1]{%
 \ifx #1\expandafter \@firstoftwo
 \else \expandafter \@secondoftwo
 \fi
}%
\providecommand \natexlab [1]{#1}%
\providecommand \enquote  [1]{``#1''}%
\providecommand \bibnamefont  [1]{#1}%
\providecommand \bibfnamefont [1]{#1}%
\providecommand \citenamefont [1]{#1}%
\providecommand \href@noop [0]{\@secondoftwo}%
\providecommand \href [0]{\begingroup \@sanitize@url \@href}%
\providecommand \@href[1]{\@@startlink{#1}\@@href}%
\providecommand \@@href[1]{\endgroup#1\@@endlink}%
\providecommand \@sanitize@url [0]{\catcode `\\12\catcode `\$12\catcode `\&12\catcode `\#12\catcode `\^12\catcode `\_12\catcode `\%12\relax}%
\providecommand \@@startlink[1]{}%
\providecommand \@@endlink[0]{}%
\providecommand \url  [0]{\begingroup\@sanitize@url \@url }%
\providecommand \@url [1]{\endgroup\@href {#1}{\urlprefix }}%
\providecommand \urlprefix  [0]{URL }%
\providecommand \Eprint [0]{\href }%
\providecommand \doibase [0]{https://doi.org/}%
\providecommand \selectlanguage [0]{\@gobble}%
\providecommand \bibinfo  [0]{\@secondoftwo}%
\providecommand \bibfield  [0]{\@secondoftwo}%
\providecommand \translation [1]{[#1]}%
\providecommand \BibitemOpen [0]{}%
\providecommand \bibitemStop [0]{}%
\providecommand \bibitemNoStop [0]{.\EOS\space}%
\providecommand \EOS [0]{\spacefactor3000\relax}%
\providecommand \BibitemShut  [1]{\csname bibitem#1\endcsname}%
\let\auto@bib@innerbib\@empty
\bibitem [{\citenamefont {Kitaev}(1995)}]{Kitaev1995QuantumMA}%
  \BibitemOpen
  \bibfield  {author} {\bibinfo {author} {\bibfnamefont {A.~Y.}\ \bibnamefont {Kitaev}},\ }\bibfield  {title} {\bibinfo {title} {{Quantum measurements and the Abelian Stabilizer Problem}},\ }\href {https://api.semanticscholar.org/CorpusID:17023060} {\bibfield  {journal} {\bibinfo  {journal} {Electron. Colloquium Comput. Complex.}\ }\textbf {\bibinfo {volume} {TR96}} (\bibinfo {year} {1995})}\BibitemShut {NoStop}%
\bibitem [{\citenamefont {Berry}\ \emph {et~al.}(2009)\citenamefont {Berry}, \citenamefont {Higgins}, \citenamefont {Bartlett}, \citenamefont {Mitchell}, \citenamefont {Pryde},\ and\ \citenamefont {Wiseman}}]{berry2009perform}%
  \BibitemOpen
  \bibfield  {author} {\bibinfo {author} {\bibfnamefont {D.~W.}\ \bibnamefont {Berry}}, \bibinfo {author} {\bibfnamefont {B.~L.}\ \bibnamefont {Higgins}}, \bibinfo {author} {\bibfnamefont {S.~D.}\ \bibnamefont {Bartlett}}, \bibinfo {author} {\bibfnamefont {M.~W.}\ \bibnamefont {Mitchell}}, \bibinfo {author} {\bibfnamefont {G.~J.}\ \bibnamefont {Pryde}},\ and\ \bibinfo {author} {\bibfnamefont {H.~M.}\ \bibnamefont {Wiseman}},\ }\bibfield  {title} {\bibinfo {title} {{How to perform the most accurate possible phase measurements}},\ }\href@noop {} {\bibfield  {journal} {\bibinfo  {journal} {Physical Review A—Atomic, Molecular, and Optical Physics}\ }\textbf {\bibinfo {volume} {80}},\ \bibinfo {pages} {052114} (\bibinfo {year} {2009})}\BibitemShut {NoStop}%
\bibitem [{\citenamefont {Higgins}\ \emph {et~al.}(2007)\citenamefont {Higgins}, \citenamefont {Berry}, \citenamefont {Bartlett}, \citenamefont {Wiseman},\ and\ \citenamefont {Pryde}}]{higgins2007entanglement}%
  \BibitemOpen
  \bibfield  {author} {\bibinfo {author} {\bibfnamefont {B.~L.}\ \bibnamefont {Higgins}}, \bibinfo {author} {\bibfnamefont {D.~W.}\ \bibnamefont {Berry}}, \bibinfo {author} {\bibfnamefont {S.~D.}\ \bibnamefont {Bartlett}}, \bibinfo {author} {\bibfnamefont {H.~M.}\ \bibnamefont {Wiseman}},\ and\ \bibinfo {author} {\bibfnamefont {G.~J.}\ \bibnamefont {Pryde}},\ }\bibfield  {title} {\bibinfo {title} {{Entanglement-free Heisenberg-limited phase estimation}},\ }\href@noop {} {\bibfield  {journal} {\bibinfo  {journal} {Nature}\ }\textbf {\bibinfo {volume} {450}},\ \bibinfo {pages} {393} (\bibinfo {year} {2007})}\BibitemShut {NoStop}%
\bibitem [{\citenamefont {Knill}\ \emph {et~al.}(2007)\citenamefont {Knill}, \citenamefont {Ortiz},\ and\ \citenamefont {Somma}}]{knill2007optimal}%
  \BibitemOpen
  \bibfield  {author} {\bibinfo {author} {\bibfnamefont {E.}~\bibnamefont {Knill}}, \bibinfo {author} {\bibfnamefont {G.}~\bibnamefont {Ortiz}},\ and\ \bibinfo {author} {\bibfnamefont {R.~D.}\ \bibnamefont {Somma}},\ }\bibfield  {title} {\bibinfo {title} {{Optimal quantum measurements of expectation values of observables}},\ }\href@noop {} {\bibfield  {journal} {\bibinfo  {journal} {Physical Review A—Atomic, Molecular, and Optical Physics}\ }\textbf {\bibinfo {volume} {75}},\ \bibinfo {pages} {012328} (\bibinfo {year} {2007})}\BibitemShut {NoStop}%
\bibitem [{\citenamefont {Poulin}\ and\ \citenamefont {Wocjan}(2009)}]{poulin2009sampling}%
  \BibitemOpen
  \bibfield  {author} {\bibinfo {author} {\bibfnamefont {D.}~\bibnamefont {Poulin}}\ and\ \bibinfo {author} {\bibfnamefont {P.}~\bibnamefont {Wocjan}},\ }\bibfield  {title} {\bibinfo {title} {{Sampling from the thermal quantum Gibbs state and evaluating partition functions with a quantum computer}},\ }\href@noop {} {\bibfield  {journal} {\bibinfo  {journal} {Physical review letters}\ }\textbf {\bibinfo {volume} {103}},\ \bibinfo {pages} {220502} (\bibinfo {year} {2009})}\BibitemShut {NoStop}%
\bibitem [{\citenamefont {Nagaj}\ \emph {et~al.}(2009)\citenamefont {Nagaj}, \citenamefont {Wocjan},\ and\ \citenamefont {Zhang}}]{nagaj2009fast}%
  \BibitemOpen
  \bibfield  {author} {\bibinfo {author} {\bibfnamefont {D.}~\bibnamefont {Nagaj}}, \bibinfo {author} {\bibfnamefont {P.}~\bibnamefont {Wocjan}},\ and\ \bibinfo {author} {\bibfnamefont {Y.}~\bibnamefont {Zhang}},\ }\bibfield  {title} {\bibinfo {title} {{Fast amplification of QMA}},\ }\href@noop {} {\bibfield  {journal} {\bibinfo  {journal} {arXiv preprint arXiv:0904.1549}\ } (\bibinfo {year} {2009})}\BibitemShut {NoStop}%
\bibitem [{\citenamefont {Nielsen}\ and\ \citenamefont {Chuang}(2000)}]{nielsen2010quantum}%
  \BibitemOpen
  \bibfield  {author} {\bibinfo {author} {\bibfnamefont {M.~A.}\ \bibnamefont {Nielsen}}\ and\ \bibinfo {author} {\bibfnamefont {I.~L.}\ \bibnamefont {Chuang}},\ }\href@noop {} {\emph {\bibinfo {title} {{Quantum computation and quantum information}}}}\ (\bibinfo  {publisher} {Cambridge University Press},\ \bibinfo {year} {2000})\BibitemShut {NoStop}%
\bibitem [{\citenamefont {Lu}\ \emph {et~al.}(2021)\citenamefont {Lu}, \citenamefont {Ba{\~n}uls},\ and\ \citenamefont {Cirac}}]{lu2021algorithms}%
  \BibitemOpen
  \bibfield  {author} {\bibinfo {author} {\bibfnamefont {S.}~\bibnamefont {Lu}}, \bibinfo {author} {\bibfnamefont {M.~C.}\ \bibnamefont {Ba{\~n}uls}},\ and\ \bibinfo {author} {\bibfnamefont {J.~I.}\ \bibnamefont {Cirac}},\ }\bibfield  {title} {\bibinfo {title} {{Algorithms for quantum simulation at finite energies}},\ }\href@noop {} {\bibfield  {journal} {\bibinfo  {journal} {PRX quantum}\ }\textbf {\bibinfo {volume} {2}},\ \bibinfo {pages} {020321} (\bibinfo {year} {2021})}\BibitemShut {NoStop}%
\bibitem [{\citenamefont {O’Brien}\ \emph {et~al.}(2021)\citenamefont {O’Brien}, \citenamefont {Polla}, \citenamefont {Rubin}, \citenamefont {Huggins}, \citenamefont {McArdle}, \citenamefont {Boixo}, \citenamefont {McClean},\ and\ \citenamefont {Babbush}}]{o2021error}%
  \BibitemOpen
  \bibfield  {author} {\bibinfo {author} {\bibfnamefont {T.~E.}\ \bibnamefont {O’Brien}}, \bibinfo {author} {\bibfnamefont {S.}~\bibnamefont {Polla}}, \bibinfo {author} {\bibfnamefont {N.~C.}\ \bibnamefont {Rubin}}, \bibinfo {author} {\bibfnamefont {W.~J.}\ \bibnamefont {Huggins}}, \bibinfo {author} {\bibfnamefont {S.}~\bibnamefont {McArdle}}, \bibinfo {author} {\bibfnamefont {S.}~\bibnamefont {Boixo}}, \bibinfo {author} {\bibfnamefont {J.~R.}\ \bibnamefont {McClean}},\ and\ \bibinfo {author} {\bibfnamefont {R.}~\bibnamefont {Babbush}},\ }\bibfield  {title} {\bibinfo {title} {{Error mitigation via verified phase estimation}},\ }\href@noop {} {\bibfield  {journal} {\bibinfo  {journal} {PRX quantum}\ }\textbf {\bibinfo {volume} {2}},\ \bibinfo {pages} {020317} (\bibinfo {year} {2021})}\BibitemShut {NoStop}%
\bibitem [{\citenamefont {Dob{\v{s}}{\'\i}{\v{c}}ek}\ \emph {et~al.}(2007)\citenamefont {Dob{\v{s}}{\'\i}{\v{c}}ek}, \citenamefont {Johansson}, \citenamefont {Shumeiko},\ and\ \citenamefont {Wendin}}]{dobsicek2007ipe}%
  \BibitemOpen
  \bibfield  {author} {\bibinfo {author} {\bibfnamefont {M.}~\bibnamefont {Dob{\v{s}}{\'\i}{\v{c}}ek}}, \bibinfo {author} {\bibfnamefont {G.}~\bibnamefont {Johansson}}, \bibinfo {author} {\bibfnamefont {V.}~\bibnamefont {Shumeiko}},\ and\ \bibinfo {author} {\bibfnamefont {G.}~\bibnamefont {Wendin}},\ }\bibfield  {title} {\bibinfo {title} {{Arbitrary accuracy iterative quantum phase estimation algorithm using a single ancillary qubit: A two-qubit benchmark}},\ }\href@noop {} {\bibfield  {journal} {\bibinfo  {journal} {Physical Review A—Atomic, Molecular, and Optical Physics}\ }\textbf {\bibinfo {volume} {76}},\ \bibinfo {pages} {030306} (\bibinfo {year} {2007})}\BibitemShut {NoStop}%
\bibitem [{\citenamefont {Ni}\ \emph {et~al.}(2023)\citenamefont {Ni}, \citenamefont {Li},\ and\ \citenamefont {Ying}}]{ni2023rpe}%
  \BibitemOpen
  \bibfield  {author} {\bibinfo {author} {\bibfnamefont {H.}~\bibnamefont {Ni}}, \bibinfo {author} {\bibfnamefont {H.}~\bibnamefont {Li}},\ and\ \bibinfo {author} {\bibfnamefont {L.}~\bibnamefont {Ying}},\ }\bibfield  {title} {\bibinfo {title} {{On low-depth algorithms for quantum phase estimation}},\ }\href@noop {} {\bibfield  {journal} {\bibinfo  {journal} {Quantum}\ }\textbf {\bibinfo {volume} {7}},\ \bibinfo {pages} {1165} (\bibinfo {year} {2023})}\BibitemShut {NoStop}%
\bibitem [{\citenamefont {Li}\ \emph {et~al.}(2023)\citenamefont {Li}, \citenamefont {Ni},\ and\ \citenamefont {Ying}}]{li2023adaptive}%
  \BibitemOpen
  \bibfield  {author} {\bibinfo {author} {\bibfnamefont {H.}~\bibnamefont {Li}}, \bibinfo {author} {\bibfnamefont {H.}~\bibnamefont {Ni}},\ and\ \bibinfo {author} {\bibfnamefont {L.}~\bibnamefont {Ying}},\ }\bibfield  {title} {\bibinfo {title} {{Adaptive low-depth quantum algorithms for robust multiple-phase estimation}},\ }\href@noop {} {\bibfield  {journal} {\bibinfo  {journal} {Physical Review A}\ }\textbf {\bibinfo {volume} {108}},\ \bibinfo {pages} {062408} (\bibinfo {year} {2023})}\BibitemShut {NoStop}%
\bibitem [{\citenamefont {Ding}\ and\ \citenamefont {Lin}(2023{\natexlab{a}})}]{qcels}%
  \BibitemOpen
  \bibfield  {author} {\bibinfo {author} {\bibfnamefont {Z.}~\bibnamefont {Ding}}\ and\ \bibinfo {author} {\bibfnamefont {L.}~\bibnamefont {Lin}},\ }\bibfield  {title} {\bibinfo {title} {{Even shorter quantum circuit for phase estimation on early fault-tolerant quantum computers with applications to ground-state energy estimation}},\ }\href@noop {} {\bibfield  {journal} {\bibinfo  {journal} {PRX Quantum}\ }\textbf {\bibinfo {volume} {4}},\ \bibinfo {pages} {020331} (\bibinfo {year} {2023}{\natexlab{a}})}\BibitemShut {NoStop}%
\bibitem [{\citenamefont {Ding}\ and\ \citenamefont {Lin}(2023{\natexlab{b}})}]{mmqcels}%
  \BibitemOpen
  \bibfield  {author} {\bibinfo {author} {\bibfnamefont {Z.}~\bibnamefont {Ding}}\ and\ \bibinfo {author} {\bibfnamefont {L.}~\bibnamefont {Lin}},\ }\bibfield  {title} {\bibinfo {title} {{Simultaneous estimation of multiple eigenvalues with short-depth quantum circuit on early fault-tolerant quantum computers}},\ }\href@noop {} {\bibfield  {journal} {\bibinfo  {journal} {Quantum}\ }\textbf {\bibinfo {volume} {7}},\ \bibinfo {pages} {1136} (\bibinfo {year} {2023}{\natexlab{b}})}\BibitemShut {NoStop}%
\bibitem [{\citenamefont {Wang}\ \emph {et~al.}(2023)\citenamefont {Wang}, \citenamefont {Fran{\c{c}}a}, \citenamefont {Zhang}, \citenamefont {Zhu},\ and\ \citenamefont {Johnson}}]{wang2023quantum}%
  \BibitemOpen
  \bibfield  {author} {\bibinfo {author} {\bibfnamefont {G.}~\bibnamefont {Wang}}, \bibinfo {author} {\bibfnamefont {D.~S.}\ \bibnamefont {Fran{\c{c}}a}}, \bibinfo {author} {\bibfnamefont {R.}~\bibnamefont {Zhang}}, \bibinfo {author} {\bibfnamefont {S.}~\bibnamefont {Zhu}},\ and\ \bibinfo {author} {\bibfnamefont {P.~D.}\ \bibnamefont {Johnson}},\ }\bibfield  {title} {\bibinfo {title} {{Quantum algorithm for ground state energy estimation using circuit depth with exponentially improved dependence on precision}},\ }\href@noop {} {\bibfield  {journal} {\bibinfo  {journal} {Quantum}\ }\textbf {\bibinfo {volume} {7}},\ \bibinfo {pages} {1167} (\bibinfo {year} {2023})}\BibitemShut {NoStop}%
\bibitem [{\citenamefont {Ding}\ \emph {et~al.}(2024)\citenamefont {Ding}, \citenamefont {Li}, \citenamefont {Lin}, \citenamefont {Ni}, \citenamefont {Ying},\ and\ \citenamefont {Zhang}}]{qmegs}%
  \BibitemOpen
  \bibfield  {author} {\bibinfo {author} {\bibfnamefont {Z.}~\bibnamefont {Ding}}, \bibinfo {author} {\bibfnamefont {H.}~\bibnamefont {Li}}, \bibinfo {author} {\bibfnamefont {L.}~\bibnamefont {Lin}}, \bibinfo {author} {\bibfnamefont {H.}~\bibnamefont {Ni}}, \bibinfo {author} {\bibfnamefont {L.}~\bibnamefont {Ying}},\ and\ \bibinfo {author} {\bibfnamefont {R.}~\bibnamefont {Zhang}},\ }\bibfield  {title} {\bibinfo {title} {{Quantum Multiple Eigenvalue Gaussian filtered Search: an efficient and versatile quantum phase estimation method}},\ }\href@noop {} {\bibfield  {journal} {\bibinfo  {journal} {Quantum}\ }\textbf {\bibinfo {volume} {8}},\ \bibinfo {pages} {1487} (\bibinfo {year} {2024})}\BibitemShut {NoStop}%
\bibitem [{\citenamefont {Tubman}\ \emph {et~al.}(2020)\citenamefont {Tubman}, \citenamefont {Freeman}, \citenamefont {Levine}, \citenamefont {Hait}, \citenamefont {Head-Gordon},\ and\ \citenamefont {Whaley}}]{Tubman2020_JCTC_2139}%
  \BibitemOpen
  \bibfield  {author} {\bibinfo {author} {\bibfnamefont {N.~M.}\ \bibnamefont {Tubman}}, \bibinfo {author} {\bibfnamefont {C.~D.}\ \bibnamefont {Freeman}}, \bibinfo {author} {\bibfnamefont {D.~S.}\ \bibnamefont {Levine}}, \bibinfo {author} {\bibfnamefont {D.}~\bibnamefont {Hait}}, \bibinfo {author} {\bibfnamefont {M.}~\bibnamefont {Head-Gordon}},\ and\ \bibinfo {author} {\bibfnamefont {K.~B.}\ \bibnamefont {Whaley}},\ }\bibfield  {title} {\bibinfo {title} {{Modern Approaches to Exact Diagonalization and Selected Configuration Interaction with the Adaptive Sampling CI Method}},\ }\href {https://doi.org/10.1021/acs.jctc.8b00536} {\bibfield  {journal} {\bibinfo  {journal} {J. Chem. Theory Comput.}\ }\textbf {\bibinfo {volume} {16}},\ \bibinfo {pages} {2139} (\bibinfo {year} {2020})}\BibitemShut {NoStop}%
\bibitem [{\citenamefont {Shayit}\ \emph {et~al.}(2025)\citenamefont {Shayit}, \citenamefont {Liao}, \citenamefont {Upadhyay}, \citenamefont {Hu}, \citenamefont {Zhang}, \citenamefont {DePrince~III}, \citenamefont {Yang},\ and\ \citenamefont {Li}}]{shayit2025numerically}%
  \BibitemOpen
  \bibfield  {author} {\bibinfo {author} {\bibfnamefont {A.}~\bibnamefont {Shayit}}, \bibinfo {author} {\bibfnamefont {C.}~\bibnamefont {Liao}}, \bibinfo {author} {\bibfnamefont {S.}~\bibnamefont {Upadhyay}}, \bibinfo {author} {\bibfnamefont {H.}~\bibnamefont {Hu}}, \bibinfo {author} {\bibfnamefont {T.}~\bibnamefont {Zhang}}, \bibinfo {author} {\bibfnamefont {A.~E.}\ \bibnamefont {DePrince~III}}, \bibinfo {author} {\bibfnamefont {C.}~\bibnamefont {Yang}},\ and\ \bibinfo {author} {\bibfnamefont {X.}~\bibnamefont {Li}},\ }\bibfield  {title} {\bibinfo {title} {{Numerically exact configuration interaction at quadrillion-determinant scale}},\ }\href@noop {} {\bibfield  {journal} {\bibinfo  {journal} {Nature Communications}\ }\textbf {\bibinfo {volume} {16}},\ \bibinfo {pages} {11016} (\bibinfo {year} {2025})}\BibitemShut {NoStop}%
\bibitem [{\citenamefont {Motta}\ and\ \citenamefont {Rice}(2022)}]{motta2022emerging}%
  \BibitemOpen
  \bibfield  {author} {\bibinfo {author} {\bibfnamefont {M.}~\bibnamefont {Motta}}\ and\ \bibinfo {author} {\bibfnamefont {J.~E.}\ \bibnamefont {Rice}},\ }\bibfield  {title} {\bibinfo {title} {{Emerging quantum computing algorithms for quantum chemistry}},\ }\href@noop {} {\bibfield  {journal} {\bibinfo  {journal} {Wiley Interdisciplinary Reviews: Computational Molecular Science}\ }\textbf {\bibinfo {volume} {12}},\ \bibinfo {pages} {e1580} (\bibinfo {year} {2022})}\BibitemShut {NoStop}%
\bibitem [{\citenamefont {Alexeev}\ \emph {et~al.}(2025)\citenamefont {Alexeev}, \citenamefont {Batista}, \citenamefont {Bauman}, \citenamefont {Bertels}, \citenamefont {Claudino}, \citenamefont {Dutta}, \citenamefont {Gagliardi}, \citenamefont {Godwin}, \citenamefont {Govind}, \citenamefont {Head-Gordon} \emph {et~al.}}]{alexeev2025perspective}%
  \BibitemOpen
  \bibfield  {author} {\bibinfo {author} {\bibfnamefont {Y.}~\bibnamefont {Alexeev}}, \bibinfo {author} {\bibfnamefont {V.~S.}\ \bibnamefont {Batista}}, \bibinfo {author} {\bibfnamefont {N.}~\bibnamefont {Bauman}}, \bibinfo {author} {\bibfnamefont {L.}~\bibnamefont {Bertels}}, \bibinfo {author} {\bibfnamefont {D.}~\bibnamefont {Claudino}}, \bibinfo {author} {\bibfnamefont {R.}~\bibnamefont {Dutta}}, \bibinfo {author} {\bibfnamefont {L.}~\bibnamefont {Gagliardi}}, \bibinfo {author} {\bibfnamefont {S.}~\bibnamefont {Godwin}}, \bibinfo {author} {\bibfnamefont {N.}~\bibnamefont {Govind}}, \bibinfo {author} {\bibfnamefont {M.}~\bibnamefont {Head-Gordon}}, \emph {et~al.},\ }\bibfield  {title} {\bibinfo {title} {{A perspective on quantum computing applications in quantum chemistry using 25--100 logical qubits}},\ }\href@noop {} {\bibfield  {journal} {\bibinfo  {journal} {J. Chem. Theory Comput.}\ }\textbf {\bibinfo {volume} {21}},\ \bibinfo {pages} {11335} (\bibinfo {year} {2025})}\BibitemShut {NoStop}%
\bibitem [{\citenamefont {Sun}\ \emph {et~al.}(2020)\citenamefont {Sun}, \citenamefont {Zhang}, \citenamefont {Banerjee}, \citenamefont {Bao}, \citenamefont {Barbry}, \citenamefont {Blunt}, \citenamefont {Bogdanov}, \citenamefont {Booth}, \citenamefont {Chen}, \citenamefont {Cui} \emph {et~al.}}]{sun2020recent}%
  \BibitemOpen
  \bibfield  {author} {\bibinfo {author} {\bibfnamefont {Q.}~\bibnamefont {Sun}}, \bibinfo {author} {\bibfnamefont {X.}~\bibnamefont {Zhang}}, \bibinfo {author} {\bibfnamefont {S.}~\bibnamefont {Banerjee}}, \bibinfo {author} {\bibfnamefont {P.}~\bibnamefont {Bao}}, \bibinfo {author} {\bibfnamefont {M.}~\bibnamefont {Barbry}}, \bibinfo {author} {\bibfnamefont {N.~S.}\ \bibnamefont {Blunt}}, \bibinfo {author} {\bibfnamefont {N.~A.}\ \bibnamefont {Bogdanov}}, \bibinfo {author} {\bibfnamefont {G.~H.}\ \bibnamefont {Booth}}, \bibinfo {author} {\bibfnamefont {J.}~\bibnamefont {Chen}}, \bibinfo {author} {\bibfnamefont {Z.-H.}\ \bibnamefont {Cui}}, \emph {et~al.},\ }\bibfield  {title} {\bibinfo {title} {{Recent developments in the PySCF program package}},\ }\href@noop {} {\bibfield  {journal} {\bibinfo  {journal} {The Journal of chemical physics}\ }\textbf {\bibinfo {volume} {153}} (\bibinfo {year} {2020})}\BibitemShut {NoStop}%
\bibitem [{\citenamefont {Szabo}\ and\ \citenamefont {Ostlund}(1996)}]{szabo1996modern}%
  \BibitemOpen
  \bibfield  {author} {\bibinfo {author} {\bibfnamefont {A.}~\bibnamefont {Szabo}}\ and\ \bibinfo {author} {\bibfnamefont {N.~S.}\ \bibnamefont {Ostlund}},\ }\href@noop {} {\emph {\bibinfo {title} {{Modern Quantum Chemistry: Introduction to Advanced Electronic Structure Theory}}}}\ (\bibinfo  {publisher} {Dover Publications},\ \bibinfo {address} {Mineola, New York},\ \bibinfo {year} {1996})\BibitemShut {NoStop}%
\bibitem [{\citenamefont {Coulson}\ and\ \citenamefont {Fischer}(1949)}]{coulson1949xxxiv}%
  \BibitemOpen
  \bibfield  {author} {\bibinfo {author} {\bibfnamefont {C.~A.}\ \bibnamefont {Coulson}}\ and\ \bibinfo {author} {\bibfnamefont {I.}~\bibnamefont {Fischer}},\ }\bibfield  {title} {\bibinfo {title} {{XXXIV. Notes on the molecular orbital treatment of the hydrogen molecule}},\ }\href@noop {} {\bibfield  {journal} {\bibinfo  {journal} {The London, Edinburgh, and Dublin Philosophical Magazine and Journal of Science}\ }\textbf {\bibinfo {volume} {40}},\ \bibinfo {pages} {386} (\bibinfo {year} {1949})}\BibitemShut {NoStop}%
\bibitem [{\citenamefont {Baek}\ \emph {et~al.}(2023)\citenamefont {Baek}, \citenamefont {Hait}, \citenamefont {Shee}, \citenamefont {Leimkuhler}, \citenamefont {Huggins}, \citenamefont {Stetina}, \citenamefont {Head-Gordon},\ and\ \citenamefont {Whaley}}]{noqe}%
  \BibitemOpen
  \bibfield  {author} {\bibinfo {author} {\bibfnamefont {U.}~\bibnamefont {Baek}}, \bibinfo {author} {\bibfnamefont {D.}~\bibnamefont {Hait}}, \bibinfo {author} {\bibfnamefont {J.}~\bibnamefont {Shee}}, \bibinfo {author} {\bibfnamefont {O.}~\bibnamefont {Leimkuhler}}, \bibinfo {author} {\bibfnamefont {W.~J.}\ \bibnamefont {Huggins}}, \bibinfo {author} {\bibfnamefont {T.~F.}\ \bibnamefont {Stetina}}, \bibinfo {author} {\bibfnamefont {M.}~\bibnamefont {Head-Gordon}},\ and\ \bibinfo {author} {\bibfnamefont {K.~B.}\ \bibnamefont {Whaley}},\ }\bibfield  {title} {\bibinfo {title} {{Say no to optimization: A nonorthogonal quantum eigensolver}},\ }\href@noop {} {\bibfield  {journal} {\bibinfo  {journal} {PRX Quantum}\ }\textbf {\bibinfo {volume} {4}},\ \bibinfo {pages} {030307} (\bibinfo {year} {2023})}\BibitemShut {NoStop}%
\bibitem [{\citenamefont {Lee}\ \emph {et~al.}(2023)\citenamefont {Lee}, \citenamefont {Lee}, \citenamefont {Zhai}, \citenamefont {Tong}, \citenamefont {Dalzell}, \citenamefont {Kumar}, \citenamefont {Helms}, \citenamefont {Gray}, \citenamefont {Cui}, \citenamefont {Liu} \emph {et~al.}}]{lee2023evaluating}%
  \BibitemOpen
  \bibfield  {author} {\bibinfo {author} {\bibfnamefont {S.}~\bibnamefont {Lee}}, \bibinfo {author} {\bibfnamefont {J.}~\bibnamefont {Lee}}, \bibinfo {author} {\bibfnamefont {H.}~\bibnamefont {Zhai}}, \bibinfo {author} {\bibfnamefont {Y.}~\bibnamefont {Tong}}, \bibinfo {author} {\bibfnamefont {A.~M.}\ \bibnamefont {Dalzell}}, \bibinfo {author} {\bibfnamefont {A.}~\bibnamefont {Kumar}}, \bibinfo {author} {\bibfnamefont {P.}~\bibnamefont {Helms}}, \bibinfo {author} {\bibfnamefont {J.}~\bibnamefont {Gray}}, \bibinfo {author} {\bibfnamefont {Z.-H.}\ \bibnamefont {Cui}}, \bibinfo {author} {\bibfnamefont {W.}~\bibnamefont {Liu}}, \emph {et~al.},\ }\bibfield  {title} {\bibinfo {title} {{Evaluating the evidence for exponential quantum advantage in ground-state quantum chemistry}},\ }\href@noop {} {\bibfield  {journal} {\bibinfo  {journal} {Nature communications}\ }\textbf {\bibinfo {volume} {14}},\ \bibinfo {pages} {1952} (\bibinfo {year} {2023})}\BibitemShut {NoStop}%
\bibitem [{\citenamefont {Wang}\ \emph {et~al.}(2008)\citenamefont {Wang}, \citenamefont {Kais}, \citenamefont {Aspuru-Guzik},\ and\ \citenamefont {Hoffmann}}]{wang2008quantum}%
  \BibitemOpen
  \bibfield  {author} {\bibinfo {author} {\bibfnamefont {H.}~\bibnamefont {Wang}}, \bibinfo {author} {\bibfnamefont {S.}~\bibnamefont {Kais}}, \bibinfo {author} {\bibfnamefont {A.}~\bibnamefont {Aspuru-Guzik}},\ and\ \bibinfo {author} {\bibfnamefont {M.~R.}\ \bibnamefont {Hoffmann}},\ }\bibfield  {title} {\bibinfo {title} {{Quantum algorithm for obtaining the energy spectrum of molecular systems}},\ }\href {https://doi.org/10.1039/b804804e} {\bibfield  {journal} {\bibinfo  {journal} {Physical Chemistry Chemical Physics}\ }\textbf {\bibinfo {volume} {10}},\ \bibinfo {pages} {5388} (\bibinfo {year} {2008})}\BibitemShut {NoStop}%
\bibitem [{\citenamefont {Sugisaki}\ \emph {et~al.}(2019)\citenamefont {Sugisaki}, \citenamefont {Nakazawa}, \citenamefont {Toyota}, \citenamefont {Sato}, \citenamefont {Shiomi},\ and\ \citenamefont {Takui}}]{sugisaki2019quantum}%
  \BibitemOpen
  \bibfield  {author} {\bibinfo {author} {\bibfnamefont {K.}~\bibnamefont {Sugisaki}}, \bibinfo {author} {\bibfnamefont {S.}~\bibnamefont {Nakazawa}}, \bibinfo {author} {\bibfnamefont {K.}~\bibnamefont {Toyota}}, \bibinfo {author} {\bibfnamefont {K.}~\bibnamefont {Sato}}, \bibinfo {author} {\bibfnamefont {D.}~\bibnamefont {Shiomi}},\ and\ \bibinfo {author} {\bibfnamefont {T.}~\bibnamefont {Takui}},\ }\bibfield  {title} {\bibinfo {title} {{Quantum chemistry on quantum computers: a method for preparation of multiconfigurational wave functions on quantum computers without performing post-Hartree--Fock calculations}},\ }\href@noop {} {\bibfield  {journal} {\bibinfo  {journal} {ACS central science}\ }\textbf {\bibinfo {volume} {5}},\ \bibinfo {pages} {167} (\bibinfo {year} {2019})}\BibitemShut {NoStop}%
\bibitem [{\citenamefont {Paldus}\ \emph {et~al.}(1993)\citenamefont {Paldus}, \citenamefont {Piecuch}, \citenamefont {Pylypow},\ and\ \citenamefont {Jeziorski}}]{paldus1993application}%
  \BibitemOpen
  \bibfield  {author} {\bibinfo {author} {\bibfnamefont {J.}~\bibnamefont {Paldus}}, \bibinfo {author} {\bibfnamefont {P.}~\bibnamefont {Piecuch}}, \bibinfo {author} {\bibfnamefont {L.}~\bibnamefont {Pylypow}},\ and\ \bibinfo {author} {\bibfnamefont {B.}~\bibnamefont {Jeziorski}},\ }\bibfield  {title} {\bibinfo {title} {{Application of Hilbert-space coupled-cluster theory to simple (${\mathrm{H}}_{2}$${)}_{2}$ model systems: Planar models}},\ }\href@noop {} {\bibfield  {journal} {\bibinfo  {journal} {Physical Review A}\ }\textbf {\bibinfo {volume} {47}},\ \bibinfo {pages} {2738} (\bibinfo {year} {1993})}\BibitemShut {NoStop}%
\bibitem [{\citenamefont {Katabarwa}\ \emph {et~al.}(2024)\citenamefont {Katabarwa}, \citenamefont {Gratsea}, \citenamefont {Caesura},\ and\ \citenamefont {Johnson}}]{katabarwa2024early}%
  \BibitemOpen
  \bibfield  {author} {\bibinfo {author} {\bibfnamefont {A.}~\bibnamefont {Katabarwa}}, \bibinfo {author} {\bibfnamefont {K.}~\bibnamefont {Gratsea}}, \bibinfo {author} {\bibfnamefont {A.}~\bibnamefont {Caesura}},\ and\ \bibinfo {author} {\bibfnamefont {P.~D.}\ \bibnamefont {Johnson}},\ }\bibfield  {title} {\bibinfo {title} {{Early fault-tolerant quantum computing}},\ }\href@noop {} {\bibfield  {journal} {\bibinfo  {journal} {PRX quantum}\ }\textbf {\bibinfo {volume} {5}},\ \bibinfo {pages} {020101} (\bibinfo {year} {2024})}\BibitemShut {NoStop}%
\bibitem [{\citenamefont {Kivlichan}\ \emph {et~al.}(2018)\citenamefont {Kivlichan}, \citenamefont {McClean}, \citenamefont {Wiebe}, \citenamefont {Gidney}, \citenamefont {Aspuru-Guzik}, \citenamefont {Chan},\ and\ \citenamefont {Babbush}}]{kivlichan2018quantum}%
  \BibitemOpen
  \bibfield  {author} {\bibinfo {author} {\bibfnamefont {I.~D.}\ \bibnamefont {Kivlichan}}, \bibinfo {author} {\bibfnamefont {J.}~\bibnamefont {McClean}}, \bibinfo {author} {\bibfnamefont {N.}~\bibnamefont {Wiebe}}, \bibinfo {author} {\bibfnamefont {C.}~\bibnamefont {Gidney}}, \bibinfo {author} {\bibfnamefont {A.}~\bibnamefont {Aspuru-Guzik}}, \bibinfo {author} {\bibfnamefont {G.~K.-L.}\ \bibnamefont {Chan}},\ and\ \bibinfo {author} {\bibfnamefont {R.}~\bibnamefont {Babbush}},\ }\bibfield  {title} {\bibinfo {title} {{Quantum simulation of electronic structure with linear depth and connectivity}},\ }\href@noop {} {\bibfield  {journal} {\bibinfo  {journal} {Physical review letters}\ }\textbf {\bibinfo {volume} {120}},\ \bibinfo {pages} {110501} (\bibinfo {year} {2018})}\BibitemShut {NoStop}%
\bibitem [{\citenamefont {Motta}\ \emph {et~al.}(2021)\citenamefont {Motta}, \citenamefont {Ye}, \citenamefont {McClean}, \citenamefont {Li}, \citenamefont {Minnich}, \citenamefont {Babbush},\ and\ \citenamefont {Chan}}]{motta2021low}%
  \BibitemOpen
  \bibfield  {author} {\bibinfo {author} {\bibfnamefont {M.}~\bibnamefont {Motta}}, \bibinfo {author} {\bibfnamefont {E.}~\bibnamefont {Ye}}, \bibinfo {author} {\bibfnamefont {J.~R.}\ \bibnamefont {McClean}}, \bibinfo {author} {\bibfnamefont {Z.}~\bibnamefont {Li}}, \bibinfo {author} {\bibfnamefont {A.~J.}\ \bibnamefont {Minnich}}, \bibinfo {author} {\bibfnamefont {R.}~\bibnamefont {Babbush}},\ and\ \bibinfo {author} {\bibfnamefont {G.~K.-L.}\ \bibnamefont {Chan}},\ }\bibfield  {title} {\bibinfo {title} {{Low rank representations for quantum simulation of electronic structure}},\ }\href@noop {} {\bibfield  {journal} {\bibinfo  {journal} {npj Quantum Information}\ }\textbf {\bibinfo {volume} {7}},\ \bibinfo {pages} {83} (\bibinfo {year} {2021})}\BibitemShut {NoStop}%
\bibitem [{\citenamefont {Campbell}(2018)}]{campbell2018random}%
  \BibitemOpen
  \bibfield  {author} {\bibinfo {author} {\bibfnamefont {E.}~\bibnamefont {Campbell}},\ }\bibfield  {title} {\bibinfo {title} {{A random compiler for fast hamiltonian simulation}},\ }\href@noop {} {\bibfield  {journal} {\bibinfo  {journal} {arXiv preprint arXiv:1811.08017}\ } (\bibinfo {year} {2018})}\BibitemShut {NoStop}%
\bibitem [{\citenamefont {Childs}\ and\ \citenamefont {Wiebe}(2012)}]{childs2012hamiltonian}%
  \BibitemOpen
  \bibfield  {author} {\bibinfo {author} {\bibfnamefont {A.~M.}\ \bibnamefont {Childs}}\ and\ \bibinfo {author} {\bibfnamefont {N.}~\bibnamefont {Wiebe}},\ }\bibfield  {title} {\bibinfo {title} {{Hamiltonian simulation using linear combinations of unitary operations}},\ }\href@noop {} {\bibfield  {journal} {\bibinfo  {journal} {arXiv preprint arXiv:1202.5822}\ } (\bibinfo {year} {2012})}\BibitemShut {NoStop}%
\bibitem [{\citenamefont {Cohn}\ \emph {et~al.}(2021)\citenamefont {Cohn}, \citenamefont {Motta},\ and\ \citenamefont {Parrish}}]{cohn2021quantum}%
  \BibitemOpen
  \bibfield  {author} {\bibinfo {author} {\bibfnamefont {J.}~\bibnamefont {Cohn}}, \bibinfo {author} {\bibfnamefont {M.}~\bibnamefont {Motta}},\ and\ \bibinfo {author} {\bibfnamefont {R.~M.}\ \bibnamefont {Parrish}},\ }\bibfield  {title} {\bibinfo {title} {{Quantum filter diagonalization with compressed double-factorized hamiltonians}},\ }\href@noop {} {\bibfield  {journal} {\bibinfo  {journal} {PRX Quantum}\ }\textbf {\bibinfo {volume} {2}},\ \bibinfo {pages} {040352} (\bibinfo {year} {2021})}\BibitemShut {NoStop}%
\bibitem [{\citenamefont {Low}\ and\ \citenamefont {Chuang}(2019)}]{low2019hamiltonian}%
  \BibitemOpen
  \bibfield  {author} {\bibinfo {author} {\bibfnamefont {G.~H.}\ \bibnamefont {Low}}\ and\ \bibinfo {author} {\bibfnamefont {I.~L.}\ \bibnamefont {Chuang}},\ }\bibfield  {title} {\bibinfo {title} {{Hamiltonian simulation by qubitization}},\ }\href@noop {} {\bibfield  {journal} {\bibinfo  {journal} {Quantum}\ }\textbf {\bibinfo {volume} {3}},\ \bibinfo {pages} {163} (\bibinfo {year} {2019})}\BibitemShut {NoStop}%
\bibitem [{\citenamefont {Babbush}\ \emph {et~al.}(2018)\citenamefont {Babbush}, \citenamefont {Gidney}, \citenamefont {Berry}, \citenamefont {Wiebe}, \citenamefont {McClean}, \citenamefont {Paler}, \citenamefont {Fowler},\ and\ \citenamefont {Neven}}]{babbush2018encoding}%
  \BibitemOpen
  \bibfield  {author} {\bibinfo {author} {\bibfnamefont {R.}~\bibnamefont {Babbush}}, \bibinfo {author} {\bibfnamefont {C.}~\bibnamefont {Gidney}}, \bibinfo {author} {\bibfnamefont {D.~W.}\ \bibnamefont {Berry}}, \bibinfo {author} {\bibfnamefont {N.}~\bibnamefont {Wiebe}}, \bibinfo {author} {\bibfnamefont {J.}~\bibnamefont {McClean}}, \bibinfo {author} {\bibfnamefont {A.}~\bibnamefont {Paler}}, \bibinfo {author} {\bibfnamefont {A.}~\bibnamefont {Fowler}},\ and\ \bibinfo {author} {\bibfnamefont {H.}~\bibnamefont {Neven}},\ }\bibfield  {title} {\bibinfo {title} {{Encoding electronic spectra in quantum circuits with linear T complexity}},\ }\href@noop {} {\bibfield  {journal} {\bibinfo  {journal} {Physical Review X}\ }\textbf {\bibinfo {volume} {8}},\ \bibinfo {pages} {041015} (\bibinfo {year} {2018})}\BibitemShut {NoStop}%
\bibitem [{\citenamefont {Lee}\ \emph {et~al.}(2021)\citenamefont {Lee}, \citenamefont {Berry}, \citenamefont {Gidney}, \citenamefont {Huggins}, \citenamefont {McClean}, \citenamefont {Wiebe},\ and\ \citenamefont {Babbush}}]{lee2021even}%
  \BibitemOpen
  \bibfield  {author} {\bibinfo {author} {\bibfnamefont {J.}~\bibnamefont {Lee}}, \bibinfo {author} {\bibfnamefont {D.~W.}\ \bibnamefont {Berry}}, \bibinfo {author} {\bibfnamefont {C.}~\bibnamefont {Gidney}}, \bibinfo {author} {\bibfnamefont {W.~J.}\ \bibnamefont {Huggins}}, \bibinfo {author} {\bibfnamefont {J.~R.}\ \bibnamefont {McClean}}, \bibinfo {author} {\bibfnamefont {N.}~\bibnamefont {Wiebe}},\ and\ \bibinfo {author} {\bibfnamefont {R.}~\bibnamefont {Babbush}},\ }\bibfield  {title} {\bibinfo {title} {{Even more efficient quantum computations of chemistry through tensor hypercontraction}},\ }\href@noop {} {\bibfield  {journal} {\bibinfo  {journal} {PRX quantum}\ }\textbf {\bibinfo {volume} {2}},\ \bibinfo {pages} {030305} (\bibinfo {year} {2021})}\BibitemShut {NoStop}%
\bibitem [{\citenamefont {Berry}\ \emph {et~al.}(2025)\citenamefont {Berry}, \citenamefont {Tong}, \citenamefont {Khattar}, \citenamefont {White}, \citenamefont {Kim}, \citenamefont {Low}, \citenamefont {Boixo}, \citenamefont {Ding}, \citenamefont {Lin}, \citenamefont {Lee} \emph {et~al.}}]{berry2025rapid}%
  \BibitemOpen
  \bibfield  {author} {\bibinfo {author} {\bibfnamefont {D.~W.}\ \bibnamefont {Berry}}, \bibinfo {author} {\bibfnamefont {Y.}~\bibnamefont {Tong}}, \bibinfo {author} {\bibfnamefont {T.}~\bibnamefont {Khattar}}, \bibinfo {author} {\bibfnamefont {A.}~\bibnamefont {White}}, \bibinfo {author} {\bibfnamefont {T.~I.}\ \bibnamefont {Kim}}, \bibinfo {author} {\bibfnamefont {G.~H.}\ \bibnamefont {Low}}, \bibinfo {author} {\bibfnamefont {S.}~\bibnamefont {Boixo}}, \bibinfo {author} {\bibfnamefont {Z.}~\bibnamefont {Ding}}, \bibinfo {author} {\bibfnamefont {L.}~\bibnamefont {Lin}}, \bibinfo {author} {\bibfnamefont {S.}~\bibnamefont {Lee}}, \emph {et~al.},\ }\bibfield  {title} {\bibinfo {title} {{Rapid Initial-State Preparation for the Quantum Simulation of Strongly Correlated Molecules}},\ }\href@noop {} {\bibfield  {journal} {\bibinfo  {journal} {PRX Quantum}\ }\textbf {\bibinfo {volume} {6}},\ \bibinfo {pages} {020327} (\bibinfo {year} {2025})}\BibitemShut {NoStop}%
\bibitem [{\citenamefont {Huggins}\ \emph {et~al.}(2025)\citenamefont {Huggins}, \citenamefont {Leimkuhler}, \citenamefont {Stetina},\ and\ \citenamefont {Whaley}}]{oskarstateprep}%
  \BibitemOpen
  \bibfield  {author} {\bibinfo {author} {\bibfnamefont {W.~J.}\ \bibnamefont {Huggins}}, \bibinfo {author} {\bibfnamefont {O.}~\bibnamefont {Leimkuhler}}, \bibinfo {author} {\bibfnamefont {T.~F.}\ \bibnamefont {Stetina}},\ and\ \bibinfo {author} {\bibfnamefont {K.~B.}\ \bibnamefont {Whaley}},\ }\bibfield  {title} {\bibinfo {title} {{Efficient State Preparation for the Quantum Simulation of Molecules in First Quantization}},\ }\href {https://doi.org/10.1103/PRXQuantum.6.020319} {\bibfield  {journal} {\bibinfo  {journal} {PRX Quantum}\ }\textbf {\bibinfo {volume} {6}},\ \bibinfo {pages} {020319} (\bibinfo {year} {2025})}\BibitemShut {NoStop}%
\bibitem [{\citenamefont {Fomichev}\ \emph {et~al.}(2024)\citenamefont {Fomichev}, \citenamefont {Hejazi}, \citenamefont {Zini}, \citenamefont {Kiser}, \citenamefont {Fraxanet}, \citenamefont {Casares}, \citenamefont {Delgado}, \citenamefont {Huh}, \citenamefont {Voigt}, \citenamefont {Mueller} \emph {et~al.}}]{fomichev2024initial}%
  \BibitemOpen
  \bibfield  {author} {\bibinfo {author} {\bibfnamefont {S.}~\bibnamefont {Fomichev}}, \bibinfo {author} {\bibfnamefont {K.}~\bibnamefont {Hejazi}}, \bibinfo {author} {\bibfnamefont {M.~S.}\ \bibnamefont {Zini}}, \bibinfo {author} {\bibfnamefont {M.}~\bibnamefont {Kiser}}, \bibinfo {author} {\bibfnamefont {J.}~\bibnamefont {Fraxanet}}, \bibinfo {author} {\bibfnamefont {P.~A.~M.}\ \bibnamefont {Casares}}, \bibinfo {author} {\bibfnamefont {A.}~\bibnamefont {Delgado}}, \bibinfo {author} {\bibfnamefont {J.}~\bibnamefont {Huh}}, \bibinfo {author} {\bibfnamefont {A.-C.}\ \bibnamefont {Voigt}}, \bibinfo {author} {\bibfnamefont {J.~E.}\ \bibnamefont {Mueller}}, \emph {et~al.},\ }\bibfield  {title} {\bibinfo {title} {{Initial state preparation for quantum chemistry on quantum computers}},\ }\href@noop {} {\bibfield  {journal} {\bibinfo  {journal} {PRX Quantum}\ }\textbf {\bibinfo {volume} {5}},\ \bibinfo {pages} {040339} (\bibinfo {year} {2024})}\BibitemShut {NoStop}%
\bibitem [{\citenamefont {Lin}\ and\ \citenamefont {Tong}(2022)}]{lintong2022}%
  \BibitemOpen
  \bibfield  {author} {\bibinfo {author} {\bibfnamefont {L.}~\bibnamefont {Lin}}\ and\ \bibinfo {author} {\bibfnamefont {Y.}~\bibnamefont {Tong}},\ }\bibfield  {title} {\bibinfo {title} {{Heisenberg-Limited Ground-State Energy Estimation for Early Fault-Tolerant Quantum Computers}},\ }\href {https://doi.org/10.1103/PRXQuantum.3.010318} {\bibfield  {journal} {\bibinfo  {journal} {PRX Quantum}\ }\textbf {\bibinfo {volume} {3}},\ \bibinfo {pages} {010318} (\bibinfo {year} {2022})}\BibitemShut {NoStop}%
\bibitem [{\citenamefont {Griffiths}\ and\ \citenamefont {Niu}(1996)}]{griffiths1996semiclassical}%
  \BibitemOpen
  \bibfield  {author} {\bibinfo {author} {\bibfnamefont {R.~B.}\ \bibnamefont {Griffiths}}\ and\ \bibinfo {author} {\bibfnamefont {C.-S.}\ \bibnamefont {Niu}},\ }\bibfield  {title} {\bibinfo {title} {{Semiclassical Fourier transform for quantum computation}},\ }\href@noop {} {\bibfield  {journal} {\bibinfo  {journal} {Physical Review Letters}\ }\textbf {\bibinfo {volume} {76}},\ \bibinfo {pages} {3228} (\bibinfo {year} {1996})}\BibitemShut {NoStop}%
\bibitem [{\citenamefont {Nelson}\ and\ \citenamefont {Baczewski}(2024)}]{nelson2024assessment}%
  \BibitemOpen
  \bibfield  {author} {\bibinfo {author} {\bibfnamefont {J.~S.}\ \bibnamefont {Nelson}}\ and\ \bibinfo {author} {\bibfnamefont {A.~D.}\ \bibnamefont {Baczewski}},\ }\bibfield  {title} {\bibinfo {title} {{Assessment of quantum phase estimation protocols for early fault-tolerant quantum computers}},\ }\href@noop {} {\bibfield  {journal} {\bibinfo  {journal} {Physical Review A}\ }\textbf {\bibinfo {volume} {110}},\ \bibinfo {pages} {042420} (\bibinfo {year} {2024})}\BibitemShut {NoStop}%
\end{thebibliography}%

\onecolumngrid
\appendix
\renewcommand{\thesection}{}
\renewcommand{\thesubsection}{S\arabic{subsection}}
\renewcommand{\theequation}{S\arabic{equation}}
\renewcommand{\thefigure}{S\arabic{figure}}
\renewcommand{\thetable}{S\arabic{table}} 
\setcounter{section}{0}
\setcounter{equation}{0}
\setcounter{figure}{0}
\setcounter{table}{0}
\section*{Supplementary Information}

\subsection{Simulation details} \label{si:ssec-sims}
The numerical simulations in this work were made possible by having access to the true eigenpairs $\{ (\lambda_m, \ket{\psi_m}\}^M_{m=1}$ for each molecular electronic Hamiltonian $\hat{H}$ within a small basis. Table~\ref{tab:si-molecules} lists details about each of the the molecular systems we used. The full configuration interaction (FCI) solutions were calculated using the PySCF package \cite{sun2020recent}.

\begin{table}[H]
\centering
\setlength{\tabcolsep}{10pt} 
\begin{tabular}{c c c c c c}
\hline
 Molecule & Bond length $r$ (Å) & Basis & Hilbert space size $M$ & Orbitals & $\alpha,\beta$ electrons \\
\hline
H$_2$ & 1.3 & 6-31G & 16 & 4 & 1,1  \\
square H$_4$ & 1.9 & STO-3G & 36 & 4 & 2,2  \\
LiH & 2.0 & STO-3G & 225 & 6 & 4,4  \\
F$_2$ & 2.0 & STO-3G & 100 & 10 & 9,9  \\
O$_2$ & 2.0 & STO-3G & 2025 & 10 & 8,8  \\
\hline
\multicolumn{6}{l}{Reserved for use ONLY in the blind case demonstration of Section~\ref{sec:blind_case}:}  \\
CO & 2.0 & STO-3G & 14,400 & 10 & 7,7 \\
\hline
\end{tabular}
\caption{Molecular Hamiltonians used throughout this work, with details on geometry, basis, and Hilbert space size. Note that CO was set aside for exclusive use in the blind case demonstration of Section~\ref{ssec:demo} and not used for any other experiments.}
\label{tab:si-molecules}
\end{table}

All QMEGS and QPE simulations were conducted using code modified from the public repository made available with Ref.~\cite{qmegs}: \url{https://github.com/zhiyanding/phase_estimation_methods}. Here, each algorithm is simulated by sampling from its exact analytical measurement probability distribution rather using explicit quantum circuits. Additionally, all simulations were performed in atomic units ($\hbar=1$). For QPE, the maximum evolution time $T$ sets the discrete measurement outcomes 
\begin{equation}
    \theta_j=2\pi j/T - \pi, \qquad  0 \le j < T.
\end{equation}
The probability of measuring energy $\theta_j$ is expressed in terms of the Fejér kernel as
\begin{equation}
    P(j) = \sum_{m=0}^M \frac{p_m}{T^2}\frac{\sin^2\left( T (\theta_j-\lambda_m)/2\right) }{\sin^2 \left( (\theta_j-\lambda_m) /2\right)},
\end{equation}
which accounts for finite energy resolution and spectral leakage. This distribution is independently sampled $\lfloor 6/p_0\rfloor$ times and the lowest observed value is reported as the ground state energy estimate. 
For QMEGS, we generate the exact complex signal $Z(t)$ for each evolution time $t_n$ and then independently sample the real and imaginary Hadamard test outcomes according to the probabilities 
\begin{equation}
    P(X_n=\pm1) = \frac{1\pm\operatorname{Re} Z(t_n)}{2}, \qquad P(Y_n=\pm1) = \frac{1\pm\operatorname{Im} Z(t_n)}{2}
\end{equation}
to give $Z_n = X_n+iY_n$. Typically this is done using one shot per component, as specified in Table~\ref{tab:si-params} (for $N_s>1$ $X_n$ and $Y_n$ are averaged over shots). The $(t_n,Z_n)$ data pairs are then classically post-processed as described in Sec.~\ref{subsec:method}.

The arbitrary overlap trial states used in Sec.~\ref{ssec:overlaps} never have fully specified wavefunctions; rather, since $Z(t)$ (Eq. \eqref{eq:exact_zt}) depends on the entire set of $M$ squared overlaps (each with one eigenvector) $p_m = \langle\psi_m|\psi\rangle$, we were free to choose this overlap profile directly. The default parameter values listed Table~\ref{tab:si-params} were used in all QMEGS simulations except as otherwise specified. 

\begin{table}[H]
\centering
\setlength{\tabcolsep}{10pt} 
\begin{tabular}{c c c c }
\hline
 Parameter & Description & Default & Non-default values   \\
\hline
$T_{\max}$ & maximum evolution time (a.u.) & &   \\
$p_0$ & squared overlap, $|\langle\psi_0|\psi\rangle |^2$&   \\
$K$ & number of dominant modes & 1 & Sec.~\ref{ssec:mean_field} \\
$N$ & number of $t_n$ samples & 500 & Sec.~\ref{ssec:low_overlap},~\ref{sec:blind_case}, SI Sec.~\ref{si:ssec-samples-shots} \\
$N_s$ & number of shots per $t_n$ & 1 & Sec.~\ref{ssec:low_overlap},~\ref{sec:blind_case}, SI Sec.~\ref{si:ssec-samples-shots} \\
$a_T(t)$ & time sampling distribution & Eq. \eqref{eq:aT} & SI Sec.~\ref{si:ssec-time-dist}  \\
$\gamma$ & truncation level of $a_T(t)$ & 1 & \\
$q$ & post-processing parameter & 0.05 & \\
$\alpha$ & blocking parameter & 5 & \\
$\eta$ & Hamiltonian rescaling factor, $\hat{H}/\eta$ & 1 &  \\
\hline
\end{tabular}
\caption{QMEGS parameters, their default settings, and references to main text and SI sections using non-default settings. More detail on specific parameters can be found in the methods section (Sec.~\ref{subsec:method}).}
\label{tab:si-params}
\end{table}

\subsection{QMEGS filter function signal} 

\begin{figure}[H]
\centering
\includegraphics[width=0.95\textwidth]{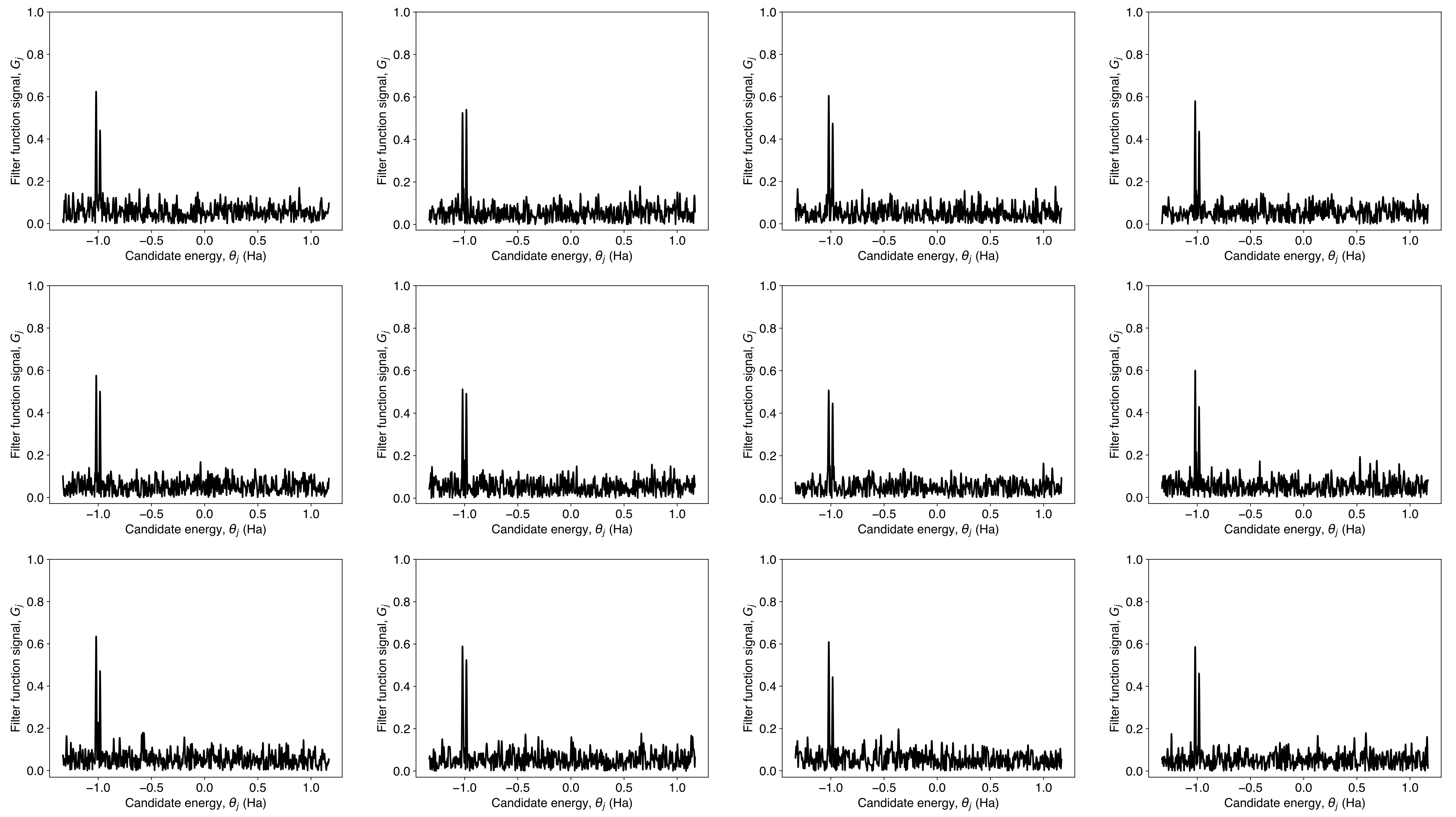}
\caption{Sample filter function signal plots generated from 12 independent QMEGS simulations for stretched H$_2$ ($r=1.9$ Å) in a 6-31G basis using a UHF trial state, each using the same default parameter settings and $T_{\max}=400$ a.u.}
\label{fig:si-h2-uhf}
\end{figure}

\begin{figure}[H]
\centering
\includegraphics[width=0.95\textwidth]{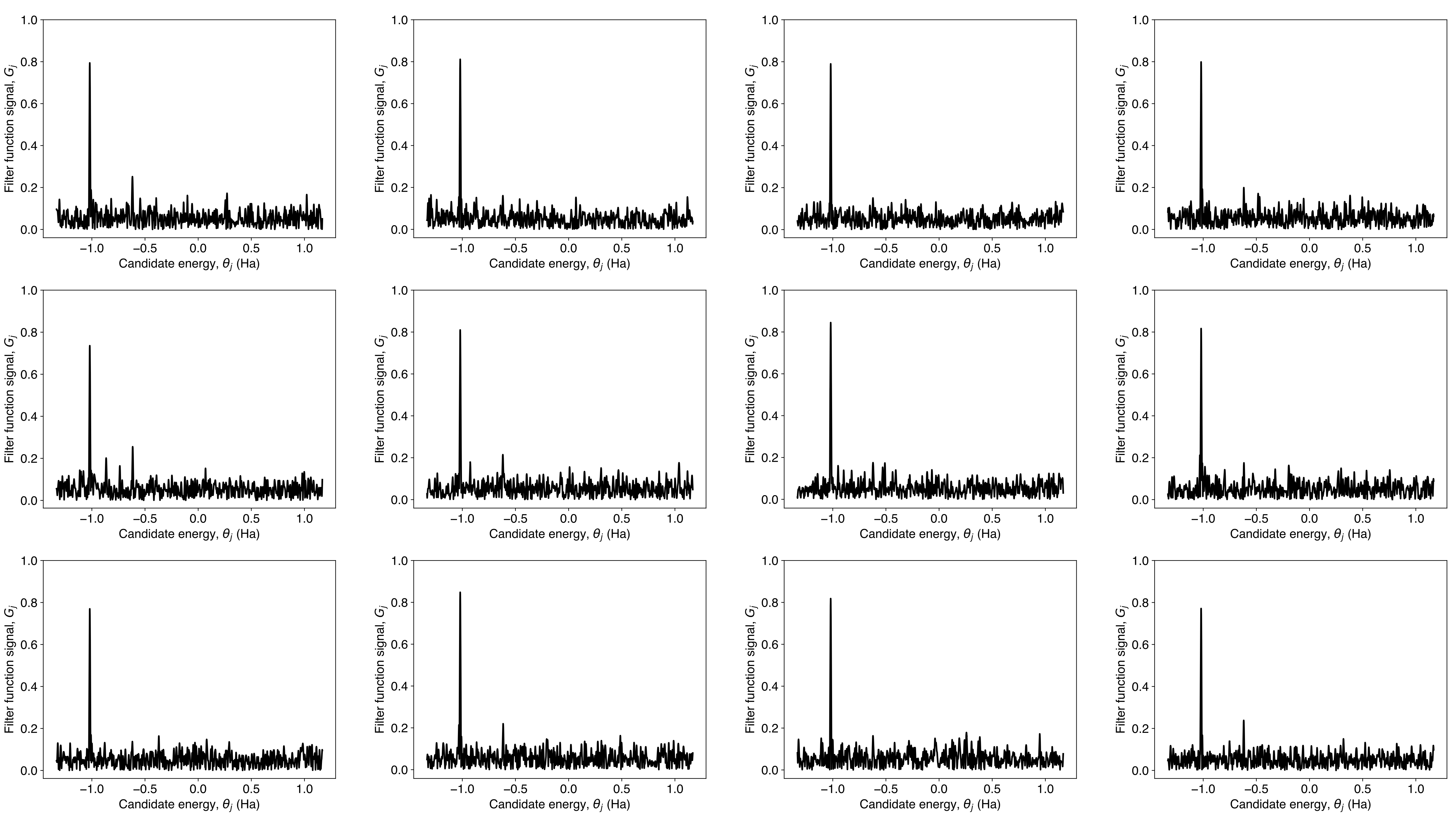}
\caption{Sample filter function signal plots generated from 12 independent QMEGS simulations for stretched H$_2$ ($r=1.9$ Å) in a 6-31G basis using an RHF trial state, each using the same default parameter settings and $T_{\max}=400$ a.u.}
\label{fig:si-h2-rhf}
\end{figure}

\begin{figure}[H]
\centering
\includegraphics[width=0.7\textwidth]{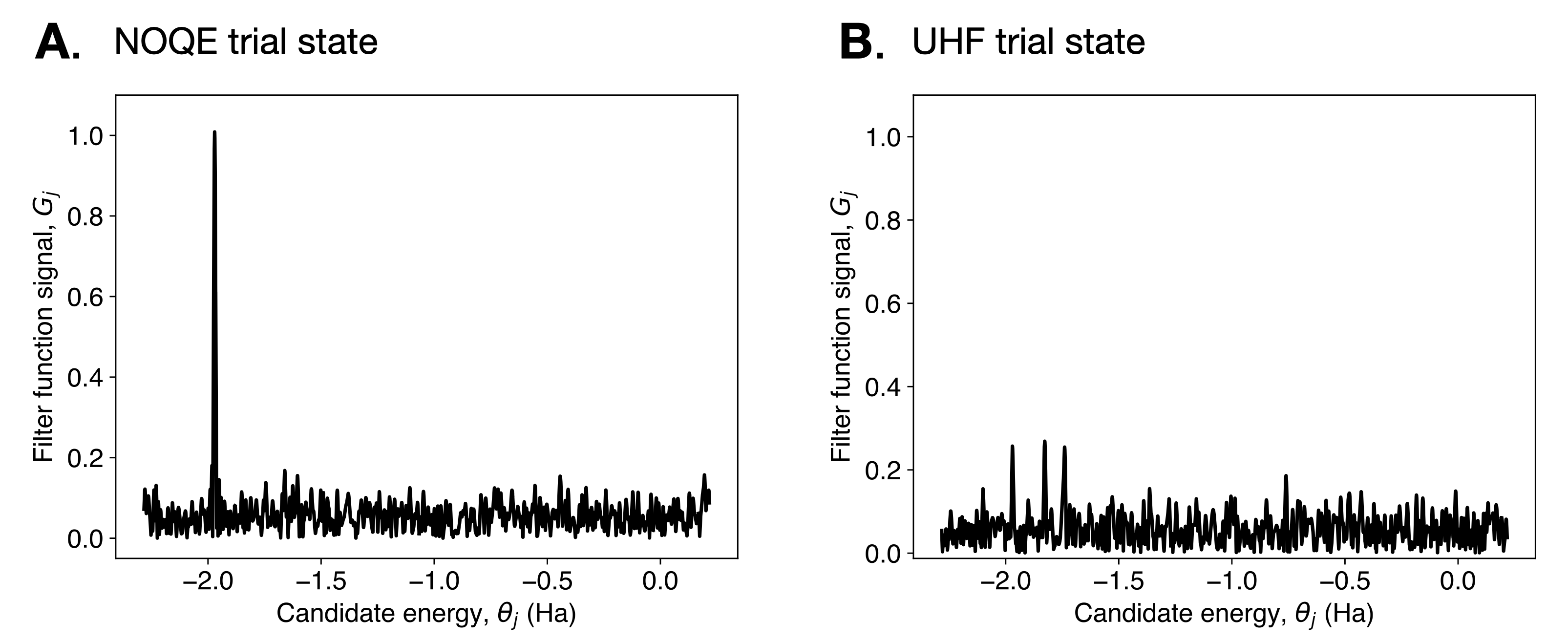}
\caption{QMEGS filter function signal plots for square H$_4$ in the STO-3G basis with stretched side lengths of $r=1.3$ Å. A: NOQE trial state from \cite{noqe}, B: UHF trial state.}
\label{fig:si-h4-g-plots}
\end{figure}

The figures in this section are specifically referenced in the main text of the paper. Figures~\ref{fig:si-h2-uhf} and~\ref{fig:si-h2-rhf} show normal fluctuations that occur in the QMEGS filter function signal when performing multiple independent simulations, since in each case the evolution times $\{t_n\}$ are randomly sampled from $a_T(t)$ and, as described in Sec.~\ref{si:ssec-sims}, the Hadamard test outcomes are randomly sampled from the true distributions. Observations from these plots are used in Sec.~\ref{sec:qmegs}. Figure~\ref{fig:si-h4-g-plots} compares the QMEGS filter function signal using an NOQE trial state (Sec.~\ref{ssec:noqe_trial}) vs a mean-field UHF trial state. 

\begin{figure}[H]
\centering
\includegraphics[width=0.45\textwidth]{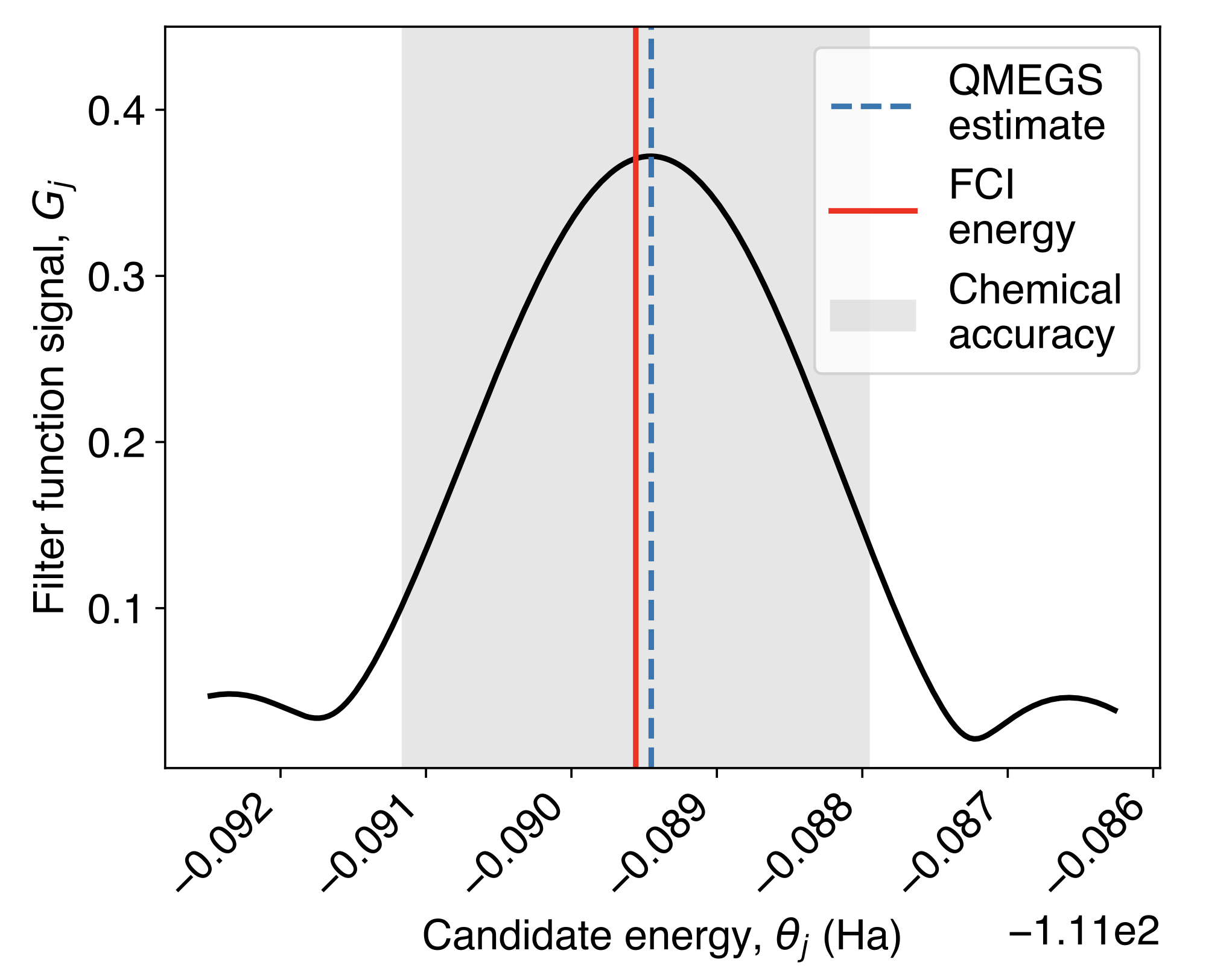}
\caption{Close-up of the QMEGS filter function signal from Figure~\ref{fig:unknown_demo} Step 3, for stretched CO ($r=2.0$ Å) in an STO-3G basis with $T_{\max} = 1600$ a.u. and $N=2000$ samples. The QMEGS ground state energy estimate (position of the peak maximum) is shown with a blue dashed line. The true FCI ground state energy was not used in any of the decisions made in Sec.~\ref{ssec:demo} to generate Fig.~\ref{fig:unknown_demo}, but is shown here with a red vertical line for final comparison. The shaded gray region extends $\pm 1.6$ mHa around the FCI energy, showing the range within chemical accuracy.}
\label{fig:si-fig7-step3-zoom}
\end{figure}

Figure~\ref{fig:si-fig7-step3-zoom} shows the QMEGS filter function of the dominant peak in Step 3 of the blind protocol demonstration of Sec.~\ref{ssec:demo} and compares it with the true ground state energy. We can see that, based on our choice of maximum evolution time, nearly the entire peak lies within the band of chemical accuracy.
\label{si:ssec-g-plots}

\subsection{QMEGS peak height} \label{si:ssec-peak-height}

In the main text we make the claim that peak heights in the QMEGS filter function signal can be used as rough estimates of the squared overlap $p_m$ between the trial state and a dominant eigenstate $\ket{\psi_m}$. Here we seek to provide some analytical and empirical evidence for this statement, and then further explore how various method parameters affect this estimate. Crucially, we focus here on instances where there is only a single dominant mode, or if there are multiple they are separately distinguishable (such as in Figure~\ref{fig:h2s}).

In Sec.~\ref{subsec:method} we outlined the QMEGS procedure. Here we will use the continuous versions of Eq. \eqref{eq-exp-zt} and Eq. \eqref{eq:g}, 
\begin{equation}\label{eq:exact_zt}
    \mathbb{E}(Z(t)) = \mathcal{Z}(t) \equiv \bra{\psi} \exp(-i\hat{H}t\hbar)\ket{\psi} = \sum^M_{m=1} p_m \exp(-i\lambda_m t{/\hbar})
\end{equation} 
\begin{equation}
    G(\theta) = \left| \frac{1}{N} \sum^N_{n=1} Z(t_n) \exp(i\theta t_n/\hbar) \right|.
\end{equation}
These are related to the discrete quantities via $Z_n = Z(t_n)$ and $G_j = G(\theta_j)$.
We also define the Fourier transform of the probability density function $a_T(t)$ as 
\begin{equation}
    F(x) = \int^\infty_{-\infty} a_T(t)e^{ixt}dt.
\end{equation}
$a_T(t)$ is a truncated Gaussian and so its Fourier transform is a Gaussian modified by the truncation. $F(x)$ has a maximum at $x=0$ and decays rapidly with $|x|$. Since the sampling distribution $a_T(t)$ integrates to 1, at its maximum $F(0)=1$.

Using these definitions, we proceed to evaluate the average of the filter function signal in an idealized limit. 
Since $\{ t_n\}$ are independently sampled from $a_T(t)$, in a limit of large $N$ 
\begin{equation}
    G(\theta) \approx | \mathbb{E}(Z(t) e^{i \theta t/\hbar})| \equiv \mathcal{G}(\theta) \quad \text{for} \quad N \gg 1.
\end{equation}
We simplify the inner term by first accounting for the expectation of $Z(t)$ at a specific time $t$, and then the expectation over all $t$ drawn from the $a_T(t)$ distribution:
\begin{align}
    \mathbb{E} (Z(t)e^{i\theta t/\hbar}) 
    &=  \mathbb{E}_{t \sim a_T} (\mathcal{Z}(t)e^{i\theta t/\hbar})\\
    &= \int a_T(t) \mathcal{Z}(t) e^{i\theta t/\hbar} dt  \\
    &=  \int a_T(t) \sum^M_{m=1} p_m e^{-i\lambda_m t/\hbar} e^{i\theta t/\hbar} dt  \\
    &= \sum^M_{m=1} p_m \int a_T(t) e^{i(\theta - \lambda_m) t/\hbar} dt  \\
    &=  \sum^M_{m=1} p_m F((\theta - \lambda_m)/\hbar) 
\end{align}
and so
\begin{equation}
    G(\theta) \approx \left| \sum^M_{m=1} p_m F((\theta - \lambda_m)/\hbar) \right|.
\end{equation}
Given the behavior of $F(x)$ and as explained in Eq. 5 of \cite{qmegs}, we can say that approximately, in the large sample limit the behavior of the filter function signal is as follows: 

\begin{equation}\label{eq:G-approx}
G(\theta) \approx \mathcal{G}(\theta) \approx 
    \begin{cases} 
    | p_m F((\theta - \lambda_m)/\hbar)|, \quad  \theta \text{ close to } \lambda_m \\
    0, \qquad\qquad\qquad\quad\quad\quad  \text{otherwise} 
\end{cases}.
\end{equation}
This makes it simple to see that the location $\theta_{\max}^1$ of the maximum of $G(\theta)$ is indeed an estimate of the most dominant  eigenvalue $\lambda_m$. We can also see that, if $\theta=\lambda_m$ exactly, then $F(0) = 1$ so the height of the peak is its squared overlap, $p_m$.
However, this expression in Eq. \eqref{eq:G-approx} is only approximate. Since $G(\theta)$ is the magnitude of a complex noisy signal, finite sample noise can increase the average signal $\mathbb{E}(G(\theta)) \ge \mathcal{G}(\theta)$. Thus, we would expect our average peak heights to be biased slightly larger than $p_m$ and for this bias to decrease for larger $N$.\\ 

\begin{figure}[H]
\centering
\includegraphics[width=0.5\textwidth]{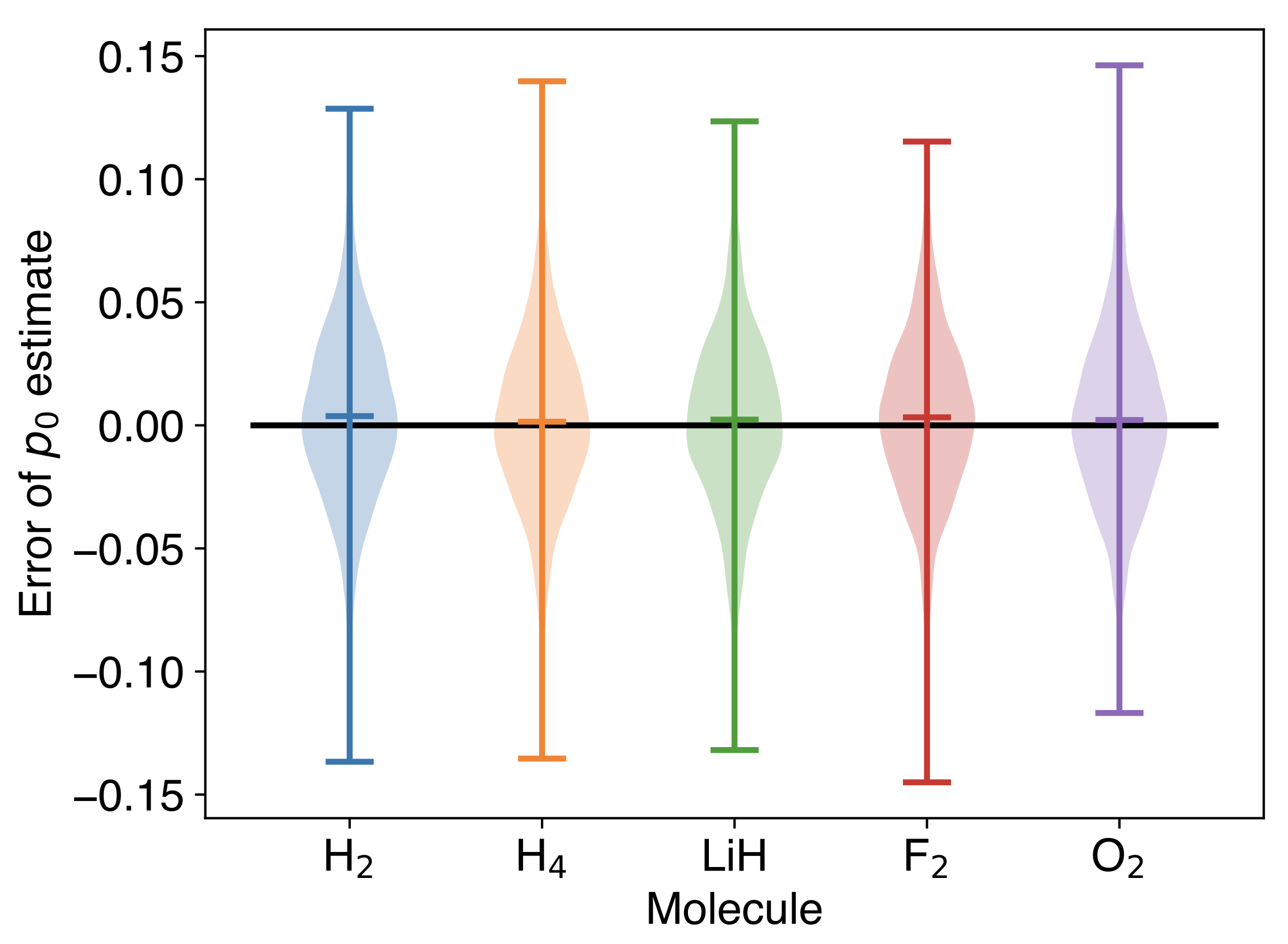}
\caption{Accuracy of QMEGS filter function signal peak height as an estimate of the squared overlap between trial state and true ground state for the five molecules used as benchmarks in this study (see Table~\ref{tab:si-molecules}). The data for each molecule is an aggregate of all combinations of: $T_{\max}\in\{200,400,800,1600,3200,6400\}$ a.u. and $p_0\in\{0.4,0.5,0.6,0.7,0.8,0.9,1.0\}$ each with 50 independent QMEGS simulations. Each shaded region shows the vertical distribution of all 2100 data points for that molecule, with the mean marked by the central colored horizontal line, and the top and bottom lines marking the distribution extrema (maximum and minimum, respectively). }
\label{fig:si-height-molecules-violin}
\end{figure}

\begin{figure}[H]
\centering
\includegraphics[width=0.5\textwidth]{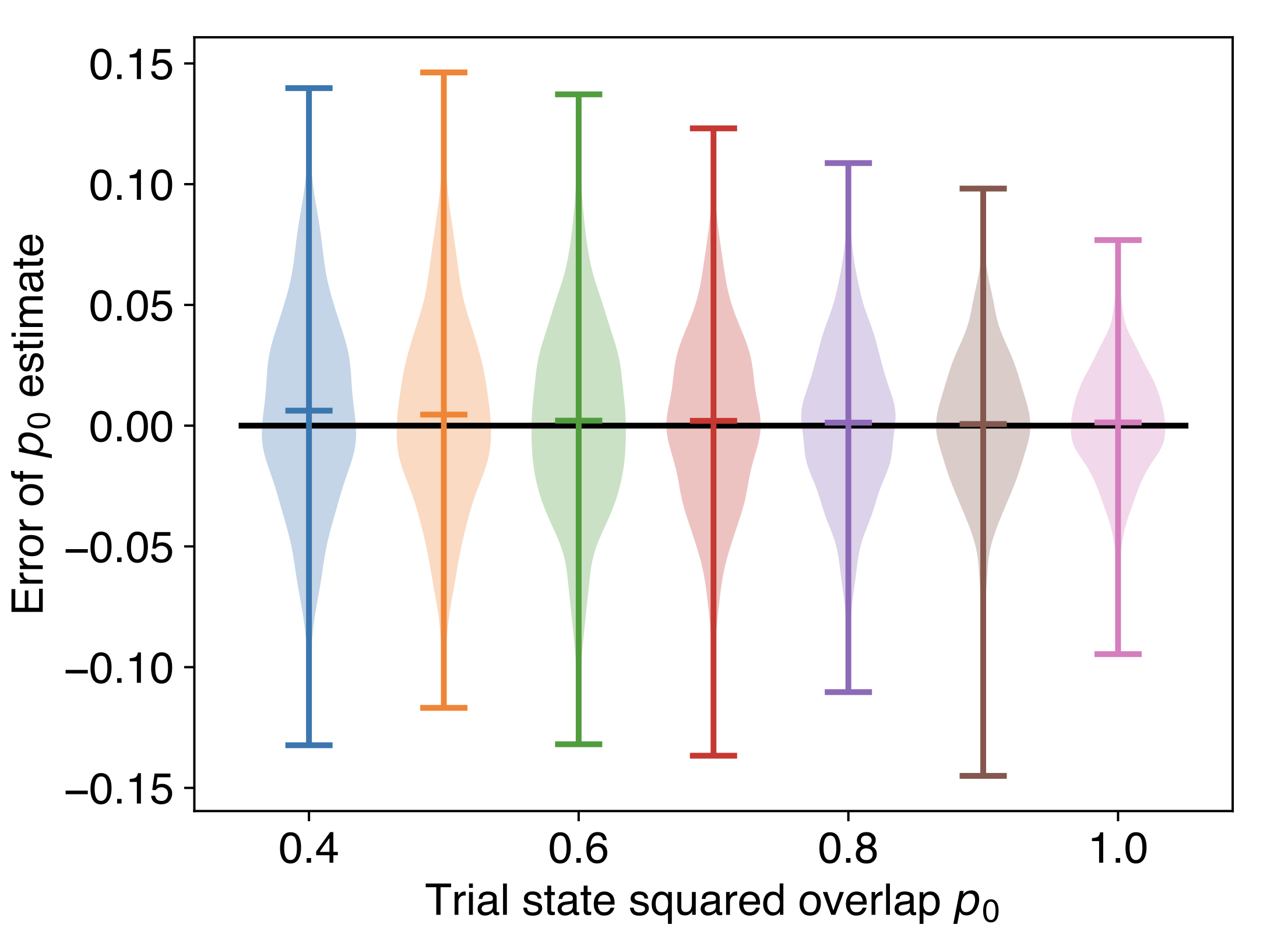}
\caption{Accuracy of QMEGS filter function signal peak height as an estimate of the squared overlap between trial state and true ground state using the benchmark molecules of Table~\ref{tab:si-molecules}. The data for each squared overlap $p_0$ is an aggregate of all combinations of: $T_{\max}\in\{200,400,800,1600,3200,6400\}$ a.u. and molecule $\in$ $\{$H$_2$, H$_4$, LiH, F$_2$, O$_2\}$ each with 50 QMEGS simulations. Each shaded region shows the vertical distribution of all 1500 data points for that squared overlap value, with the mean marked by the central colored horizontal line, and the top and bottom lines marking the distribution extrema (maximum and minimum, respectively).}
\label{fig:si-height-overlap-violins}
\end{figure}

Below we investigate QMEGS filter function peak height as an estimator of squared overlap empirically using a variety of molecular systems and trial states. Figure~\ref{fig:si-height-molecules-violin} shows distributions of the $p_0$ estimate for each of the benchmark molecules of Table~\ref{tab:si-molecules}. We see that, on average, the estimates do appear to be slightly biased in overestimating the squared overlap from peak height. Figure~\ref{fig:si-height-overlap-violins} shows the same data, but aggregated across molecular systems and separated by trial state overlap. This shows that, for default parameter settings (see Table~\ref{tab:si-params}), trial states with higher squared overlap with the ground state give dominant peaks in the filter function signal whose heights more accurately and precisely estimate $p_0$. Finally, we will show later in Sec.~\ref{si:ssec-samples-shots} that increasing the number of samples $N$ also improves the overlap estimate from peak height, as proposed above.

\subsection{QMEGS $T_{\max}$ scaling} \label{si:ssec-tmax-scaling}

In the main text we reported on the behavior of QMEGS ground state energy estimate error as a function of $T_{\max}$ and $T_{\text{total}}$. Main text Figures~\ref{fig:h2s} and~\ref{fig:fig_noqe} showed dashed fit lines of the form $T^{-1}$, for which we here report the coefficients in Table~\ref{tab:si-fit-coeff}.

\begin{table}[H]
\centering
\setlength{\tabcolsep}{10pt} 
\begin{tabular}{c c c c c c }
\hline
 Molecule & Trial state & Method & Target eigenvalue & Metric & Coefficient (a.u.) \\
\hline \hline
H$_2$ & RHF & QMEGS & $\lambda_0$ & $T_{\max}$ & 0.072  \\
H$_2$ & RHF & QPE & $\lambda_0$ & $T_{\max}$ & 7.50  \\
\hline
H$_2$ & UHF & QMEGS & $\lambda_0$ & $T_{\max}$ & 0.11  \\
H$_2$ & UHF & QMEGS & $\lambda_1$ & $T_{\max}$ & 0.15  \\
H$_2$ & UHF & QPE & $\lambda_0$ & $T_{\max}$ & 15.9  \\
\hline
square H$_4$ & NOQE & QMEGS & $\lambda_0$ & $T_{\max}$ & 0.060  \\
square H$_4$ & NOQE & QPE & $\lambda_0$ & $T_{\max}$ & 9.65  \\
\hline\hline
H$_2$ & RHF & QMEGS & $\lambda_0$ & $T_{\text{total}}$ & 16.6  \\
H$_2$ & RHF & QPE & $\lambda_0$ & $T_{\text{total}}$ & 52.5  \\
\hline
H$_2$ & UHF & QMEGS & $\lambda_0$ & $T_{\text{total}}$ & 26.0  \\
H$_2$ & UHF & QMEGS & $\lambda_1$ & $T_{\text{total}}$ & 34.0  \\
H$_2$ & UHF & QPE & $\lambda_0$ & $T_{\text{total}}$ & 159  \\
\hline
square H$_4$ & NOQE & QMEGS & $\lambda_0$ & $T_{\text{total}}$ & 13.6  \\
square H$_4$ & NOQE & QPE & $\lambda_0$ & $T_{\text{total}}$ & 57.9  \\
\hline
\end{tabular}
\caption{$T^{-1}$ fit coefficients for main text Figures~\ref{fig:h2s} and~\ref{fig:fig_noqe}.}
\label{tab:si-fit-coeff}
\end{table}

\begin{figure}[H]
\centering
\includegraphics[width=0.95\textwidth]{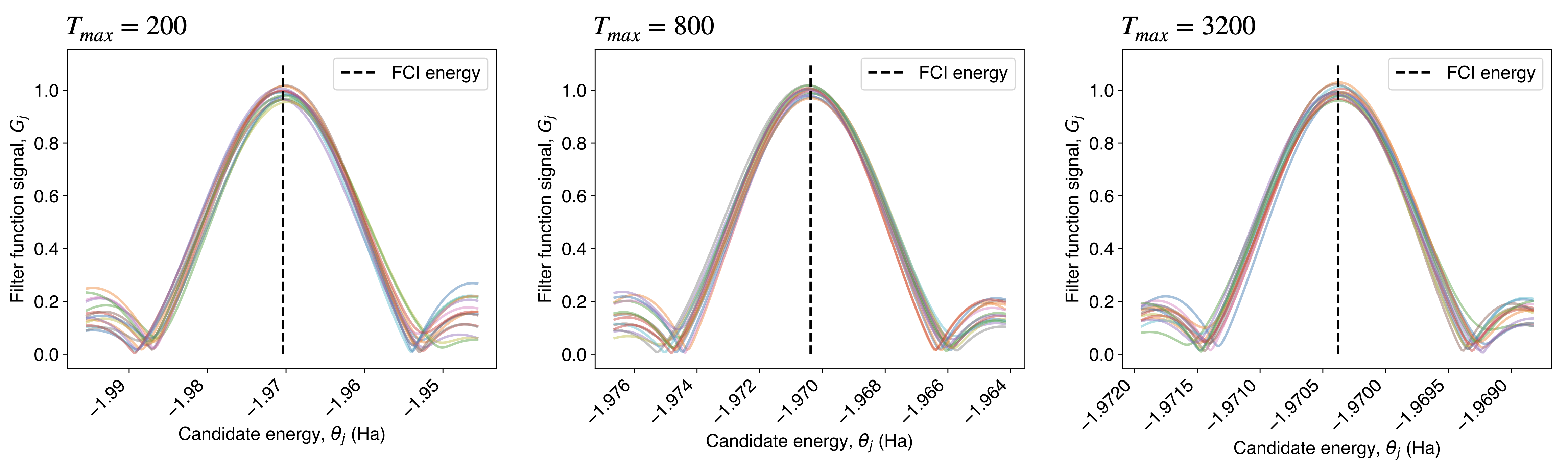}
\caption{ Dominant peak of each QMEGS filter function signal for different $T_{\max}$ settings (a.u.), overlaying 15 independent QMEGS simulations in comparison to the FCI ground state energy which is indicated with a dashed vertical line. H$_4$ ($r=1.3$ Å) in STO-3G with an NOQE trial state.}
\label{fig:si-tmax-repetitions}
\end{figure}

\begin{figure*}[h!]
\centering
\includegraphics[width=0.95\textwidth]{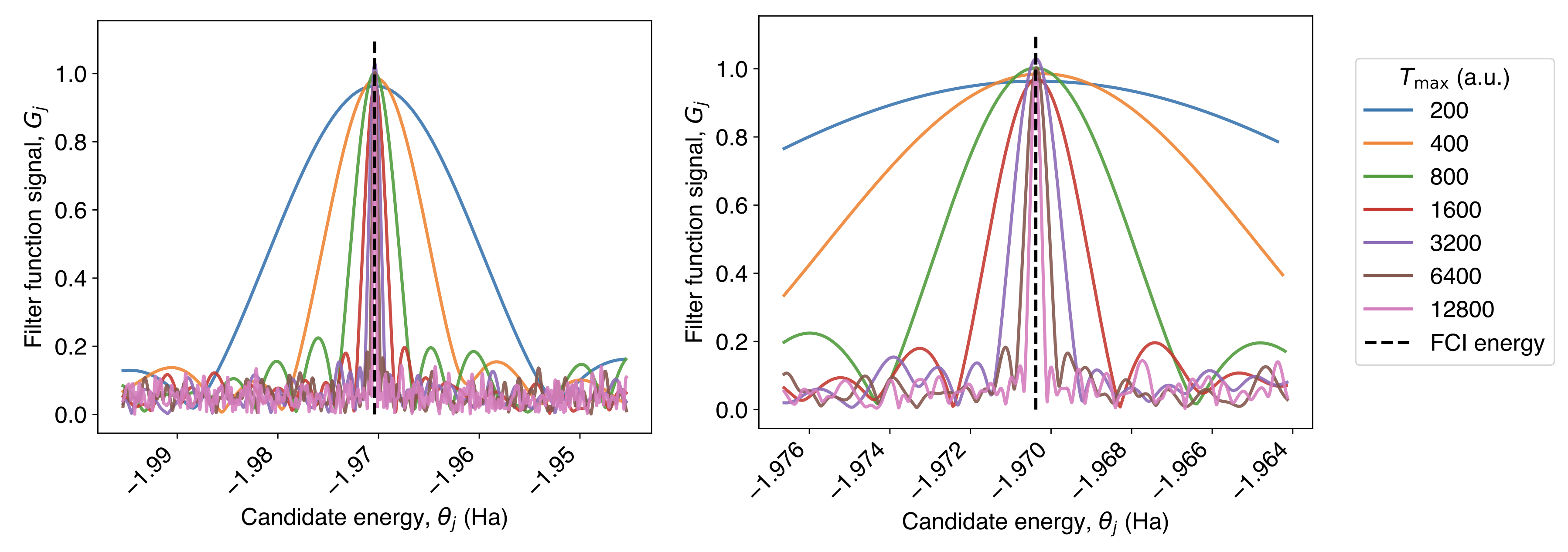}
\caption{Dominant peak of each QMEGS filter function signal overlaid for different $T_{\max}$ compared with the true ground state energy, shown with a dashed vertical line. H$_4$ ($r=1.3$ Å) in STO-3G with an NOQE trial state.}
\label{fig:si-tmax-peaks}
\end{figure*}

Next we investigate the behavior of the QMEGS filter function signal around the dominant peak as a function of the maximum evolution time, $T_{\max}$, for benchmark systems in Table~\ref{tab:si-molecules}. Figure~\ref{fig:si-tmax-repetitions} shows the overlay of several dominant peaks from independent QMEGS simulations for a given system and trial state at different $T_{\max}$ settings. The filter function peaks are consistent in location and shape across repetitions. Inspecting the x-axis scale of each panel also shows that the dominant peak narrows as $T_{\max}$ increases. This is highlighted in Figure~\ref{fig:si-tmax-peaks} which overlays filter function signals for different $T_{\max}$ values. 

\begin{figure}[H]
\centering
\includegraphics[width=0.95\textwidth]{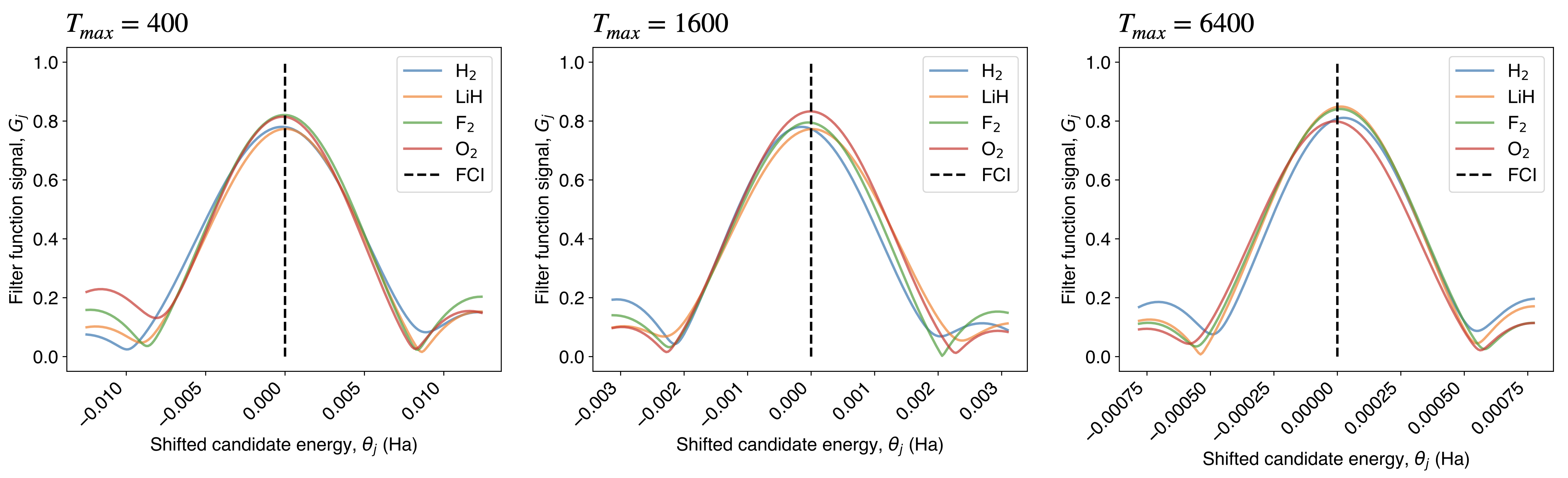}
\caption{Dominant peak of each QMEGS filter function signal (shifted) for benchmark molecules from Table~\ref{tab:si-molecules} evaluated with several values of $T_{\max}$ (a.u.). 
Each simulation uses an arbitrarily constructed trial state with $p_0=0.8$. For each molecule, the QMEGS filter function signals are horizontally shifted such that $\theta_j=0$ Ha is the FCI ground state energy.}
\label{fig:si-tmax-molecules}
\end{figure}

\begin{figure*}[h!]
\centering
\includegraphics[width=0.9\textwidth]{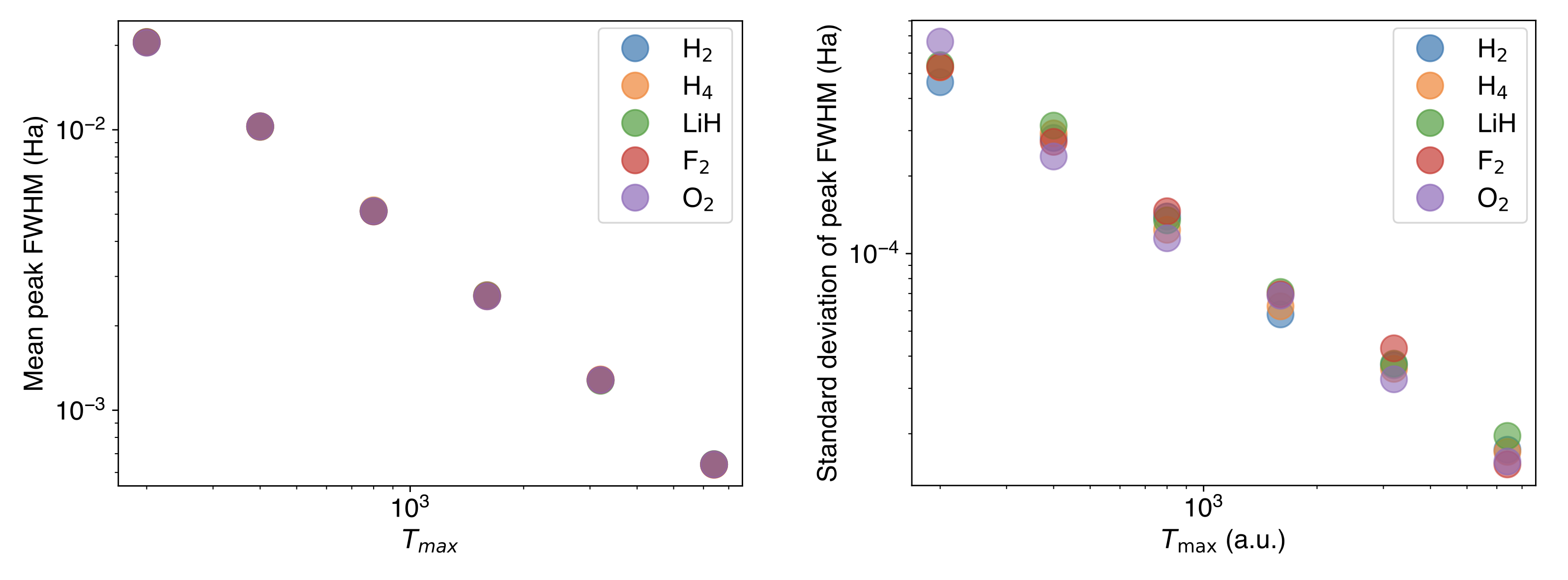}
\caption{Changes in QMEGS dominant peak full-width half-maximum (FWHM) as a function of longest evolution time $T_{\max}$. For each $T_{\max}$ value and for each molecule, the peak width data are aggregated across all $p_0\in\{0.4,0.5,0.6,0.7,0.8,0.9,1.0\}$ each with 50 independent QMEGS simulations (350 points per $T_{\max}$ per molecule). Each point on the left plot shows the mean FWHM of the dominant peak, and each point on the right plot shows the standard deviation of the dominant peak FWHM. (The points on the left plot all overlap.)}
\label{fig:si-tmax-peaks-scaling}
\end{figure*}

\begin{figure}[H]
\centering
\includegraphics[width=0.65\textwidth]{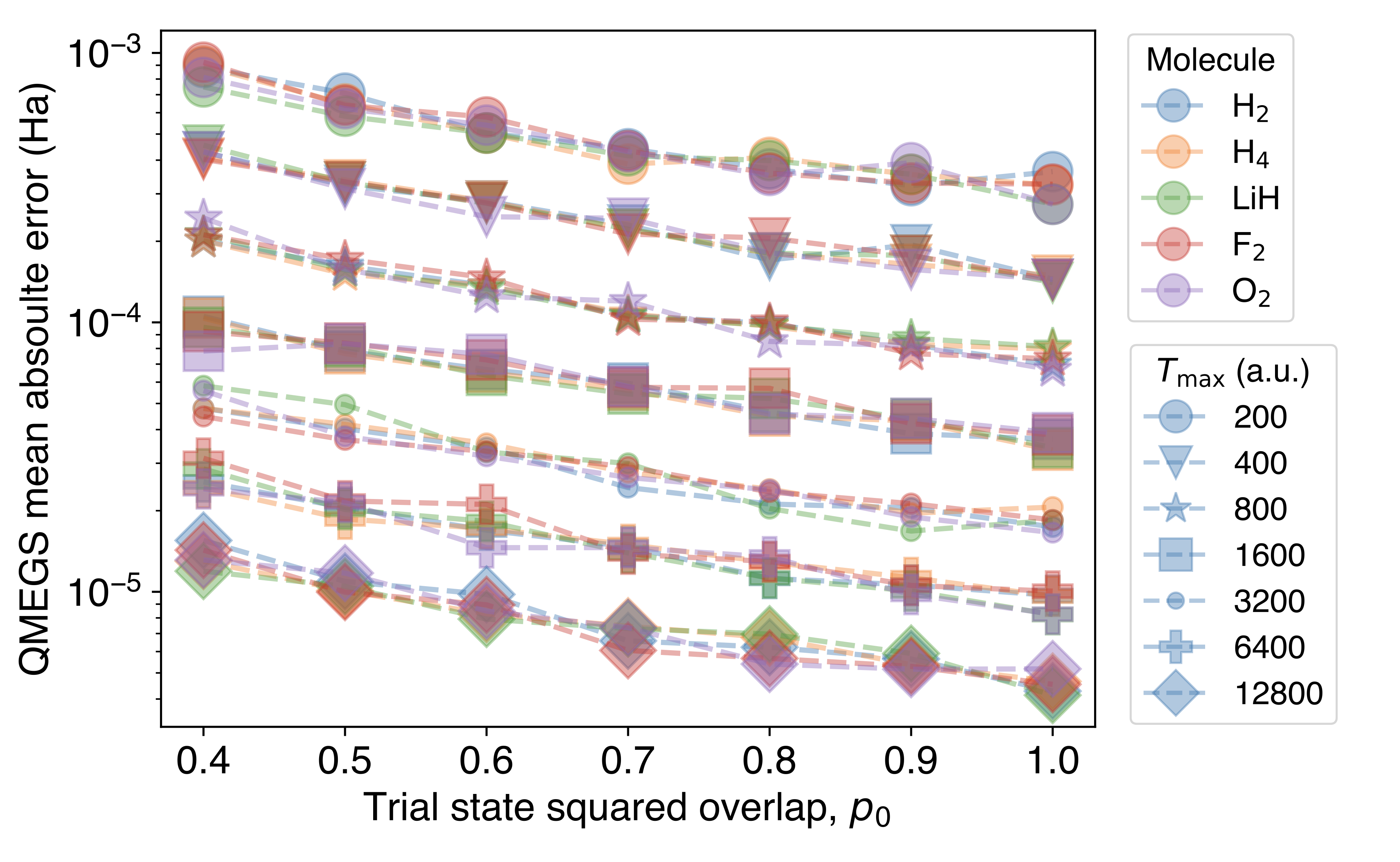}
\caption{ Mean absolute error of ground state energy estimates from 100 independent QMEGS simulations overlaid for all five benchmark molecular Hamiltonians in Table~\ref{tab:si-molecules} (colors in upper legend on right) at various setting of $T_{\max}$ (symbols in lower legend on right) and $p_0$ (x-axis).}
\label{fig:si-tmax-scaling}
\end{figure}

Figure~\ref{fig:si-tmax-molecules} shows that this peak behavior is consistent across various molecular systems, each with different Hilbert space sizes (see Table~\ref{tab:si-molecules}) but using trial states with the same squared overlap value. Figure~\ref{fig:si-tmax-peaks-scaling} shows statistics about the relationship between QMEGS peak width and $T_{\max}$, which are also consistent across molecular systems. Finally, we see further agreement between different molecules in Figure~\ref{fig:si-tmax-scaling}, which shows the average QMEGS error as a function of $T_{\max}$ and trial state overlap -- similar to Figure~\ref{fig:overlaps} of the main text.

\subsection{QMEGS samples and shots}\label{si:ssec-samples-shots}

Increasing the number of QMEGS evolution time samples $N$ or shots per evolution time $N_s$ were discussed in Sec.~\ref{ssec:low_overlap} as possible strategies for resolving dominant peak(s) in cases where the trial state has very low overlap with the true eigenstate(s). Here we show a larger array of numerical results that support this idea and show how both parameters affect the filter function signal peaks and noise baseline.

\begin{figure}[H]
\centering
\includegraphics[width=0.9\textwidth]{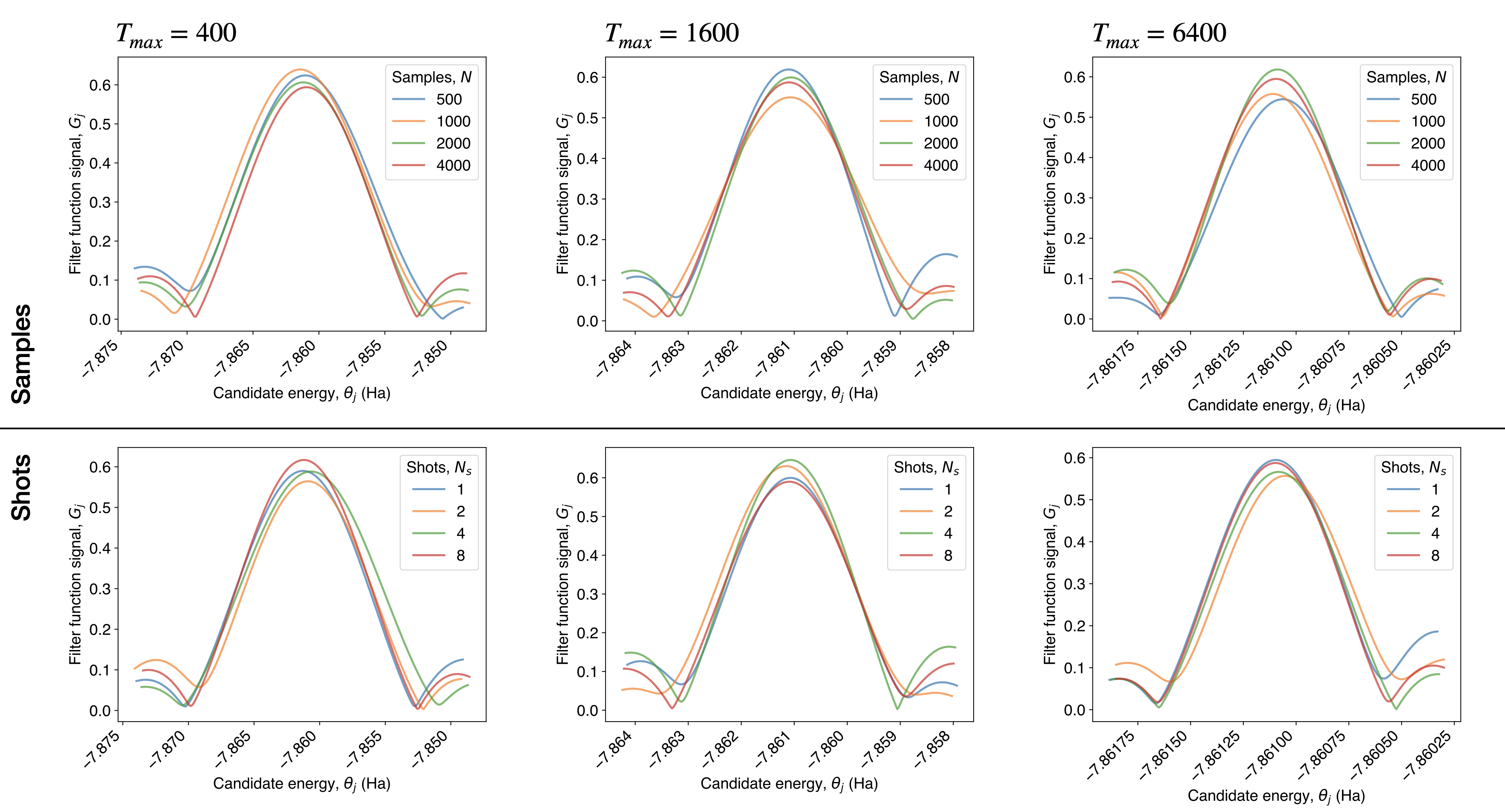}
\caption{Dominant peak in each QMEGS filter function signal under different numbers of samples $N$ (top) and shots $N_s$ (bottom) at several $T_{\max}$ values (a.u.) for the stretched LiH molecule ($r=2.0$ Å) in the STO-3G basis, with an arbitrary $p_0=0.6$ trial state.}
\label{fig:si-nns-peaks}
\end{figure}

\begin{figure}[H]
\centering
\includegraphics[width=0.5\textwidth]{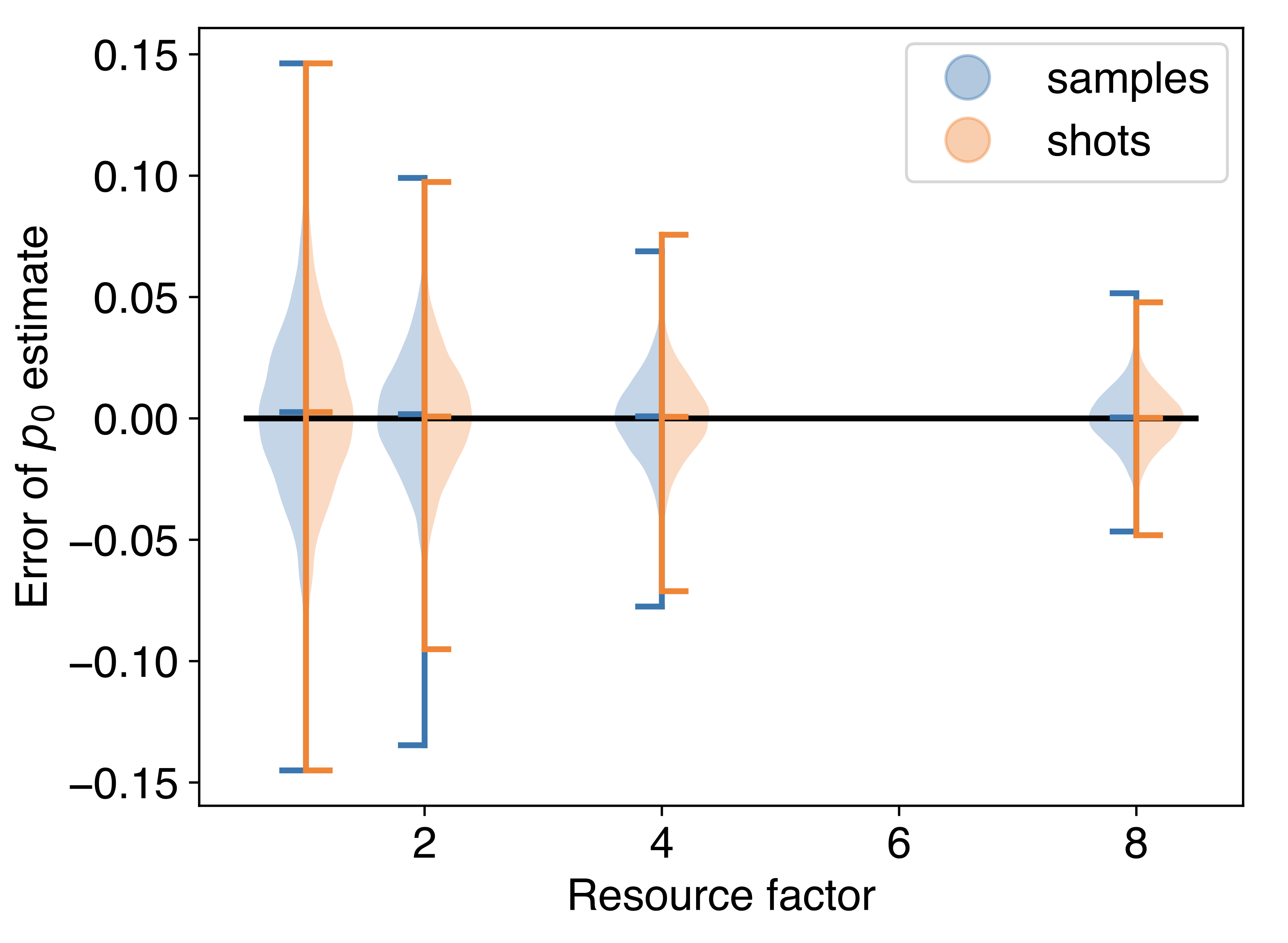}
\caption{Accuracy of QMEGS filter function signal peak height as an estimate of the squared overlap between trial state and true ground state, $p_0$. 
The plot shows two sets of data, each scaled from its default parameter setting by a corresponding  “resource factor". 
The data for each “resource factor" are an aggregate of all combinations of the five benchmark molecules $\in$ $\{$H$_2$, H$_4$, LiH, F$_2$, O$_2\}$, all possible values of $T_{\max}\in\{200,400,800,1600,3200,6400\}$ a.u., and all possible values of $p_0\in\{0.4,0.5,0.6,0.7,0.8,0.9,1.0\}$, each with 50 independent QMEGS simulations.
For the number of samples (blue), the data shown are for $N \in \{500, 1000, 2000, 4000\}$.  For the number of shots (orange) the data shown are for $N_s \in \{ 1,2,4,8\}$. 
Each shaded region shows the vertical distribution of all 10,500 data points for that resource factor (samples $N$ on the left portion of each shaded region in blue, shots $N_s$ on the right in orange), with the mean marked by the central colored horizontal line, and the top and bottom lines marking the distribution extrema (maximum and minimum, respectively).}
\label{fig:si-nns-peak-height-violin}
\end{figure}

\begin{figure}[H]
\centering
\includegraphics[width=0.9\textwidth]{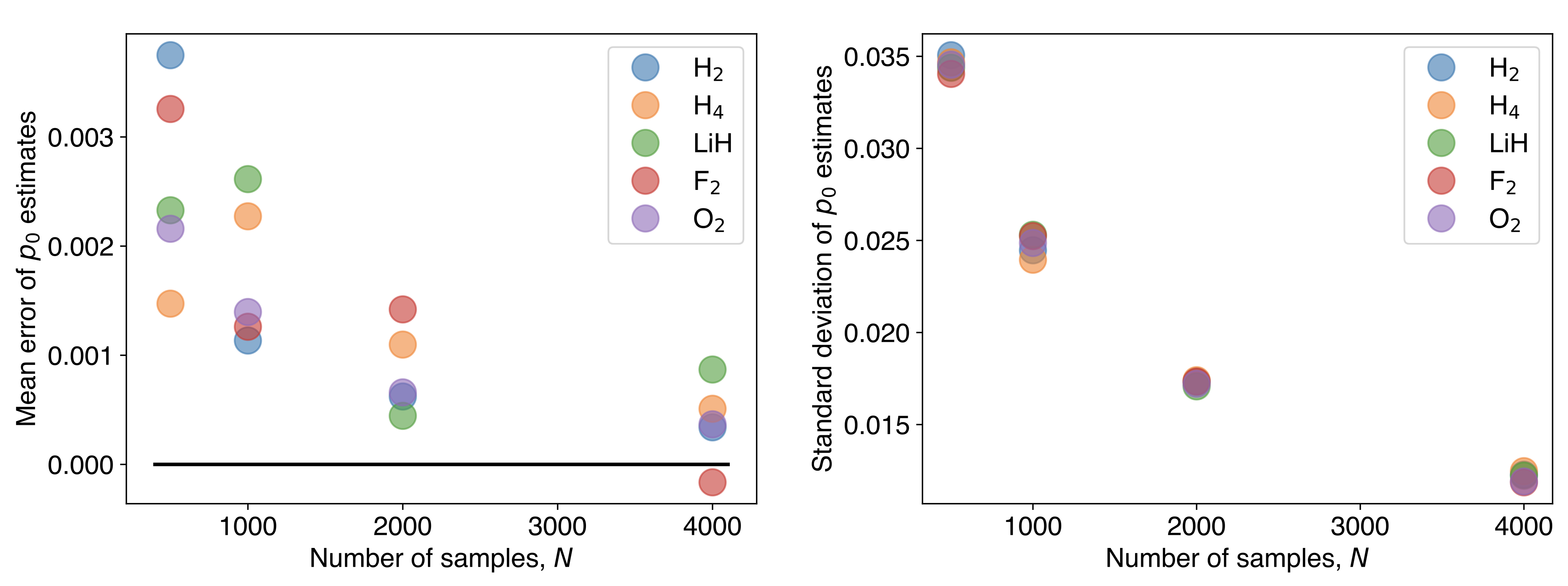}
\caption{Changes in QMEGS peak height estimate of squared overlap as a function of number of $t_n$ samples $N$, for the five benchmark molecules of Table~\ref{tab:si-molecules}. For each $N$ value and for each molecule,  
the peak height data are aggregated across all combinations of $T_{\max}\in\{200,400,800,1600,3200,6400\}$ a.u. and $p_0\in\{0.4,0.5,0.6,0.7,0.8,0.9,1.0\}$, each with 50 independent QMEGS simulations (2100 data points per $N$ value per molecule). Each point on the left plot shows the mean error of the peak height compared to the true squared overlap value $p_0$, and each point on the right plot shows the standard deviation of the peak height estimate.}
\label{fig:si-nns-peak-height-samples}
\end{figure}

\begin{figure}[H]
\centering
\includegraphics[width=0.9\textwidth]{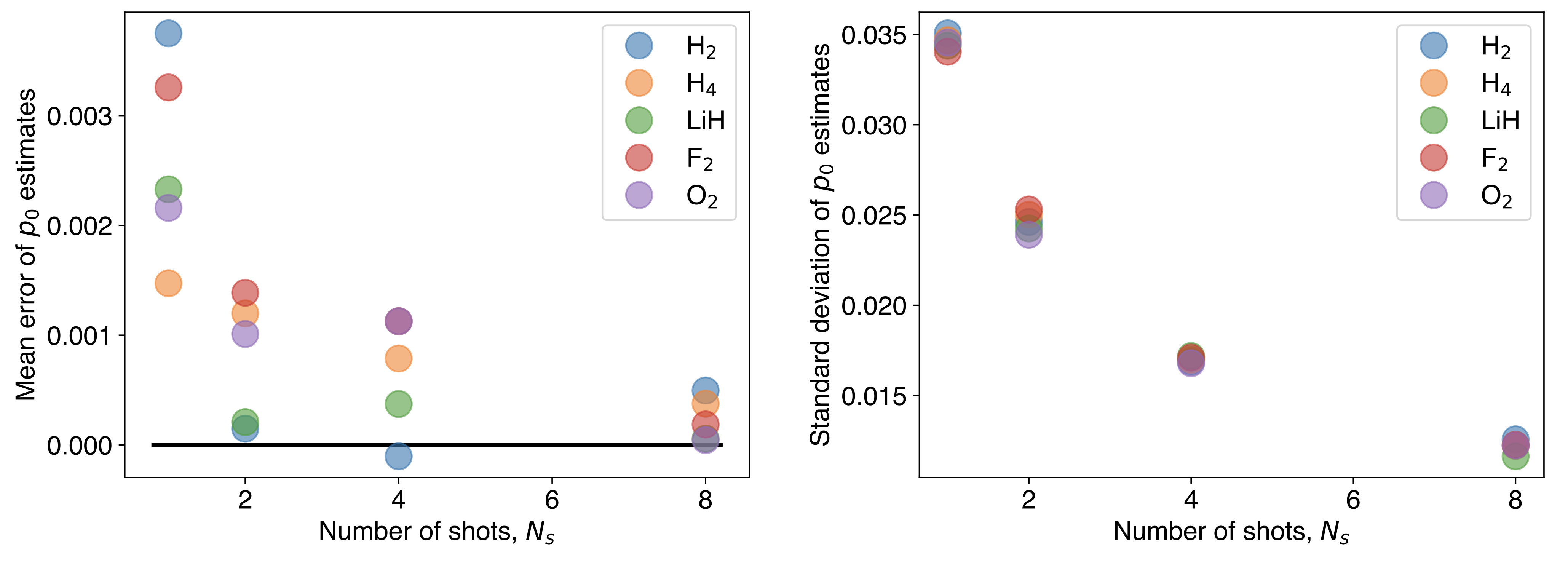}
\caption{Changes in QMEGS peak height estimate of squared overlap as a function of number of shots $N_s$ for each value of $t_n$, for the five benchmark molecules of Table~\ref{tab:si-molecules}. For each $N_s$ value and for each molecule,
the peak height data are aggregated across all combinations of $T_{\max}\in\{200,400,800,1600,3200,6400\}$ a.u. and $p_0\in\{0.4,0.5,0.6,0.7,0.8,0.9,1.0\}$, each with 50 independent QMEGS simulations (2100 total data points per $N_s$ value per molecule.) Each point on the left plot shows the mean error of the peak height compared to the true squared overlap value $p_0$, and each point on the right plot shows the standard deviation of the peak height estimate.}
\label{fig:si-nns-peak-height-shots}
\end{figure}

First in Figure~\ref{fig:si-nns-peaks} we see in the results of single QMEGS simulations that increasing the number of samples or shots does not significantly change the dominant peak shape, width, or position in the filter function signal. However, upon assessing statistics for a large number of simulations, Figure~\ref{fig:si-nns-peak-height-violin} shows that increasing either $N$ or $N_s$ by similar factors from the defaults improves our estimate of the squared overlap between the trial state and the true ground state, $p_0$, from the filter signal peak height. This result matches our expectation from the theory in Sec.~\ref{si:ssec-peak-height} that using a larger number of samples should improve the accuracy of the overlap estimate. Figures~\ref{fig:si-nns-peak-height-samples} and~\ref{fig:si-nns-peak-height-shots} show additional statistics of this estimator for different numbers of samples and shots, respectively, per molecular system.

\begin{figure}[H]
\centering
\includegraphics[width=0.9\textwidth]{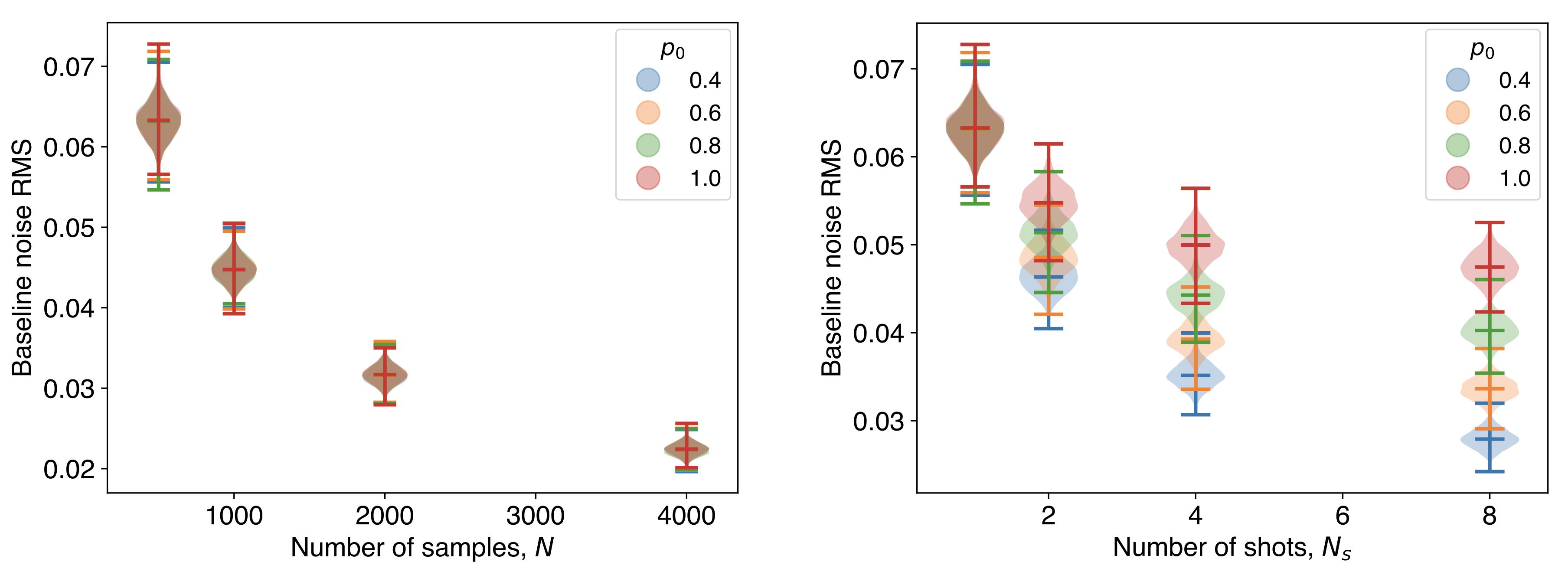}
\caption{ 
 Root mean square (RMS) baseline noise measured in a QMEGS filter function signal far from the dominant peak. 
The left plot shows how the RMS changes as a function of independent time samples $N$, and the right plot shows how the RMS changes as a function of the number of shots $N_s$ for each evolution time $t_n$. 
For each $N$ or $N_s$ value, four distributions are plotted, corresponding to squared overlap $p_0$ values of 0.4, 0.6, 0.8, and 1.0 between the trial state and the ground eigenstate, where the ground eigenstate is kept well outside the window used for these noise statistics. 
 The data for each distribution are an aggregate of all combinations of the five benchmark molecules $\in$ $\{$H$_2$, H$_4$, LiH, F$_2$, O$_2\}$ and values $T_{\max}\in\{200,400,800,1600,3200,6400\}$ a.u., each with 50 independent QMEGS simulations. 
Each shaded region shows the vertical distribution of all 1500 data points for the specific value of $p_0$ and $N$ (left plot) or $N_s$ (right plot), with the mean marked by the central colored horizontal line and the top and bottom lines marking the distribution extrema (maximum and minimum, respectively).
}
\label{fig:si-nns-overlaps-noise}
\end{figure}

Using additional samples or shots also changes the baseline noise level, as observed in the example in Figure~\ref{fig:gplots} of the main text. Here we ran additional simulations to characterize the noise behavior as a function of samples $N$ and shots $N_s$. In each case for each molecular system, we prepared a trial state with a given squared overlap $p_0$ with the true ground state, ran a QMEGS simulation to generate the filter function signal, and analyzed the signal over a range of candidate energies which did not contain any electronic eigenvalues, well away from the dominant peak. Figure~\ref{fig:si-nns-overlaps-noise} shows the distributions of root mean square (RMS) baseline noise measured for each simulation as a function of samples and shots. While the baseline noise is reduced by $\sim 1/\sqrt{N}$ for increasing samples, the strength of the noise reduction based on shot count depends on the trial state overlap. Therefore, throughout the text we first recommend increasing the number of samples $N$ as possible, and only increasing the number of shots $N_s$ as a secondary strategy if other constraints prevent the first.

\subsection{QMEGS time sampling distribution}\label{si:ssec-time-dist}

\begin{figure}[H]
\centering
\makebox[\textwidth][c]{\includegraphics[width=1.0\textwidth]{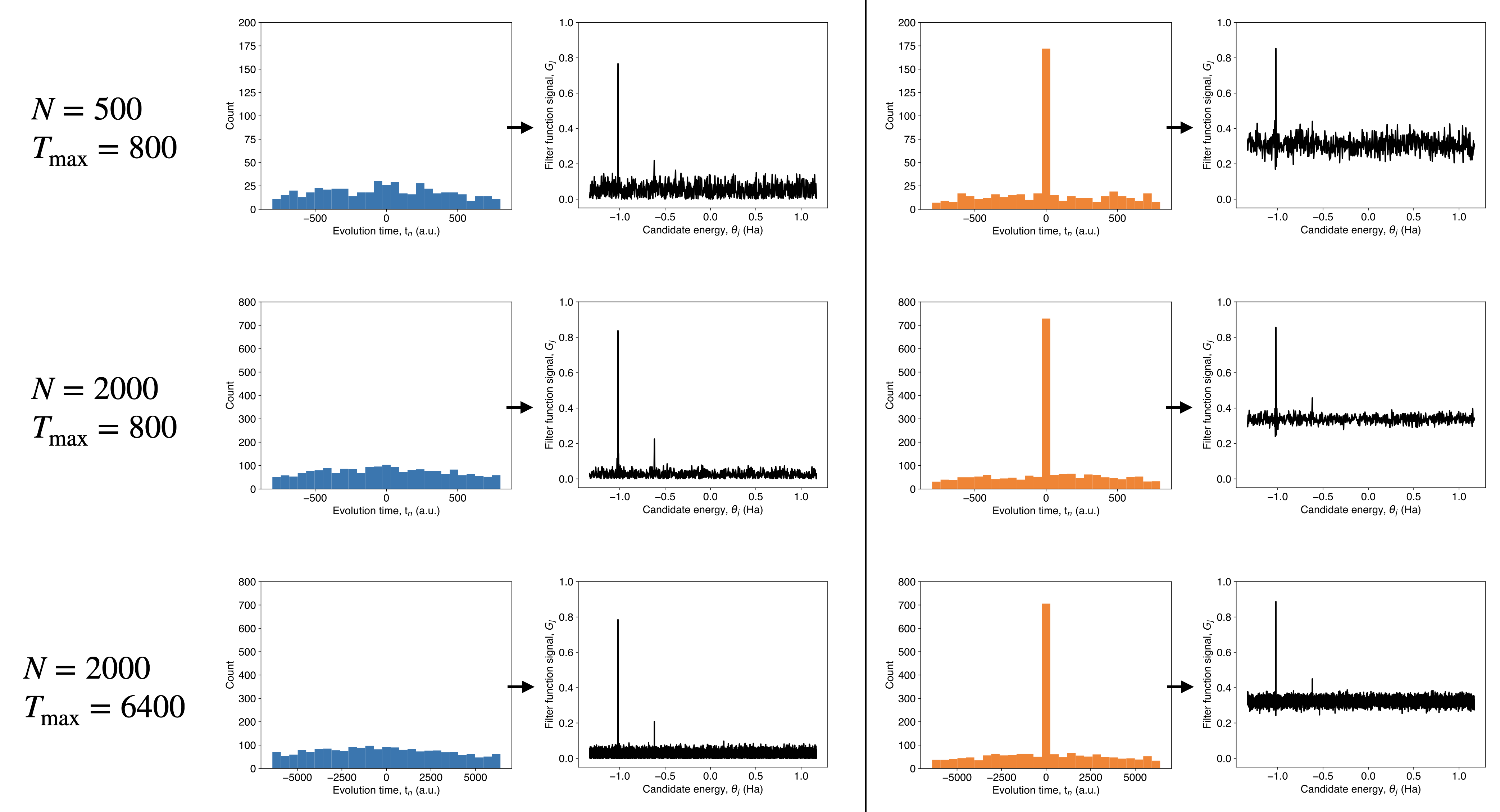}}
\caption{Sampled evolution time distributions (blue and orange histograms) and QMEGS filter function signal plots (black plots) derived from each distribution under various combinations of number of samples $N$ and maximum evolution time $T_{\max}$ (a.u.), for two different $a_T(t)$ definitions. The left set with blue histograms use the rescaled truncated Gaussian distribution $a_T(t)$ defined in Eq. \eqref{eq:aT} and show filter function signals similar to those used throughout the main text. The right set with orange histograms use the original QMEGS distribution definition from \cite{qmegs}, where all density missing from the truncated Gaussian is allocated as $t=0$ samples. This original QMEGS distribution function is shown here to give different filter function signals. Each simulation is performed for stretched H$_2$ ($r=1.3$ Å) in a 6-31G basis using an RHF trial state, with $p_0=0.798,p_3=0.197$.}
\label{fig:si-at-dist-comparison}
\end{figure}

As explained in Sections~\ref{subsec:modifications} and~\ref{ssec:discussion-modifications}, in this work we use a different truncated Gaussian definition for the time distribution $a_T(t)$ than in the original QMEGS proofs \cite{qmegs}. We emphasized that all of our results, especially the interpretation of the filter function signal, are specific to our definition. Here in Figure~\ref{fig:si-at-dist-comparison} we show several examples of sampled evolution times $\{t_n \}$ and subsequent QMEGS filter function signals generated using our definition (blue) vs that described in Ref.~\cite{qmegs} (orange). Under both definitions the position(s) of the tallest peak(s) of the filter function signal remain the QMEGS energy estimate(s).
However, other aspects of the filter function signal such as peak height being an estimate of squared overlap $p_m$ are unique to our definition. We also observe differences in the baseline noise level and the degree to which it is reduced by increasing the number of samples.

\end{document}